\documentclass[12pt,reqno]{article}
\usepackage{times, bm}

\usepackage{amsmath}
\usepackage{amsthm}
\usepackage{amsfonts}
\usepackage{amssymb}
\usepackage{epic}
\usepackage{eepic}
\usepackage{epsfig}
\usepackage{mathtools}
\RequirePackage[dvipsnames]{xcolor}
\usepackage{multirow}
\usepackage{appendix}
\usepackage[colorlinks=true, allcolors=RoyalBlue]{hyperref}
\usepackage{dsfont}
\usepackage{cite}
\usepackage{mathabx}
\usepackage{enumerate}
\usepackage[scr]{rsfso}
\usepackage{verbatim}
\usepackage{lipsum}
\usepackage{subcaption}
\usepackage{mathtools}
\usepackage{esint}
\usepackage{empheq}
\usepackage{float}

\usepackage{macros}
\usepackage{graphics}
\usepackage{subcaption}
\usepackage{placeins}

\usepackage{tikz}
\usetikzlibrary{decorations.markings, decorations.pathreplacing, decorations.pathmorphing, shapes.misc, knots}

\usetikzlibrary{calc}

\def\a{\alpha}
 
\theoremstyle{plain}
\newtheorem{thm}{Theorem}

\newtheorem{propn}{Proposition}
\newtheorem{lem}{Lemma}
\newtheorem{cor}{Corollary}

\theoremstyle{remark}
\newtheorem{rem}{Remark}

\newcommand{\sst}{\scriptscriptstyle}

\numberwithin{equation}{section}

\newcommand{\ra}{\to}
\newcommand{\bra}[1]{\langle {#1}|}
\renewcommand{\Re}{\operatorname{Re}}
\renewcommand{\Im}{\operatorname{Im}}

\newcommand{\ga}{\gamma}

\newcommand{\ep}{\epsilon}
\newcommand{\la}{\lambda}

\newcommand{\si}{\sigma}

\newcommand{\vf}{\varphi}

\newcommand{\pa}{\partial}

\newcommand{\nco}{\newcommand}
\newcommand{\K}{\mathop{\mathrm{K}}}

\nco{\on}{\operatorname}

\newcommand{\CB}{{\mathcal B}}
\newcommand{\CC}{{\mathcal C}}

\newcommand{\CM}{{\mathcal M}}

\newcommand{\CO}{{\mathcal O}}

\newcommand{\CS}{{\mathcal S}}

\newcommand{\CW}{{\mathcal W}}

\newcommand{\CY}{{\mathcal Y}}

\newcommand{\BR}{{\mathbb R}}

\newcommand{\BC}{{\mathbb C}}

\newcommand{\ii}{\mathrm{i}}

\newcommand{\BZ}{{\mathbb Z}}

\newcommand\stack[2]{\genfrac{}{}{0pt}{}{#1}{#2}}

\newcommand{\rf}[1]{\eqref{#1}}

\usepackage{subcaption}

\DeclarePairedDelimiter{\abs}{\lvert}{\rvert}

\newcommand{\GR}[1]{\textcolor{ForestGreen}{[Giovanni: #1]}}

\usepackage{etoolbox}
\patchcmd{\footnotemark}{\stepcounter{footnote}}{\refstepcounter{footnote}}{}{}
\allowdisplaybreaks

\begin{document}\thispagestyle{empty}
\title{Solving Heun's Equation Through a \\ Non-Linear Integral Equation}

\author{Jonah Baerman$^{1,*}$, Guido Bonori$^{2,\dagger}$, Giovanni Ravazzini$^{2,\ddagger}$, J\"org Teschner$^{2,3,\S}$}
\address{$^{1}$ II. Institute for Theoretical Physics, University of Hamburg, Luruper Chaussee 149, \\
\phantom{$^{1}$} 22761 Hamburg, Germany,\\[2ex]
$^{2}$ Deutsches Elektronen-Synchrotron DESY, Notkestr. 85, 22607 Hamburg, Germany,\\[2ex]
$^{3}$ Department of Mathematics, University of Hamburg, Bundesstr. 55, 20146 Hamburg, Germany,\\[2ex]
E-mail: ${}^*$\href{mailto:jonah.baerman@desy.de}{\textit{jonah.baerman@desy.de}}, ${}^\dagger$\href{mailto:guido.bonori@desy.de}{\textit{guido.bonori@desy.de}}, ${}^\ddagger$\href{mailto:giovanni.ravazzini@desy.de}{\textit{giovanni.ravazzini@desy.de}}, \\ \phantom{E-mail:} ${}^\S$\href{mailto:joerg.teschner@desy.de}{\textit{joerg.teschner@desy.de}}.}

\preprint{ZMP-HH/26-42 \\ DESY-26-191}

\maketitle

\centerline{\bf Abstract}
\begin{quote}{\small
We construct Floquet solutions to the Heun and Confluent Heun equations. The coefficients of the Floquet series are represented in terms of the solution to a non-linear integral equation (NLIE).  The solution to the NLIE also allows us to represent the accessory parameter as a function of a monodromy parameter, furnishing an analytic solution to a variant of the Riemann-Hilbert problem. 
Applications include direct proofs of integral representations of the semiclassical conformal blocks associated with the Heun and Confluent Heun equations predicted  by the known relations between instanton partition functions and conformal blocks.
We implement our results numerically, finding good agreement of the integral expression for the accessory parameter
with the predictions from gauge theory and conformal field theory 
when the cross-ratio $t$ is small.
}
\end{quote}

\setcounter{tocdepth}{2}
\begingroup
\hypersetup{linkcolor=black}

\tableofcontents
\endgroup

\section{Introduction}

Ordinary differential equations (ODEs) like the Heun equation and its relatives like the confluent Heun equation have enormous practical and mathematical interest. 
They can be written as
\begin{subequations}
    \begin{equation}\label{Heun,CHeun}
    \left( \frac{\partial^2}{\partial z^2} - V_{\text{H,CH}}(z) \right)\psi(z) = 0\,,
   \end{equation} where
\begin{align}
&      \label{eq:Heun}
  V_{\text{H}}(z)= \frac{\theta_0^2-\frac{1}{4}}{z^2} + \frac{\theta_1^2-\frac{1}{4}}{(z-1)^2} + \frac{\theta_t^2-\frac{1}{4}}{(z-t)^2} +\frac{\Delta}{z(z-1)} + \frac{(1-t)\mathscr{E}}{z(z-1)(z-t)}\,, \\
    \label{eqC:CHeun}
    &V_{\text{CH}}(z) =  \frac{\theta_0^2-\frac{1}{4}}{z^2} + \frac{\theta_t^2-\frac{1}{4}}{(z-t)^2} + \frac{1}{4} + \frac{\theta_*}{z} - \frac{\mathscr{E}}{z(z-t)}\,,
    \end{align}
\end{subequations}
with $\Delta=\theta_\infty^2-\theta_0^2-\theta_1^2-\theta_t^2+\frac{1}{2}$. 
These equations are the most general second order linear differential equations on the Riemann sphere $\mathbb{CP}^1$ with, respectively: four regular singularities at $0,t,1,\infty$; two regular singularities at $0,t$ and an irregular singularity of Poincaré rank 1 at $\infty$. In many applications one 
is mainly interested in the two parameters $\mathscr{E}$ and $t$, considering the remaining parameters as fixed.

Applications include black hole physics in general relativity through the Teukolsky equation, quantum integrable models, and various problems in quantum field theory including the study of classical conformal blocks, instanton partition functions in supersymmetric quantum field theories, and holographic studies of thermal conformal field theories.

One may view the Heun equation as one of the simplest examples of ODEs which cannot be solved in closed form. Having analytic coefficient functions motivates the study of monodromies and/or Stokes data of their solutions (direct monodromy problems), and to what extent one may characterize the solutions through their monodromy data
(inverse monodromy, or Riemann-Hilbert type problems). These are deep classical problems of complex analysis which are notoriously hard to solve explicitly. Motivated by the applications and connections mentioned above, a lot of effort has been made to develop at least approximate methods for the solutions of these, and related mathematical problems. 

We will here present a new approach to solving a Riemann-Hilbert type problem associated to the (confluent) Heun equations, which is based on a certain non-linear integral equation (NLIE). We will show how solutions of the (confluent) Heun equation can be constructed from solutions to the NLIE. A part of the monodromy data appear explicitly in the NLIE. We will derive a formula expressing the main parameter $\mathscr{E}$ of the (confluent) Heun equation, often called accessory parameter, in terms of a solution to the NLIE. This can be seen as 
a more explicit solution of a 
variant of the Riemann-Hilbert problem relevant for the cases considered here. 

There exists another application of non-linear integral equations in this context. It is based on the non-linear integral equations describing hyperk\"ahler metrics \cite{Gaiotto:2010okc} on Hitchin's moduli spaces \cite{Gaiotto:2009hg} in the conformal limit \cite{Gaiotto:2014bza}. One should note, however, that this approach solves a different type of problem. The data appearing explicitly in the non-linear integral equations considered in \cite{Gaiotto:2010okc,Gaiotto:2014bza} are period integrals of the spectral curves
defined by the potentials $V_{\text{H}}(z)$ and $V_{\text{CH}}(z)$, and the solutions provide coordinates on the space of monodromy data of the (confluent) Heun equation. The NLIE considered in our paper depends explicitly on the monodromy data, and the accessory parameter $\mathscr{E}$ can be expressed in terms 
of the solutions of this NLIE. 
The scopes of the two approaches will therefore be complementary. 

As mentioned above, there are at least three types of applications of recent interest. 

A first  application concerns a conjecture first made in \cite{Nekrasov:2014yra}, and further developed in \cite{Hollands:2017ahy}, concerning the
relation between the limit of the instanton partition functions in $\mathcal{N}=2$, $d=4$ supersymmetric gauge theories where one of the two parameters of the Omega-deformation vanishes \cite{Nekrasov:2009rc}, and the generating function of the subspace of opers within the moduli space of flat connections on the four-punctured Riemann sphere. 
By combining this conjecture, meanwhile proven in \cite{Jeong:2018qpc}, 
with the computation of the relevant limit of the instanton partition 
functions carried out in 
\cite{Nekrasov:2009rc,Meneghelli:2013tia,Bourgine:2014yha}, one can derive a formula expressing
the generating 
function of the space
of opers in terms of the solution to a non-linear integral equation. 
We will prove this formula directly here, without any reference to gauge theory. 

The relations between instanton partition functions and conformal blocks discovered in \cite{Alday:2009aq} 
suggest that the above-mentioned results can be applied to 
the classical limit of conformal field theory. Even without reference to supersymmetric gauge theories one can argue that
the classical limit of the conformal blocks \cite{ZamolodchikovExponentiation,Desiraju:2024fmo} are related
to the generating functions of the spaces of opers on Riemann surfaces \cite{Teschner:2010je}\footnote{A more detailed discussion can be found in \cite[Section 9.2.1]{Gaiotto:2024tpl}.}\cite{Litvinov:2013sxa}. Our results can therefore be used to compute the classical limit of conformal blocks, at least in some cases.

We would finally like to point out that our results might be of interest for some applications of the (confluent) Heun equation in the context of Kerr black hole physics. A separation ansatz found by Teukolsky \cite{Teukolsky72} reduces the equations for perturbations of Kerr black holes to the (confluent) Heun equation.\footnote{Discussions of the history of this connection, and further references can be found in \cite{Batic:2007it,Minucci:2024qrn}.} The parameters in this equation need to be tuned in order to satisfy natural geometric boundary conditions. This translates into the vanishing of certain connection matrix elements for the Heun equation. It would clearly be desirable in this context to have parameterizations of the relevant families of solutions making these vanishing conditions as simple as possible. The parameterization in terms of certain monodromy data given in this paper may in some cases be useful in this regard. 

The 
interplay between black hole physics, supersymmetric quantum field theory, and conformal field theory
mediated by common relations to the (confluent) Heun equations have attracted a considerable amount of interest in the last few years. While the literature on these relations appears to be too big to review it here, 
we would like to mention \cite{Aminov:2020yma,Bonelli:2021uvf} as early papers discussing connections 
related to the subject of our paper. Other interesting applications of closely related mathematics concern
holographic studies of thermal correlators \cite{Dodelson:2022yvn},
and connections to integrable quantum field theories constructed via four-dimensional Chern-Simons theory~\cite{Fateev:2003sq,Bonelli:2026flm}.

Our approach uses two tools for the study of the Heun equations which offer improved control on the analytic properties as functions of the parameters, namely continued fractions (for the direct monodromy problem) and the NLIE (for the inverse monodromy problem). The previously known exact results on this problem mostly concern formal series expansions in $t$. Our results give analyticity for small $t$. Expressing the solutions in terms of solutions to non-linear integral equations can be seen as the next best situation to be met if no explicit formulae  such as integral representations are available.\footnote{W. Nahm once referred to functions defined through NLIE as ``special functions of the $21^\mathrm{st}$ century''.} Experience from the theory of quantum integrable models indicate that the non-linear integral equations can not only offer control on the analytic properties, but also provide approximations or expansions in various limits, and allow for efficient numerical computations.
The numerical implementation of the NLIE discussed in this paper furthermore illustrates that this approach can indeed be efficient for computations.
Further details on the numerics can be found in the supplementary \texttt{Mathematica} notebook \texttt{NLIE\_numerics.nb}.

\section{Summary and Results} \label{summary-results}
In this section we summarize the results, referring to the later sections for more details.

\subsection{Floquet Solutions}

\begin{figure}[ht]
    \centering

    \begin{subfigure}[t]{0.42\textwidth}
        \centering
        \begin{tikzpicture}[scale=0.5]
\coordinate (e1) at (-1.5,1.5);      
\coordinate (e2) at ($(e1)+(5,0)$);   
\coordinate (e3) at ($(e1)+(5,-5)$);  
\coordinate (e4) at ($(e1)+(0,-5)$);  

\fill[gray!15,
      rotate around={45:(e1)}]
(e1) ellipse (1.41 and 0.70);

(e1) ellipse (1.00 and 0.48);

\draw[rotate around={45:(e1)}]
(e1) ellipse (1.41 and 0.70);

\draw ($(e1)+(1,1)$)
    .. controls +(0.6,-0.8) and +(-0.6,-0.8) ..
    +(3,0);

\fill[gray!15,
      rotate around={-45:(e2)}]
(e2) ellipse (1.41 and 0.70);
\draw[rotate around={-45:(e2)}]
(e2) ellipse (1.41 and 0.70);
\draw ($(e2)+(1,-1)$)
    .. controls +(-0.8,-0.6) and +(-0.8,0.6) ..
    +(0,-3);

\fill[gray!15,
      rotate around={45:(e3)}]
(e3) ellipse (1.41 and 0.70);

(e3) ellipse (1.00 and 0.48);
\draw[rotate around={45:(e3)}]
(e3) ellipse (1.41 and 0.70);
\draw ($(e3)+(-1,-1)$)
    .. controls +(-0.6,0.8) and +(0.6,0.8) ..
    +(-3,0);

\fill[gray!15,
      rotate around={-45:(e4)}]
(e4) ellipse (1.41 and 0.70);
\draw[rotate around={-45:(e4)}]
(e4) ellipse (1.41 and 0.70);

\draw ($(e4)+(-1,1)$)
    .. controls +(0.8,0.6) and +(0.8,-0.6) ..
    +(0,3);

\draw[dashed,opacity=0.6,red]
    ($(e1)+(2.5,-2.5)$) +(0:2.9)
    arc (0:180:2.9 and 0.5);

\draw[red]
    ($(e1)+(2.5,-2.5)$) +(0:2.9)
    arc (0:-180:2.9 and 0.5);

\node at (e1) {$\infty$};
\node at (e2) {$1$};
\node at (e3) {$t$};
\node at (e4) {$0$};

\node[red] at ($(e2) + (1,-2.5)$) {$\gamma$};

        \end{tikzpicture}
        \caption{Four-punctured sphere $\mathcal{C}_{0,4}$ }
        \label{fig:4sphere}
    \end{subfigure}
    \begin{subfigure}[t]{0.48\textwidth}
        \centering
        \begin{tikzpicture}[scale=0.5]
\coordinate (e1) at (-1.5,1.5);      
\coordinate (e2) at ($(e1)+(5,0)$);   
\coordinate (e12) at ($(e1)+(2.5,0)$); 
\coordinate (e3) at ($(e1)+(5,-5)$);  
\coordinate (e4) at ($(e1)+(0,-5)$);  


\fill[gray!15,
      rotate around={0:(e12)}]
(e12) ellipse (2.91 and 0.85);

(e12) ellipse (2.45 and 0.60);

\draw[rotate around={0:(e12)}]
(e12) ellipse (2.91 and 0.85);


\draw ($(e1)+(5.4,-2.5)$) .. controls  ($(e1)+(5.4,-2.8)$) ..  ($(e1)+(6,-4)$)  ;

\draw ($(e1)+(-0.4,-2.5)$)  .. controls  ($(e1)+(-0.4,-2.8)$) .. ($(e1)+(-1,-4)$);

\draw ($(e1)+(5.4,-2.5)$) -- ($(e1)+(5.4,0)$);
\draw ($(e1)+(-0.4,-2.5)$) -- ($(e1)+(-0.4,0)$);

\fill[gray!15,
      rotate around={45:(e3)}]
(e3) ellipse (1.41 and 0.70);

(e3) ellipse (1.00 and 0.48);

\draw[rotate around={45:(e3)}]
(e3) ellipse (1.41 and 0.70);

\draw ($(e3)+(-1,-1)$)
    .. controls +(-0.6,0.8) and +(0.6,0.8) ..
    +(-3,0);


\fill[gray!15,
      rotate around={-45:(e4)}]
(e4) ellipse (1.41 and 0.70);

\draw[rotate around={-45:(e4)}]
(e4) ellipse (1.41 and 0.70);



\draw[dashed,opacity=0.6,red]
    ($(e1)+(2.5,-2.5)$) +(0:2.9)
    arc (0:180:2.9 and 0.5);

\draw[red]
    ($(e1)+(2.5,-2.5)$) +(0:2.9)
    arc (0:-180:2.9 and 0.5);


\node at ($(e12)+(0,0.05)$) {$\infty$};

\node at (e3) {$t$};
\node at (e4) {$0$};

\node[red] at ($(e2) + (1,-2.5)$) {$\gamma$};

        \end{tikzpicture}
        \caption{3-punctured sphere $\mathcal{C}_{0,3}$}
        \label{figC:3sphere}
    \end{subfigure}
    \caption{(Adapted from~\cite{Lisovyy:2021bkm})}
    \label{fig:34sphere}
\end{figure}
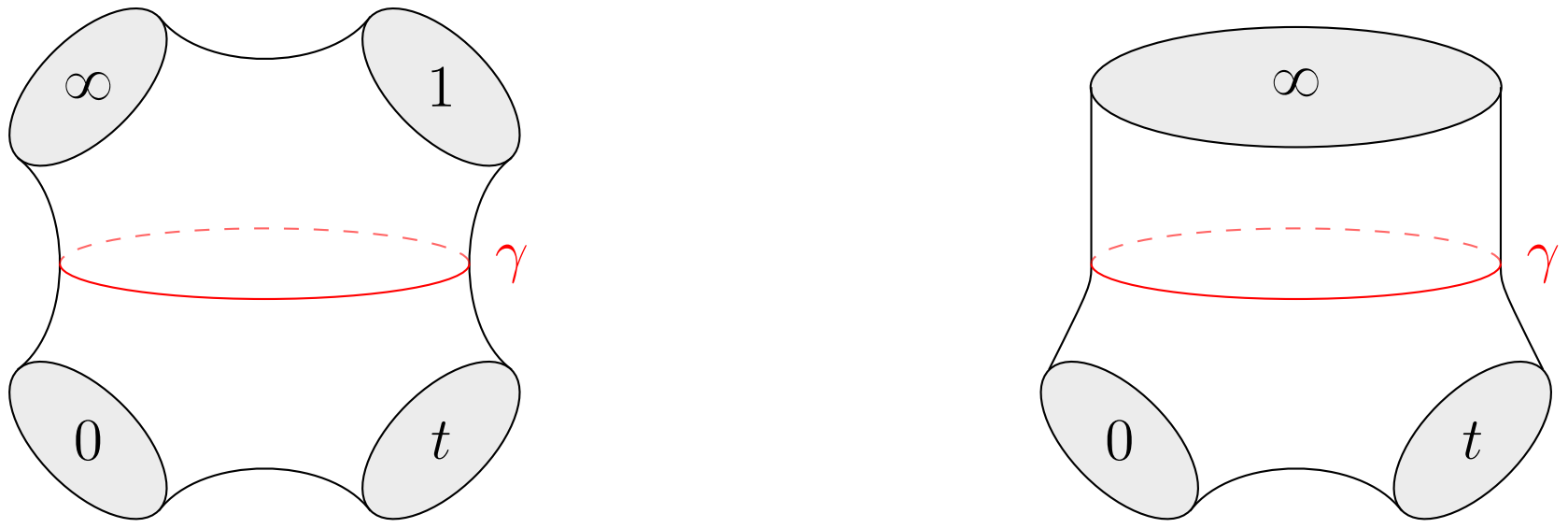

Our first goal will be to exhibit an exact formula for two Floquet bases of solutions to the (confluent) Heun equation.
These are solution bases whose monodromy around the cutting curves $\gamma$ in Figure~\ref{fig:34sphere} is represented by a diagonal matrix $\operatorname{diag}(e^{2\pi \ii \sigma}, e^{-2\pi \ii \sigma})$. 

In particular, we will show how, if such a $\sigma$ is fixed, the coefficients of the Laurent series defining the Floquet solutions can be expressed in terms of solutions to a Non-Linear Integral Equation (NLIE) of the form\footnote{To obtain the form shown in Equation~\eqref{eq:NLIE-intro} from the one given in equations~\eqref{NLIE-Heun} and~\eqref{NLIE-CHeun}, we have set $s=\frac{1}{2}$, changed variables $\mu\to\ii\mu+\tfrac{1}{2}$ and defined $\varphi(\lambda) = \log Y(\ii\lambda+1/2)$.}
\begin{equation} \label{eq:NLIE-intro}
   \boxed{ \varphi_{\text{H,CH}}(\lambda) = \int_\BR \frac{d\mu}{\pi} \frac{1}{(\lambda-\mu)^2+1}\log\!\left( 1 + tA_{\bm\sigma}^{\text{H,CH}}(\ii\mu)e^{\varphi_{\text{H,CH}}(\mu)} \right)}
\end{equation}
where
\begin{subequations}
    \begin{align}
        A_{\bm \sigma}^{\text{H}}(\lambda) &= \frac{\prod_{\pm}(\lambda+\theta_t\pm\theta_0)(\lambda-\theta_1\pm\theta_\infty)}{\prod_{\pm}\left(\lambda\pm\sigma)(\lambda
        \mp\sigma\pm1\right)} \,,\\
          A_{\bm \sigma}^{\text{CH}}(\lambda)& =-\frac{(\lambda-\theta_*) \prod_{\pm}(\lambda+\theta_t\pm\theta_0)}{\prod_{\pm}\left(\lambda\pm\sigma)(\lambda
        \mp\sigma\pm1\right)} \,.
    \end{align}
\end{subequations}
Then we will show in Proposition~\ref{prop:floquet} that the Floquet solutions to the Heun and Confluent Heun equations take the form
\begin{subequations}
\begin{empheq}[box=\fbox]{align}
    F^\pm_{\text{H}}(z\,|\,\sigma) &= (z-1)^{\frac{1}{2}-\theta_1}(z-t)^{\frac{1}{2}-\theta_t}\sum_{n\in\BZ} Q^\pm_{\text{H}}(\sigma+n)z^{\sigma-\frac{1}{2}+\theta_t+n} \\
    F^\pm_\text{CH}(z\,|\,\sigma) &=  (z-t)^{\frac{1}{2}-\theta_t}e^\frac{z}{2}\sum_{n\in\BZ}Q^{\pm}_{\text{CH}}(\sigma+n)z^{\sigma-\frac{1}{2}+\theta_t+n}
\end{empheq}
\end{subequations}
where, letting $\sigma \equiv \sigma_1=1-\sigma_2$ 
\begin{subequations}
   \begin{align}
    Q^{+}_{\text{H,CH}}(\lambda) &= \frac{G^+_{\text{H,CH}}(\lambda)}{\prod_{i=1}^2\Gamma(1+(\lambda-\sigma_i))}v^{+}_{\text{H,CH}}(\lambda)\,, \\
    Q^{-}_{\text{H,CH}}(\lambda) &= t^{-\lambda}\frac{G^-_{\text{H,CH}}(\lambda-1)}{\prod_{i=1}^2\Gamma(1-(\lambda-\sigma_i))}v^{-}_{\text{H,CH}}(\lambda-1)\,.
\end{align}
\end{subequations}
The functions $v^\pm$ are determined by the NLIE~(\ref{eq:NLIE-intro}) 
according to Equation (\ref{eq:v-integral})\footnote{We report them here with a different normalization.} (and its analogue for Confluent Heun)
\begin{subequations}
\begin{align}
    \log v^+_{\text{H,CH}}(\lambda) &= -\fint_\BR\frac{d\mu}{2\pi}\frac{1}{\ii\mu-\lambda}\log\!\left( 1+tA_{\bm\sigma}^{\text{H,CH}}(\ii\mu)e^{\varphi_{\text{H,CH}}(\mu)} \right), \\
    \log v^-_{\text{H,CH}}(\lambda-1)&= \fint_\BR \frac{d\mu}{2\pi}\frac{1}{\ii\mu-\lambda+1}\log\!\left( 1+tA_{\bm\sigma}^{\text{H,CH}}(\ii\mu)e^{\varphi_{\text{H,CH}}(\mu)} \right),
\end{align}
\end{subequations}
The integral is taken as the principal value at infinity (i.e. the symmetric limit $\fint_\mathbb{R} \# \equiv \lim_{R\to\infty}\int_{-R}^{+R} \#$), while 
\begin{equation}
    \begin{matrix}
    G^+_{\text{H}}(\lambda)= \prod_{\pm}\Gamma(\lambda -\theta_1\pm\theta_\infty)\,, && G^+_{\text{CH}}(\lambda)=e^{\pi \ii \lambda}\Gamma(\lambda-\theta_*)\,, \\
    G^-_{\text{H}}(\lambda-1)= \prod_{\pm}\Gamma(1-\lambda \pm\theta_0-\theta_t)\,, && G^-_{\text{CH}}(\lambda-1)= \prod_{\pm}\Gamma(1-\lambda \pm\theta_0-\theta_t)\,.
    \end{matrix}
\end{equation}
Alternatively, if one rather fixes the accessory parameter $\mathscr{E}$, the Laurent coefficients can be expressed in terms of continued fractions, cf. Lemma \ref{lem:Q-convergence}. 
This is our first result.

\subsection{Opers and Riemann-Hilbert/Monodromy Problems}
\subsubsection{Opers}\label{oper-subsection}
The solutions to the Heun equation are in one-to-one correspondence with the flat sections $\Psi(z)$ (i.e.  satisfying $\nabla \Psi(z) =0$) of the flat $\operatorname{SL}(2, \mathbb{C})$ connection $\nabla \coloneq \partial_z-A_{\text{H}}(z)$ on $\mathcal{C}_{0,4}=\mathbb{CP}^1\setminus\{0,t,1,\infty\}$, where
\begin{equation} \label{eq:A-connection}
    A_{\mathrm{H}}(z) = \begin{pmatrix}
        0 & V_{\text{H}}(z) \\
        1 & 0
    \end{pmatrix},
    \qquad \Psi(z) = \begin{pmatrix}
        \psi'(z)\\
        \psi(z)
    \end{pmatrix}.
\end{equation}
A connection which is gauge-equivalent to the form above is said to be an oper connection. The moduli space $\mathcal{M}_\mathrm{oper}(\mathcal{C}_{0,4})$ of oper connections on a Riemann surface $\mathcal{C}_{0,4}$ is known to be a Lagrangian submanifold of the moduli space $\mathcal{M}_\mathrm{flat}(\mathcal{C}_{0,4})$ of all flat connections on $\mathcal{C}_{0,4}$. 
Considering fixed holonomy around the punctures, the moduli space $\mathcal{M}_\mathrm{flat}(\mathcal{C}_{0,4})$ has complex dimension $2$. 

The parameters $\theta_i$, $i=0,t,1,\infty$ in~\eqref{eq:Heun}  fix the eigenvalues of the holonomy of $A_{\mathrm{H}}(z)$ around the punctures $z_i =0,t,1,\infty$ respectively.
In other words, letting $\gamma_i \in \pi_1(\mathcal{C}_{0,4})$ be a cycle encircling the puncture $z_i$, one has $\operatorname{Tr}\operatorname{Hol}_{\gamma_i}(A_{\mathrm{H}}) = -2\cos (2\pi\theta_i)$.  Fixing
$\theta_i$, $i=0,t,1,\infty$ leaves  the accessory parameter $\mathscr{E}$ unconstrained.
Therefore, it can be regarded as a complex coordinate for $\mathcal{M}_\mathrm{oper}(\mathcal{C}_{0,4})$, which has complex dimension $1$, being a Lagrangian submanifold of $\mathcal{M}_\mathrm{flat}(\mathcal{C}_{0,4})$.
An alternative coordinate for $\mathcal{M}_\mathrm{oper}(\mathcal{C}_{0,4})$ can be defined in terms of 
the holonomy of $A_{\mathrm{H}}$ around the cutting curve $\gamma$ in Figure~\ref{fig:4sphere}. 
Parameterizing the eigenvalues of this holonomy as $e^{\pm 2\pi \ii \sigma}$, we may use $\sigma$ as a local coordinate on the oper moduli space. 

Much in the same way, the Confluent Heun equation is equivalent to an oper connection $\partial_z-A_{\text{CH}}(z)$ on $\mathbb{CP}^1\setminus\{0,t,\infty\}$ of the same form (\ref{eq:A-connection}) with $V_{\textup{H}}$ replaced by $V_{\textup{CH}}$.
As before, the parameters $\theta_0, \theta_t$ in~\eqref{eqC:CHeun} fix the eigenvalues of the monodromy matrices around the punctures $0,t$ of the solution bases to the Confluent Heun equation.
Conversely, $\theta_*$ fixes the formal monodromy of the solutions around $\infty$. However, after fixing this piece of data, the Stokes constants (see e.g. \cite{Jimbo:1982rfj}) which fully fix the eigenvalues $e^{\pm 2\pi \ii \sigma}$ of the holonomy matrix around $\gamma$ (Figure~\ref{figC:3sphere}) and the accessory parameter $\mathscr{E}$ are still free.
Therefore either one of $\sigma$ and $\mathscr{E}$ can again be regarded as a coordinate on the moduli spaces of opers.

\subsubsection{Riemann-Hilbert and Monodromy Problems} \label{RH-monodromy-section}
It is then natural to consider the relation between the two coordinates $\mathscr{E}, \sigma$ on the moduli space of opers $\mathcal{M}_\mathrm{oper}(\mathcal{C}_{0,4})$ or  $\mathcal{M}_\mathrm{oper}(\mathcal{C}_{0,3})$. This 
question can be regarded as a variant of the Riemann-Hilbert problem:
\begin{quote}
\textit{Given $\sigma$, and having fixed  $\theta_i$ parametrizing the holonomies around the punctures, find an oper connection $\partial_z-A_{\mathrm{H,CH}}(z)$ on $\mathcal{C}_{0,4},\mathcal{C}_{0,3} $ respectively, whose holonomy matrix around $\gamma$ has eigenvalues $e^{\pm2\pi \ii \sigma}$.}
\end{quote}
A solution to this problem will be found by choosing the accessory parameter $\mathscr{E}$ to be equal to
\begin{align}\label{eq:E-intro}
    \boxed{ \mathscr{E}_{\text{H,CH}}(\sigma,t) = \sigma(1-\sigma)-\frac{1}{2}+\fint_\BR\frac{d\mu}{2\pi}\log\!\left[ \left( 1 + tA_{\bm\sigma}^{\text{H,CH}}(\ii\mu)e^{\varphi_{\text{H,CH}}(\mu)} \right)k_{\text{H,CH}} \right] - f_{\text{H,CH}}(t,\theta_j)
    }
\end{align}
where $k_\text{H}=1-t$, $k_{\text{CH}}=1$ and $f_{\text{H,CH}}(t, \theta_j)$ are rational in all the parameters and given by~(\ref{eq:fthetadef},~\ref{eqC:fthetadef}) respectively.
This is our second result.

\begin{figure}[ht!]
    \centering
    \begin{subfigure}[ht!]{0.49\linewidth}
        \centering
        \includegraphics[width=\linewidth]{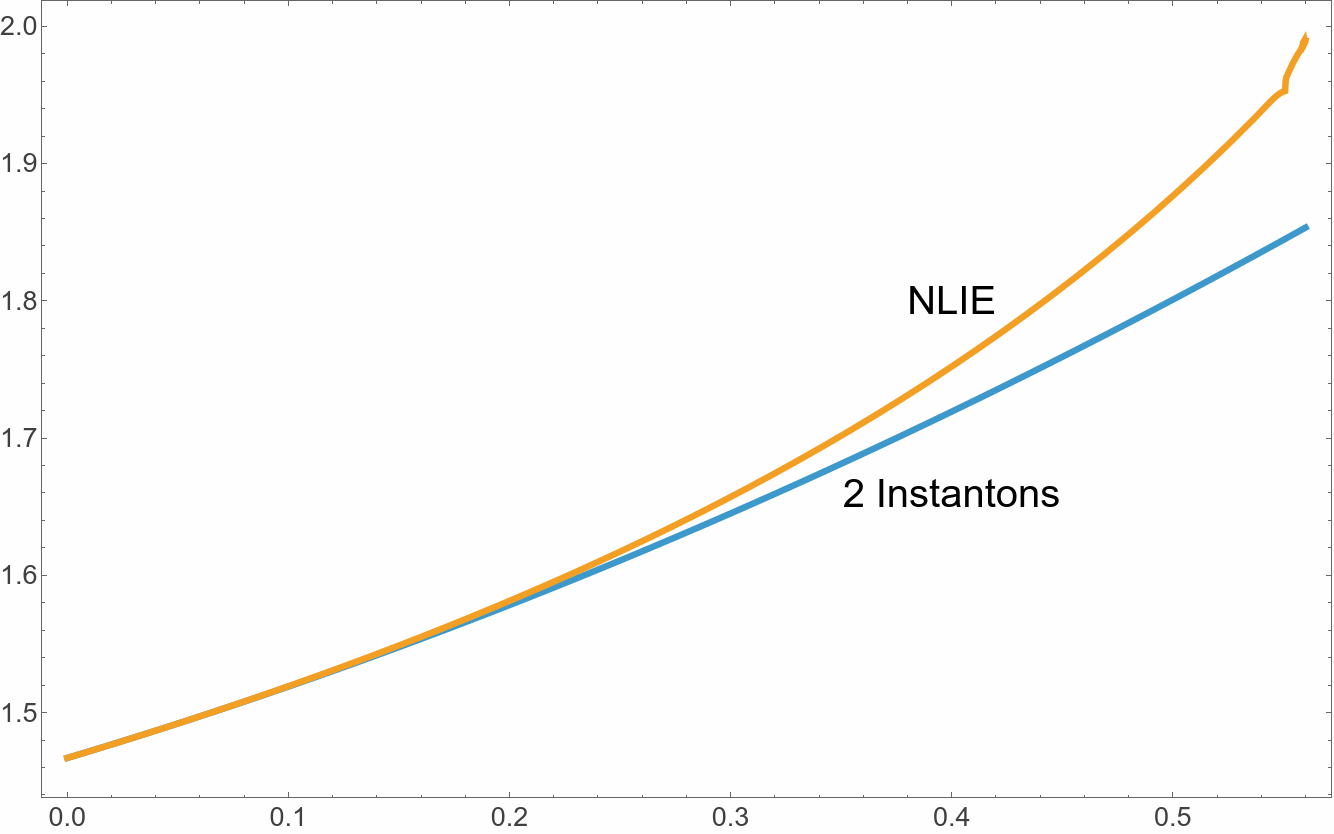}
        \caption{$\Re\mathscr{E}_\mathrm{H}(t)$}
    \end{subfigure}
    \begin{subfigure}[ht!]{0.49\linewidth}
        \includegraphics[width=\linewidth]{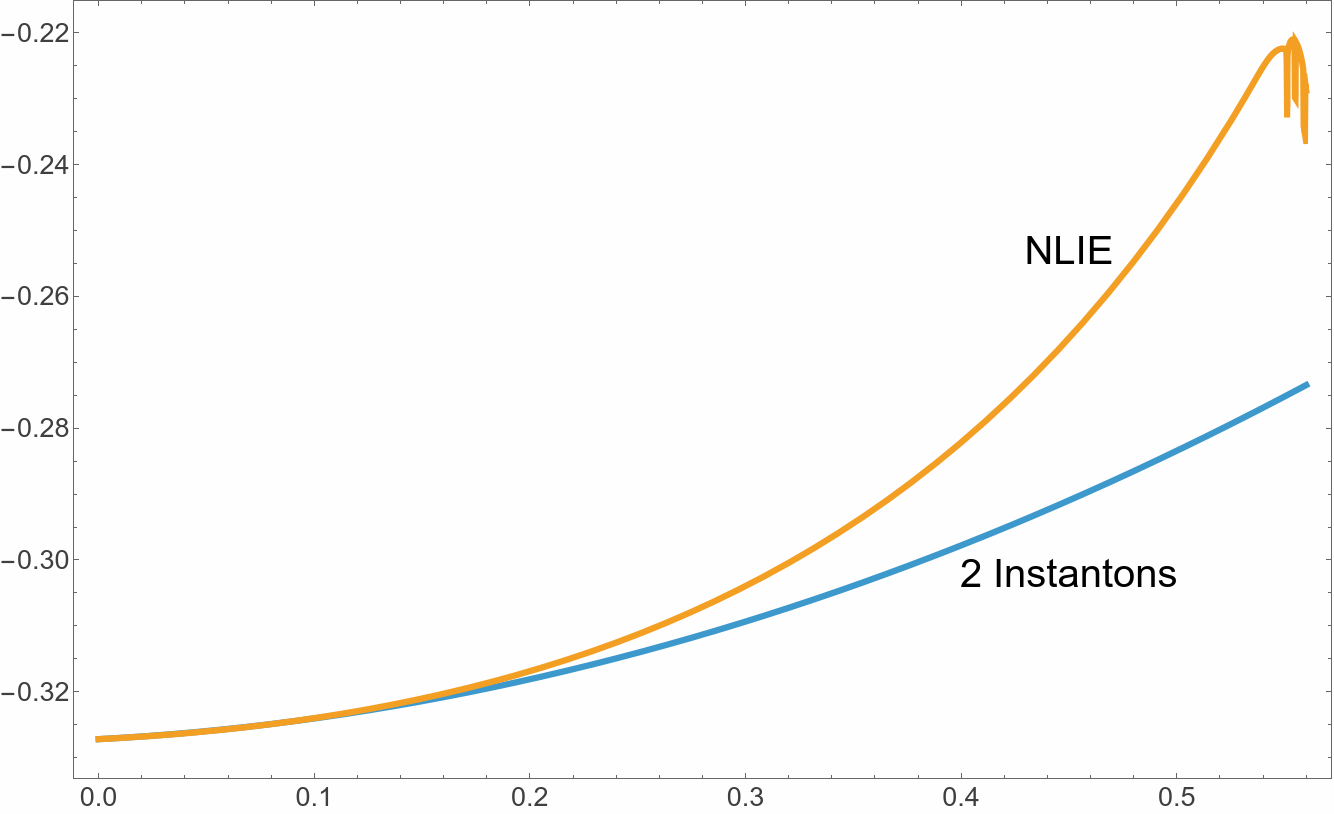}
        \caption{$\Im\mathscr{E}_\mathrm{H}(t)$}
    \end{subfigure}
    \caption{Accessory parameter $\mathscr{E}_\text{H}(t)$ with $\sigma=\frac{1}{2}+\ii$, $\theta_0=0.37-0.36\ii$, $\theta_t=-0.84+0.04\ii$, $\theta_1=0.13-0.29\ii$, $\theta_\infty=-0.88-0.41\ii$. The numerical (NLIE) result (orange) is from Eq.~\eqref{eq:E-intro} (H), while the 2-instanton approximation (truncation to order $t^2$) is given in Eq.~\eqref{eq:E2inst}.}
    \label{fig:Heun-E-intro1}
\end{figure}

\begin{figure}[ht!]
    \centering
    \begin{subfigure}[ht!]{0.49\linewidth}
        \includegraphics[width=\linewidth]{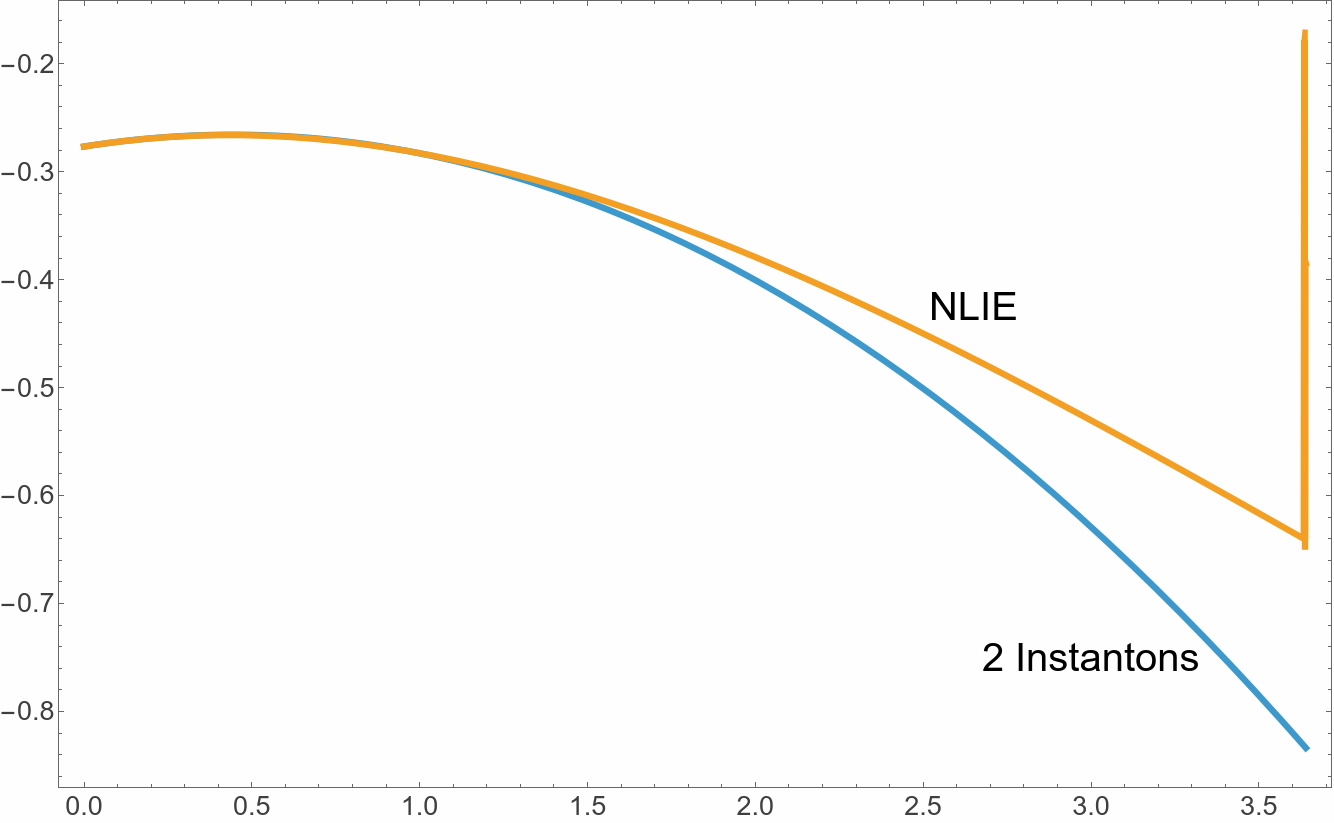}
        \caption{$\Re\mathscr{E}_\mathrm{CH}(t)$}
    \end{subfigure}
    \begin{subfigure}[ht!]{0.49\linewidth}
        \includegraphics[width=\linewidth]{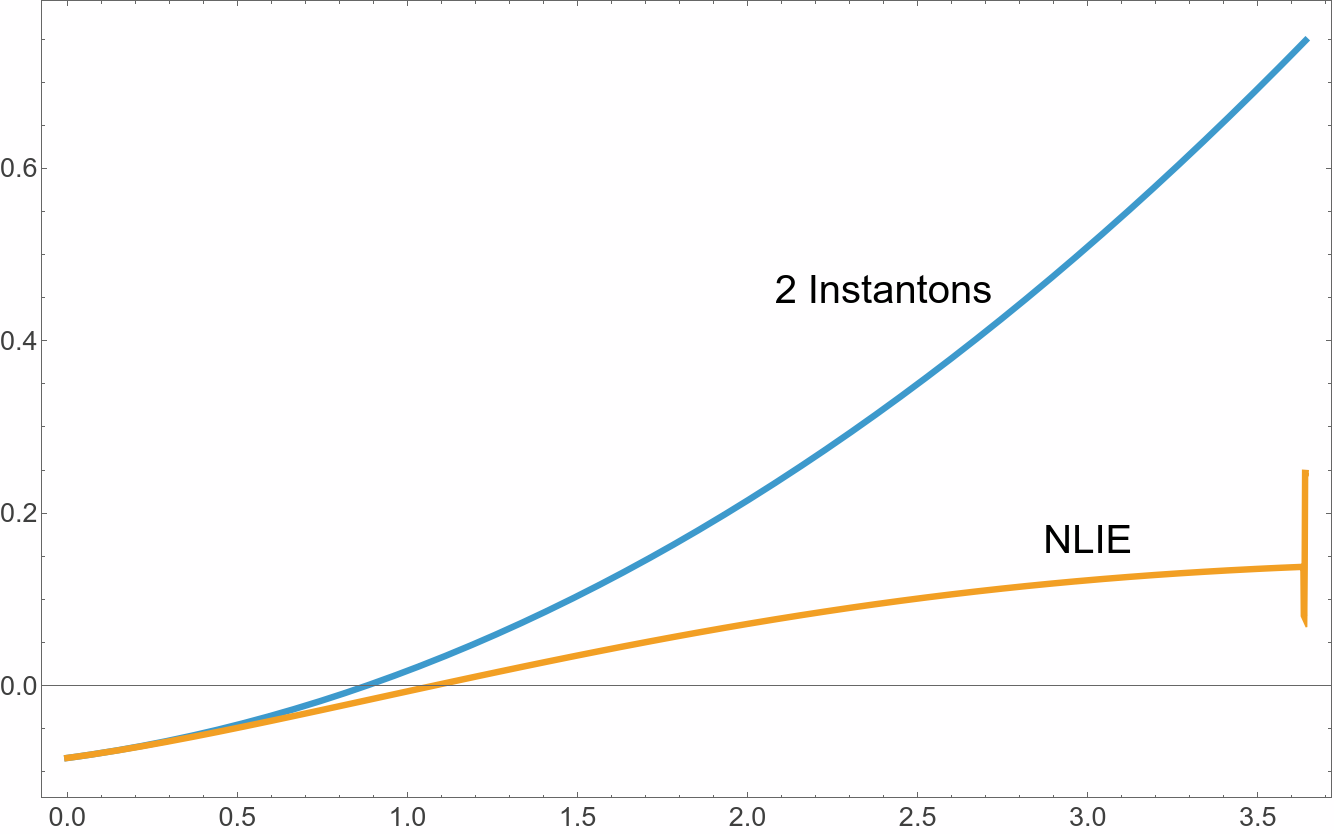}
        \caption{$\Im\mathscr{E}_\mathrm{CH}(t)$}
    \end{subfigure}
    \caption{Accessory parameter $\mathscr{E}_\text{CH}$ with $\sigma=\frac{1}{2}$, $\theta_0=-0.11+0.38\ii$, $\theta_t=0.33$, $\theta_*=0.29-0.34\ii$. The numerical (NLIE) result (orange) is from Eq.~\eqref{eq:E-intro} (CH), while the 2-instanton approximation (truncation to order $t^2$) is given in Eq.~\eqref{eqC:E2inst}.}
    \label{fig:CHeun-E-intro1}
\end{figure}

These results are highly amenable to numerical solution, as the NLIE~\eqref{eq:NLIE-intro} may be solved by iteration.
To demonstrate this, we plot the accessory parameter $\mathscr{E}$ as a function of the cross-ratio $t$ for Heun in Figure~\ref{fig:Heun-E-intro1} and Confluent Heun in Figure~\ref{fig:CHeun-E-intro1}, and compare it with the perturbative expansion derived in~\cite{Lisovyy:2021bkm}, showing perfect agreement when $t$ is small.
We note that, while the result is exact in a neighborhood of $t=0$, the iterative solution to the NLIE breaks down at some $t_\mathrm{max}$, as can be seen in the plots.
We obtain a lower bound for the breakdown in Proposition~\ref{thm:NLIE-sol}, and we hope to better understand this mechanism in future work.
For further details see Section~\ref{ssec:numerics} as well as the accompanying \texttt{Mathematica} notebook \texttt{NLIE\_numerics.nb}.


Alternatively, one can consider the 
problem to find the eigenvalues $e^{\pm2\pi \ii \sigma}$ of the holonomy of $\partial_z-A_{\text{H,CH}}(z)$
along the curve $\gamma$
for fixed 
$\mathscr{E}_{\text{H,CH}}$. This problem is 
sometimes called the direct monodromy problem.
We will show how this problem can be solved by finding the zeros of a function $h(\lambda)$ defined in terms of continued fractions~(\ref{eq:h-definition}).

Parameterizing the eigenvalues of the holonomy as $e^{\pm2\pi \ii \sigma}$ 
may allow us to express the solution in terms of
a function $\sigma(\mathscr{E}, t)$. The definition of  $\sigma(\mathscr{E}, t)$
requires certain choices. 
In order to see this, one may note that the relation between $\si$ and $\mathscr{E}$ becomes very simple
in the limit $t\ra 0$, 
\begin{equation}\label{sigma-prod-limit}
    \sigma(t, \mathscr{E})(1-\sigma(t, \mathscr{E})) = \frac{1}{2}+\mathscr{E}_{\mathrm{H, CH}}-\theta_0^2-\theta^2_t + {\cal O}(t)\,.
\end{equation}
We see that there are infinitely 
many choices for the accessory parameters $\mathscr{E}_{\text{H,CH}}$ defining connections with the 
same monodromy eigenvalues $e^{\pm2\pi \ii \sigma}$. 

Relation \rf{sigma-prod-limit} furthermore 
suggests that different 
accessory parameters $\mathscr{E}_{\text{H,CH}}$ with the same monodromy eigenvalues 
$e^{\pm2\pi \ii \sigma}$ are related by analytic continuation of the function 
$\mathscr{E}_{\text{H,CH}}(\sigma, t)$ with respect to $\si$, at least for small $t$.
It should indeed be possible to define the analytic continuation of $\mathscr{E}_{\text{H,CH}}(\sigma, t)$ 
by modifying the contours 
of integration in the NLIE and in the formula \rf{eq:E-intro}. We leave a detailed investigation of this
analytic continuation to future work.

\section{Solutions to the Heun Equation} \label{HE-section}

Our goal is to construct Floquet solutions to the Heun equation~(\ref{eq:Heun}). These are solutions $F^{\pm}(z)$ that have diagonal monodromy around the cycle denoted by $\gamma$ in Figure~\ref{fig:4sphere}, namely $F^{\pm}(e^{2\pi \ii}z) = e^{\pm2\pi \ii \sigma}F^{\pm}(z)$, for $z$ in the annulus $|t| < |z| <1$. We will fix $t$ with $|t|<1$ throughout.
We will then consider an ansatz of the form 
\begin{equation}\label{eq:Floquet-ansatz}
    F(z) = \sum_{n\in\BZ}c_nz^{\sigma+n} =(z-1)^{\frac{1}{2}-\theta_1}(z-t)^{\frac{1}{2}-\theta_t}\sum_{n\in\BZ}q_n(\sigma)z^{\sigma-\frac{1}{2}+\theta_t+n}\,.
\end{equation}
This produces the following three-term recurrence relation for $q_n$
\begin{equation}\label{eq:recurrence}
    (t+1)\bm\tau(\sigma+n)q_n(\sigma) = t\bm a(\sigma+n)q_{n+1}(\sigma) + \bm d(\sigma+n)q_{n-1}(\sigma)\,,
\end{equation}
where \cite[App. A]{Lisovyy:2021bkm}
\begin{subequations}\label{eq:adtau}
\begin{align}
    \label{eq:taudef} \bm\tau(\lambda) &= \lambda^2 + \frac{1}{t+1}\left[ \vphantom{\frac{1}{2}}(2t(\theta_t-\theta_1)-t-1)\lambda \right. \nonumber \\
    &\qquad\qquad\qquad\;+ \left. \frac{1}{2}+(1-t)\mathscr{E}+t\theta_1(1+\theta_1)-t\theta_t(1+2\theta_1)+(2t-1)\theta_t^2-\theta_0^2-t\theta_\infty^2 \right] \nonumber\\
    &\equiv (\lambda-\tau_1)(\lambda-\tau_2)\,, \\
    \bm a(\lambda) &= (\lambda+\theta_0+\theta_t)(\lambda-\theta_0+\theta_t) \equiv (\lambda+\ii \tfrac{\mu_3}{\hbar} +\tfrac{1}{2})(\lambda+\ii\tfrac{\mu_4}{\hbar} +\tfrac{1}{2})\,, \\
    \bm d(\lambda) &= (\lambda-\theta_1-\theta_\infty-1)(\lambda-\theta_1+\theta_\infty-1) \equiv (\lambda+\ii \tfrac{\mu_1}{\hbar} -\tfrac{1}{2})(\lambda+\ii \tfrac{\mu_2}{\hbar} -\tfrac{1}{2})\,. 
\end{align}
\end{subequations}
Our strategy will be to construct Floquet solutions to the Heun equation by first finding solutions to the difference equation 
\begin{equation} \label{eq:Baxter-generic}
    (t+1)\boldsymbol{\tau}(\lambda)Q(\lambda)= t\boldsymbol{a}(\lambda)Q(\lambda+1) + \boldsymbol{d}(\lambda)Q(\lambda-1)\,,
\end{equation}
which we call the \emph{Baxter equation}. 
The Laurent coefficients of the Floquet solution with monodromy $e^{2\pi \ii \sigma}$, like in Eq.~(\ref{eq:Floquet-ansatz}), will then be given by $q_n(\sigma)=Q(\sigma+n)$, where $Q$ is a solution to the Baxter equation.
Convergence of such a series is a priori not guaranteed, and does not hold for generic values of $\sigma$.
It will turn out that the condition for convergence is precisely the vanishing of the quantum Wronskian, defined as 
   \begin{equation}
    W[Q^+,Q^-](\lambda) \coloneq Q^+(\lambda)Q^-(\lambda+1) - Q^+(\lambda+1)Q^-(\lambda)\,,
\end{equation}
fixing the relation between the Floquet exponent $\sigma$ and the parameters $\theta_i,\tau_j$ of the Baxter equation~\eqref{eq:Baxter-generic}.\footnote{See~\cite{Baerman:2025uzv} for an analogous argument in the case of the Mathieu equation.}

We will approach this problem in three steps.
In Section~\ref{ssecH:Q-existence} we will construct a pair of fundamental solutions to the Baxter equation~\eqref{eq:Baxter-generic} via continued fractions, and determine their poles and asymptotics.
This data will be sufficient to compute their quantum Wronskian, which will ultimately control the allowed values of $\sigma$ which give a convergent Floquet series.
In Section~\ref{ssecH:NLIE} we will show that these functions can be recovered by integral representations in terms of the solutions to the NLIE~\eqref{eq:NLIE-intro}, thereby providing an alternative route to their computation which fixes $\sigma$ and determines the accessory parameter as a function thereof.
In Section~\ref{section:floquet} we then show how these results can be used to compute the Heun functions~\eqref{eq:Floquet-ansatz} and provide a partial solution to both the direct and inverse monodromy problems.

In Section~\ref{AGT-section} we use these results to obtain exact expressions for the semiclassical Virasoro four-point block, from which we extract the full solutions to the direct and inverse monodromy problems in Section~\ref{sec:monodromy}.

\subsection{Fundamental Solutions to the Baxter Equation} \label{ssecH:Q-existence}

As a first step we demonstrate the existence of a pair of ``nice'' independent solutions to the Baxter equation~\eqref{eq:Baxter-generic}.
Since it is of second order, any other solution may be obtained from these as a linear combination where the coefficients are permitted to be periodic functions (quasi-constants).
The basis of choice is fixed uniquely by requiring certain decaying asymptotics along the positive/negative real axis respectively.
This is a very natural choice from the perspective of the Heun equation, as this decay ensures that one solution gives a convergent regular part in the infinite sum~\eqref{eq:Floquet-ansatz}, while the other gives a convergent principal part.
It is then simply a matter of gluing these together in such a way that they still solve the discretized Baxter equation~\eqref{eq:recurrence}.
We therefore establish the following.
\begin{thm} \label{thm:Q-existence}

There exists a pair of fundamental solutions $Q^\pm$ to the Baxter equation~\eqref{eq:Baxter-generic} with the following properties
\begin{enumerate}[(i)]
    \item They are meromorphic functions in $\lambda\in\BC$, with poles only at $\lambda=\theta_1\pm\theta_\infty-\BZ_{\geq0}$ for $Q^+$ and $\lambda=1-\theta_t\pm\theta_0+\BZ_{\geq0}$ for $Q^-$.
    \item As $\abs\lambda\to\infty$, they behave asymptotically as
    \begin{subequations}\label{eq:Q-asymptotics}
    \begin{align}
        Q^+(\lambda) &\sim \lambda^{-2\theta_1-1}\,, &\abs{\arg(+\lambda)}<\pi\,, \\
        Q^-(\lambda) &\sim t^{-\lambda}(-\lambda)^{-2\theta_t-1}\,, &\abs{\arg(-\lambda)}<\pi\,.
    \end{align}
\end{subequations}
\end{enumerate}
\end{thm}
The proof of this theorem follows from an explicit construction via continued fractions, which we briefly outline below.
Let us consider the functions $J^{\pm}(\lambda)$, defined as
\begin{subequations} \label{eq:J-Q-ratio}
\begin{align}
    J^+(\lambda) &= \frac{\bm\tau(\lambda+1)}{\bm d(\lambda+1)}\frac{Q^+(\lambda+1)}{Q^+(\lambda)}\,, \\
    J^-(\lambda) &= \frac{\bm\tau(\lambda)}{t\bm a(\lambda)}\frac{Q^-(\lambda)}{Q^-(\lambda+1)}\,.
\end{align}
\end{subequations}
It follows from the Baxter equation~\eqref{eq:Baxter-generic} that $J^\pm$ satisfy the non-linear Riccati equations
\begin{equation} \label{eq:Riccati}
    1 = J^\pm(\lambda)(t+1-tA(\lambda\pm1)J^\pm(\lambda\pm1))\,,\qquad A(\lambda) = \frac{\bm a(\lambda)\bm d(\lambda+1)}{\bm\tau(\lambda)\bm\tau(\lambda+1)}\,.
\end{equation}
These admit explicit solutions in terms of the continued fractions, which we use to define $J^\pm$ as
\begin{equation} \label{eq:J-contfrac}
    J^\pm(\lambda) = \cfrac{1}{t+1-\cfrac{tA(\lambda\pm1)}{t+1-\cfrac{tA(\lambda\pm2)}{t+1-\dots}}} = \frac{4}{t+1} \K_{n=0}^{\infty}\!\left(\frac{a^\pm_n}{1}\right),
\end{equation}
where $a_0^+=a_0^-=1/4$,  $a^\pm_n = -\frac{t}{(t+1)^2}A(\lambda\pm n)$  for $n \in \mathbb{Z}_{>0}$.

Postponing the question of convergence of these expressions, we would like to reconstruct the functions $Q^\pm$.
Naively, a solution to the first order relation~\eqref{eq:J-Q-ratio} would be to take infinite products of $J^\pm$ with integer shifts and the prefactors stripped off,
however it turns out that this will not converge, as the putative product resembles a divergent harmonic series.
Convergent infinite product expressions for the solutions to the Baxter equation (\ref{eq:Baxter-generic}) are rather
\begin{subequations} \label{eq:Q-product0}
    \begin{align}
         Q^+(\lambda) &= e^{\ga(2\theta_1+1)}
    \prod_{n=1}^\infty \frac{\bm\tau(\lambda+n)}{\bm d(\lambda+n)}\frac{e^{-\frac{1}{n}(2\theta_1+1)}}{J^+(\lambda+n-1)}
    \,, \\
    Q^-(\lambda) &= t^{-\la}e^{\ga(2\theta_t+1)}
    \prod_{n=1}^\infty \frac{\bm\tau(\lambda-n)}{\bm a(\lambda-n)}\frac{e^{-\frac{1}{n}(2\theta_t+1)}}{J^-(\lambda-n)}
    \,.
    \end{align}
\end{subequations}
where $\gamma$ is the Euler-Mascheroni constant.

Having outlined the strategy, it remains to prove
\begin{itemize}
    \item Convergence of the continued fractions~\eqref{eq:J-contfrac}. 
    \item Convergence of the infinite product~\eqref{eq:Q-product0}. 
    \item Analyticity and decay, as stated in conditions \emph{(i)} and \emph{(ii)} in Theorem~\ref{thm:Q-existence}. 
\end{itemize}
Let us then proceed with the first step.
While we will not be able to prove convergence on the whole complex plane, it will be sufficient to obtain it sufficiently far away from an infinite set of discrete points, and analytically continue the result, as made precise in the following lemma.

\begin{lem}\label{lem:J-convergence}
For $M>0$, let $\mathscr{C}_M$ be the domain
\begin{equation}\label{eq:C-domain}
    \mathscr{C}_M \coloneq \left\{t \in \mathbb{C}: \abs*{\frac{t}{(t+1)^2}}< \frac{1}{4M} \;\text{and}\; |t| < 1\right\}.
\end{equation}
There exists a radius $R(M)>0$ such that the continued fractions $J^{\pm}(\lambda)$ defined by Equation~\eqref{eq:J-contfrac} converge uniformly for $t \in \mathscr{C}_M$ and $\lambda \in \mathscr{D}^\pm_M$ respectively, where 
\begin{subequations}\label{eq:D-def}
    \begin{align}
     \mathscr{D}^+_M&\coloneq \mathbb{C} \setminus \left[\bigcup_{n=1}^{\infty} D_{R(M)}(\tau_1-n) \cup D_{R(M)}(\tau_2-n)\right], \\
      \mathscr{D}^-_M&\coloneq \mathbb{C} \setminus \left[\bigcup_{n=0}^{\infty} D_{R(M)}(\tau_1+n) \cup D_{R(M)}(\tau_2+n)\right],
\end{align}
\end{subequations}
and we denote by $D_{R}(z_0)$ the open disc of radius $R$ centered at $z_0$.
Moreover, one has
\begin{equation}\label{eq:lim-con-frac}
    \lim_{\stack{\abs{\lambda} \rightarrow \infty}{\lambda \in \mathscr{D}^{\pm}}} J^{\pm}(\lambda)=1\,, \qquad t \in \mathscr{C}_M\,.
\end{equation}
\end{lem}
\begin{proof}
Having fixed $M> 0$, one can find a radius $R(M)$ such that, for every $n \in \mathbb{Z}_{>0}$
\begin{align}\label{eq:A-bound}
    |A(\lambda\pm n)|\leq M\,, \qquad \text{for every} \;\lambda \in \mathscr{D}^\pm_M\,,
\end{align}
Then, when $t \in \mathscr{C}_M$, one has $|a^{\pm}_n| \leq \tfrac{1}{4}$ for every $n\in \mathbb{Z}_{\geq0}$. Thus, uniform convergence is ensured by Worpitzky theorem (see e.g.\cite{Lorentzen-Waadeland}).
Finally, due to the uniform convergence on $\lambda \in\mathscr{D}^{\pm}_M$ and $t \in \mathscr{C}_M$, one is allowed to pass the limit~(\ref{eq:lim-con-frac}) inside the continued fractions~\eqref{eq:J-contfrac}. Clearly,  \mbox{$\lim_{|\lambda| \rightarrow \infty} A(\lambda)=1$} in all directions in the complex plane therefore we can compute the limit
\begin{align}
 &\lim_{N \rightarrow\infty} \cfrac{1}{t+1-\cfrac{t}{t+1-\cfrac{t}{t+1-\dots}}} \qquad(N \;\text{fraction lines}) \\ \nonumber
    &= \lim_{N \rightarrow\infty}1- \frac{t^N}{\sum_{i=0}^N t^i} = 1\,,
\end{align}
where we have used that $\abs{t}<1$ in the last equality.
\end{proof}
\begin{figure}[ht]
    \centering

    \begin{subfigure}[t]{0.42\textwidth}
        \centering
        \begin{tikzpicture}[scale=2]
            
\def\xmin{-2.5}
\def\xmax{1.0}
\def\ymin{-1.3}
\def\ymax{1.3}

\def\r{0.3}

\coordinate (A) at (0.15,0.45);
\coordinate (B) at (-0.05,-0.50);

\fill[green!20,even odd rule]
(\xmin,\ymin) rectangle (\xmax,\ymax)

($ (A)+(-1,0) $) circle (\r)
($ (A)+(-2,0) $) circle (\r)

($ (B)+(-1,0) $) circle (\r)
($ (B)+(-2,0) $) circle (\r);

\draw[dashed,thick]
(-0.4,\ymin) -- (-0.4,\ymax);

\draw[dashed,thick]
(0.6,\ymin) -- (0.6,\ymax);


\foreach \P in {A}
{
    \draw[dashed] (\P) circle (\r);
    \draw ($(\P)+(-1,0)$) circle (\r);
    \draw ($(\P)+(-2,0)$) circle (\r);
}

\foreach \P in {B}
{
    \draw[dashed] (\P) circle (\r);
    \draw ($(\P)+(-1,0)$) circle (\r);
    \draw ($(\P)+(-2,0)$) circle (\r);
}

\fill (A) circle (0.02);
\node[above, font=\tiny] at (A) {$\tau_1$};

\fill (B) circle (0.02);
\node[above left, font=\tiny] at (B) {$\tau_2$};

\foreach \k in {1,2}{
    \fill ($(A)+(-\k,0)$) circle (0.02);
    \node[above, font=\tiny] at ($(A)+(-\k,0)$)
        {$\tau_1-\k$};
}
\foreach \k in {1,2}{
    \fill ($(B)+(-\k,0)$) circle (0.02);
    \node[above, font=\tiny] at ($(B)+(-\k,0)$)
        {$\tau_2-\k$};
}

\draw[->,thick] (\xmin,0) -- (\xmax+0.3,0)
node[above] {$\Re \lambda$};

\draw[->,thick] (0,\ymin) -- (0,\ymax+0.1)
node[above] {$\Im \lambda$};
        \end{tikzpicture}
        \caption{Domain $\mathscr{D}^+_M$.}
        \label{fig:Dplus}
    \end{subfigure}
    \hfill
    \begin{subfigure}[t]{0.48\textwidth}
        \centering
        \begin{tikzpicture}[scale=2]
            
\def\xmax{2.8}
\def\xmin{-0.6}
\def\ymin{-1.3}
\def\ymax{1.3}

\def\r{0.3}

\coordinate (A) at (0.15,0.45);
\coordinate (B) at (-0.05,-0.50);

\fill[red!20,even odd rule]
(\xmin-0.2,\ymin) rectangle (\xmax-0.2,\ymax)

(A) circle (\r)
($ (A)+(1,0) $) circle (\r)
($ (A)+(2,0) $) circle (\r)

(B) circle (\r)
($ (B)+(1,0) $) circle (\r)
($ (B)+(2,0) $) circle (\r);

\draw[dashed,thick]
(-0.4,\ymin) -- (-0.4,\ymax);

\draw[dashed,thick]
(0.6,\ymin) -- (0.6,\ymax);


\foreach \P in {A}
{
    \draw (\P) circle (\r);
    \draw ($(\P)+(1,0)$) circle (\r);
    \draw ($(\P)+(2,0)$) circle (\r);
}

\foreach \P in {B}
{
    \draw (\P) circle (\r);
    \draw ($(\P)+(1,0)$) circle (\r);
    \draw ($(\P)+(2,0)$) circle (\r);
}

\fill (A) circle (0.02);
\node[above right, font= \tiny] at (A) {$\tau_1$};

\fill (B) circle (0.02);
\node[below left, font= \tiny] at (B) {$\tau_2$};
\foreach \k in {1,2}{
    \fill ($(A)+(+\k,0)$) circle (0.02);
    \node[above, font=\tiny] at ($(A)+(+\k,0)$)
        {$\tau_1+\k$};
}
\foreach \k in {1,2}{
    \fill ($(B)+(+\k,0)$) circle (0.02);
    \node[above, font=\tiny] at ($(B)+(+\k,0)$)
        {$\tau_2+\k$};
}

\draw[->,thick] (\xmin-0.2,0) -- (\xmax+0.1,0)
node[above] {$\Re \lambda$};

\draw[->,thick] (0,\ymin) -- (0,\ymax+0.1)
node[above] {$\Im \lambda$};
        \end{tikzpicture}
        \caption{Domain $\mathscr{D}^-_M$.}
        \label{fig:Dminus}
    \end{subfigure}

    \caption{Domains of convergence $\mathscr{D}^{\pm}_M$ (in green and red respectively) of the continued fractions $J^{\pm}(\lambda)$. The vertical dashed lines indicate the strip $ S\left(-\frac{1}{2}+s, \frac{1}{2}+s\right)$ introduced in Eq.~(\ref{eq:tau-constraint}).}
    \label{fig:Dplusminus}
\end{figure}
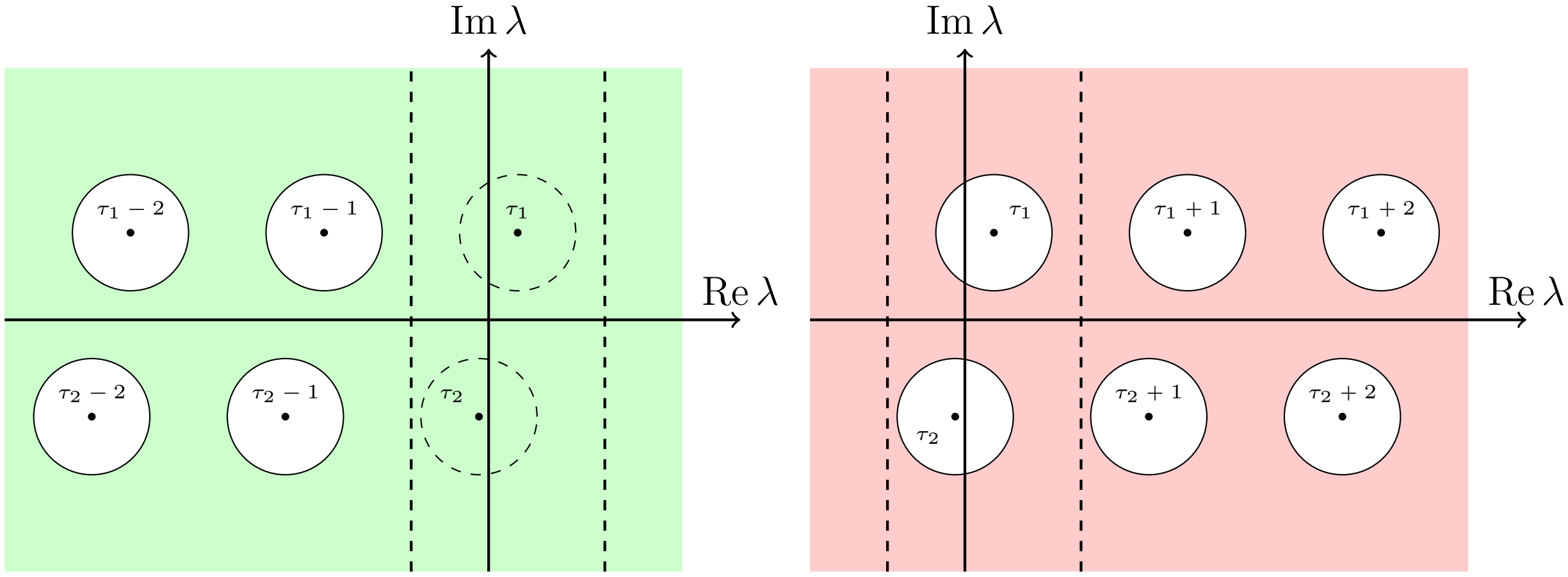

While the conditions on $t$ and $\lambda$ required for the convergence of the continued fractions may seem restrictive, one may
use the Riccati equations \rf{eq:Riccati} to extend the definition 
to the rest of the complex plane.

\begin{lem} \label{lem:Q-convergence}
    The infinite products~\eqref{eq:Q-product0} converge absolutely and locally uniformly in $\lambda$ on the domain of 
    convergence of the continued fractions~\eqref{eq:J-contfrac} (see Lemma~\ref{lem:J-convergence}). 
\end{lem}
\begin{proof}

For brevity, we will restrict our attention to the case of $Q^+$, with $Q^-$ being analogous.
Let us first consider a single factor in (\ref{eq:Q-product0})
\begin{equation}
    \frac{\bm\tau(\lambda)}{\bm d(\lambda)}\frac{1}{J^+(\lambda-1)}
\end{equation}
It is evidently singular at $\lambda=1+\theta_1\pm\theta_\infty-n$ as expected, and potentially at any zeros of $J^+(\lambda-1)$.
For the latter, it follows from the Riccati equation that
\begin{equation} \label{eq:J-poleszeros}
    J^+(\lambda-1)=0 \quad\implies\quad A(\lambda)=\infty \;\lor\; J^+(\lambda)=\infty\,.
\end{equation}
The former corresponds to $\lambda=\tau_i,\tau_i-1$, $i=1,2$; however since $A(\tau_i-1)J^+(\tau_i-1)$ is finite due to the vanishing of $J^+(\tau_i-1)$, the only pole occurs at $\lambda=\tau_i$, which are precisely canceled by the zeros of $\bm\tau(\lambda)$. 
For the second case, there is no cancellation at the level of the individual factor, however it follows immediately from~\eqref{eq:J-poleszeros} that $(J^+(\lambda-1)J^+(\lambda))^{-1}$ is finite at any such zero of $J^+$.
Therefore we conclude that the product will be regular (aside from the expected poles), provided that it converges.

Let us now address this point.
Using the Riccati equation~\eqref{eq:Riccati} and the limit (\ref{eq:lim-con-frac}),  it is straightforward to expand $J^+(\lambda)$ around $|\lambda|\rightarrow \infty$ to obtain
\begin{equation} \label{eq:J-asymptotics-1}
    J^+(\lambda+n) = 1 + \frac{2t(\theta_t-\theta_1)}{1+t}n^{-1}+{\cal O}(n^{-2})\,,\qquad n\to+\infty\,.
\end{equation}
From here it is clear that had we not inserted the regulator, the infinite product would have behaved like $\prod_n (1+cn^{-1})\sim\exp c\sum_nn^{-1} $ at large $n$, which is evidently divergent.
However from the regularizing factor we get
\begin{equation}
    \frac{\bm\tau(\lambda+n)}{\bm d(\lambda+n)}e^{-\frac{1}{n}(2\theta_1+1)} = 1 + \frac{2t(\theta_t-\theta_1)}{1+t}n^{-1} + {\cal O}(n^{-2})\,,
\end{equation}
precisely canceling the contribution from $J^+$ such that
\begin{equation} \label{eq:Q-factor-asymptotics}
    \frac{\bm\tau(\lambda+n)}{\bm d(\lambda+n)}\frac{e^{-\frac{1}{n}(2\theta_1+1)}}{J^+(\lambda+n-1)}
    = 1 + {\cal O}(n^{-2})\,,
\end{equation}
which implies absolute convergence of the infinite product.
Uniformity follows from uniformity of the asymptotics~\eqref{eq:J-asymptotics-1} proved in Appendix~\ref{uniform-asymptotics-section} and a Weierstrass M-test~\cite{Whittaker_Watson_2021}.
\end{proof}
It remains to show that the functions $Q^\pm$ indeed satisfy the properties stated in Theorem~\ref{thm:Q-existence}. The analytic properties are the content 
of the following lemmas. 
\begin{lem} \label{lem:Q-poles}
    The functions $Q^\pm$ defined in Equation~\eqref{eq:Q-product0} are meromorphic in $\lambda\in\BC$, with poles only at 
   $\lambda= \theta_1 \mp \theta_\infty-\mathbb{Z}_{\geq 0}$
    for $Q^+$ and
  $\lambda= 1-\theta_t\pm\theta_0 +\mathbb{Z}_{\geq 0}$
    for $Q^-$. 
\end{lem}
\begin{proof}
As established in Lemma~\ref{lem:Q-convergence}, the infinite products~\eqref{eq:Q-product0} are absolutely convergent when evaluated sufficiently far from the poles of $A(\lambda\pm n)$, $n\in\BZ_{>0}$ respectively.
In particular this implies that for sufficiently large (but finite) $\ell>0$, there exists a strip 
\begin{equation}
    S^\pm_\ell = \{ \lambda\in\BC \,|\, \ell-1\leq\pm\Re\lambda<\ell+1 \}\,,
\end{equation}
in which $Q^\pm$ is analytic (since $\ell$ can also be taken large enough to avoid the poles coming from $\bm d(\lambda+n)^{-1}$ or $\bm a(\lambda-n)^{-1}$ respectively).
Since the value of $Q^\pm$ at any point outside this strip may be computed by applying the Baxter equation~\eqref{eq:Baxter-generic} a finite number of times, the only poles can be those coming from $\bm d^{-1}$ or $\bm a^{-1}$ respectively.
\end{proof}
The asymptotics can then be computed directly.
\begin{lem} \label{lem:Q-asymptotics}

Let $0<\varepsilon<\pi$ and $t\in \mathscr{C}_M$.
As $\abs\lambda\to\infty$, $Q^\pm$ behave asymptotically as
    \begin{subequations}\label{eq:Q-fn-asymptotics}
     \begin{align}
        Q^+(\lambda) &\sim \lambda^{-2\theta_1-1}\,, &\abs{\arg(+\lambda)}<\pi\,, \\
        Q^-(\lambda) &\sim t^{-\lambda}(-\lambda)^{-2\theta_t-1}\,, &\abs{\arg(-\lambda)}<\pi\,.
    \end{align}
\end{subequations}
This holds as $|\la|\rightarrow \infty$ along any path compatible with the angular constraints above.
\end{lem}
\begin{proof}
    It is convenient to note that the functions $Q^\pm$ can also be represented as
    \begin{subequations} \label{eq:Q-product}
    \begin{align}
        Q^+(\lambda) &= \frac{G^+(\lambda)}{\prod_{i=1}^2\Gamma(1+\lambda-\la_i)}\prod_{n=0}^\infty \frac{\bm\tau(\lambda+n+1)}{\bm\la(\lambda+n+1)}\frac{1}{J^+(\lambda+n)}\,, \\
        Q^-(\lambda) &= t^{-\lambda}\frac{G^-(\lambda-1)}{\prod_{i=1}^2\Gamma(1-\lambda+\la_i)} \prod_{n=0}^\infty \frac{\bm\tau(\lambda-n-1)}{\bm\la(\lambda-n-1)}\frac{1}{J^-(\lambda-n-1)}\,,
    \end{align}
    \end{subequations}
    where
    \begin{equation} \label{eq:G-def}
        G^+(\lambda) = \prod_\pm\Gamma(\lambda-\theta_1\pm\theta_\infty)\,,\qquad G^-(\lambda-1) = \prod_\pm\Gamma(1-\lambda-\theta_t\pm\theta_0)\,,
    \end{equation}
    and $\bm\lambda(\lambda) = (\lambda-\lambda_1)(\lambda-\lambda_2)$ with $\lambda_1+\lambda_2=1$.
    Equality of~\eqref{eq:Q-product0} with~\eqref{eq:Q-product} follows from the Weierstrass product formula for the Gamma function, and the expression~\eqref{eq:Q-product} converges uniformly as $\abs{\lambda}\to\infty$ with $\abs{\arg(\pm\lambda)}\leq\pi-\varepsilon$ respectively.
    The asymptotics then follow immediately by observing that the infinite products in Equation~\eqref{eq:Q-product} 
    tend to $1$ as $\abs\lambda\to \infty$ in the same sectors due to uniform convergence, which allows us to pass the limit inside the products and use~(\ref{eq:lim-con-frac}) along with Stirling's approximation for the Gamma functions.
\end{proof}
As these asymptotics do not hold in the entire complex plane, we cannot have convergence of the Floquet series~\eqref{eq:Floquet-ansatz} for any value of $\sigma$. The values of $\sigma$ yielding convergent Floquet 
series are the zeros of the quantum Wronskian, computed in the following proposition.

\begin{propn} \label{propn:qW}~
\begin{enumerate}
    \item Given a pair of fundamental solutions $Q^\pm$ of the Baxter equation having the properties stated  in Theorem~\ref{thm:Q-existence}, the quantum Wronskian of the solutions  defined in~\eqref{eq:Q-product0} has the form
    \begin{equation} \label{eq:qWpropn}
        W[Q^+, Q^-](\lambda) = \frac{(-1)^{\sigma_1+\sigma_2-1}}{\pi^2}(1-t)t^{-\lambda-1}G^+(\lambda)G^-(\lambda)\,\prod_{i=1}^{2}\sin\pi(\lambda-\sigma_i)\,,
    \end{equation}
    where $(\sigma_1,\si_2)$ is a pair of complex numbers satisfying $\sigma_1+\sigma_2\in\BZ$, defined through the formula above 
    up to integer shifts and $G^\pm$ are defined in Eq.~\eqref{eq:G-def}.
    \item Conversely, given two functions $Q^\pm_{\bm\sigma}$ having the analytic properties stated in Theorem~\ref{thm:Q-existence}, and satisfying~\eqref{eq:qWpropn}, the functions $Q^\pm_{\bm\sigma}$  solve a Baxter equation of the form
    \begin{equation}
      (t+1)  \bm\tau_{\bm\sigma}(\lambda)Q^\pm_{\bm\sigma}(\lambda) = t\bm a(\lambda)Q^\pm_{\bm\sigma}(\lambda+1) + \bm d(\lambda)Q^\pm_{\bm\sigma}(\lambda-1) \,,
    \end{equation}
    where $\bm\tau_{\bm\sigma}$ is a monic polynomial of degree two.
\end{enumerate}

\end{propn}
\begin{proof}~

\emph{(a)}
The proof of this statement follows the strategy for evaluating Hill's determinant used in e.g.~\cite{Whittaker_Watson_2021,Gutzwiller:1981by}.
We first observe that it follows from the Baxter equation~\eqref{eq:Baxter-generic} that the quantum Wronskian satisfies the first-order linear difference equation
\begin{equation} \label{eq:qW-difference}
    W(\lambda+1) = \frac{\bm d(\lambda+1)}{t\bm a(\lambda+1)}W(\lambda)\,.
\end{equation}
This can be solved explicitly up to multiplication by a quasi-constant, that is we can write
\begin{equation}
    W(\lambda) = (1-t)t^{-\lambda-1}G^+(\lambda)G^-(\lambda)\frac{\prod_{i=1}^{2}\sin\pi(\lambda-\sigma_i)}{\pi^2}P(\lambda)\,,
\end{equation}
where $P(\lambda+1) = P(\lambda)$.
We can then make use of the analytic properties of $Q^\pm$ established in Theorem~\ref{thm:Q-existence}.
First we note that since $Q^\pm$ only have the poles of $G^+(\lambda)$ and $G^-(\lambda-1)$ respectively, the function $P(\lambda)$ must be entire except for potential poles at $\sigma_i+\BZ$.
Second, it follows from the asymptotics of $Q^\pm$ that $P(\lambda)$ is bounded and tends to a constant as $\abs{\Im \lambda}\to \infty$.
Under these circumstances it is easy to verify\footnote{E.g. by using $\oint d\log P=0$ on a large rectangle of width one, whose vanishing follows from periodicity and constant asymptotics.} that the number of zeros in any given strip $\ell\leq\Re\lambda<\ell+1$ must equal the number of poles, in this case two.
Therefore we may pick $\sigma_i$ to be the zeros of $W(\lambda)$, such that $P(\lambda)$ is entire.
By a variant of Liouville's theorem~\cite{Levin1980Distribution} we infer that $P(\lambda)$ must be a constant.
To determine its value we can compute
\begin{equation}
    \lim_{\Im\lambda\to\pm\infty}P(\lambda) = -e^{\pm\pi\ii(\sigma_1+\sigma_2)}\,,
\end{equation}
which is only consistent if $\sigma_1+\sigma_2\in\BZ$.
This concludes the proof of the first part.

\emph{(b)}
Now suppose that we are given two functions $Q^\pm_{\bm\sigma}$ whose quantum Wronskian is given by~\eqref{eq:qWpropn}, and which satisfy the properties outlined in Theorem~\ref{thm:Q-existence}.
Using the difference equation~\eqref{eq:qW-difference} we can compute

\begin{equation} \label{eq:baxter-sigma}
    t\bm a(\lambda)Q^\pm_{\bm\sigma}(\lambda+1) + \bm d(\lambda)Q^\pm_{\bm\sigma}(\lambda-1) = (t+1)\bm\tau_{\bm\sigma}(\lambda)Q^\pm_{\bm\sigma}(\lambda)\,,
\end{equation}
where
\begin{equation}
    \bm\tau_{\bm\sigma}(\lambda) = \frac{Q^+_{\bm\sigma}(\lambda-1)Q^-_{\bm\sigma}(\lambda+1) - Q^+_{\bm\sigma}(\lambda+1)Q^-_{\bm\sigma}(\lambda-1)}{(t+1)W(\lambda)}\bm d(\lambda)\,,
\end{equation}
which follows by using~\eqref{eq:qW-difference} to eliminate the factor $t\bm a(\lambda)$ from the left hand side.
It is then straightforward to verify using the analytic properties of $Q^\pm$ that $\bm\tau_{\bm\sigma}$ can only have poles at the zeros of $W$, which in turn are canceled by the numerator (see~\cite[App. C.1]{Kozlowski:2010tv} for an analogous argument).
Additionally, the asymptotics of $Q^\pm$ imply $\bm\tau_{\bm\sigma}(\lambda)\sim\lambda^2$ away from the real line, from which we conclude that $\bm\tau_{\bm\sigma}$ must be a monic quadratic polynomial.
The linear term can be read off by substituting the asymptotics of $Q^\pm$ into the left hand side of the Baxter equation~\eqref{eq:baxter-sigma}, and indeed matches~\eqref{eq:taudef}.
\end{proof}

\subsection{Integral Representation and NLIE} \label{ssecH:NLIE}

In this section we will show that the solutions to the Baxter equation found by continued fractions and infinite products as in (\ref{eq:Q-product0}) admit integral representations in which the integrand contains the solution of a Non-Linear Integral Equation (NLIE). This equation takes as input a pair of zeros of the quantum Wronskian $\sigma_{1,2}$. We will first show how to define such a pair unambiguously.
Let us define
\begin{equation}\label{h-def-Q}
    h(\la)\coloneq 1-\frac{Q^+(\la+1)Q^-(\la)}{Q^+(\la)Q^-(\la+1)} = \frac{W(\lambda)}{Q^+(\lambda)Q^-(\lambda+1)}\,.
\end{equation}
Using the relation~\eqref{eq:J-Q-ratio}, it is easy to infer that $h(\la)$ can be expressed purely in terms of the continued fractions
\begin{equation}\label{eq:h-definition}
    h(\lambda) = 1-tA(\lambda)J^+(\lambda)J^-(\lambda)\,.
\end{equation}
We can now argue that the zeros of $h(\la)$ are in one-to-one correspondence with the zeros of $W(\lambda)$.
By Equation~\eqref{eq:J-Q-ratio} vanishing of $Q^+(\lambda)$ away from the zeros of $\bm d(\lambda)$ implies vanishing of $J^+(\lambda-1)$, which by the Riccati equation must correspond to $J^+(\lambda)=\infty$ or $A(\lambda)=\infty$.
Since both of these terms appear in $h$, we conclude that there do not need to be zeros of $W$ at the zeros of $Q^+$. 
An analogous argument holds for $Q^-$.
Therefore $h(\lambda)=0\iff W(\lambda)=0$.

To fix an origin in the lattice of zeros of the quantum Wronskian, we now prove the following
\begin{lem}\label{lemma-sigma-limit}
    There exist two zeros $\sigma_{1,2}(t, \mathscr{E})$ of $h(\lambda)$ defined by (\ref{eq:h-definition}) such that
\begin{equation}
      \label{eq:sigma-limit} 
 \lim_{t\rightarrow0}\sigma_i(\mathscr{E},t)=\tau_i \qquad i=1,2\,.
      \end{equation}
\end{lem}
\begin{proof}
It follows from Worpitzky theorem \cite{Lorentzen-Waadeland} that one has
\begin{equation} \label{eq:J-inequality}
    \abs{J^{\pm}(\lambda)} \leq \abs*{\frac{2}{t+1}}\,, \qquad \lambda \in \mathscr{D}^{\pm}_M\,,\quad t\in \mathscr{C}_M\,.
\end{equation}
Therefore, under the same constraint on $t$ and $\lambda$ one has
\begin{equation}\label{eq:h-inequality}
    \abs{tA(\la)J^+(\la)J^-(\la)}\leq M \abs*{\frac{4t}{(t+1)^2}}<1\,,
\end{equation}
where in the first inequality we used (\ref{eq:A-bound}) and in the second the definition of $\mathscr{C}_M$ (\ref{eq:C-domain}). It follows that any zero $\sigma$ of $h$ will lie in the complement of $\mathscr{D}_M^+\cap\mathscr{D}^-_M$. Moreover, since we know from the quantum Wronskian (\ref{eq:qWpropn}) that the zeros of $h$ can be written as $\sigma_i+\mathbb{Z}$, where $i=1,2$, then we may define $\sigma_{1,2}(\mathscr{E},t)$ unambiguously such that, for $t \in \mathscr{C}_M$
\begin{equation} \label{eq:sigma-discs}
    \sigma_i(\mathscr{E},t)\in  D_{R(M)}(\tau_1) \cup D_{R(M)}(\tau_2)\,, \qquad i=1,2\,.
\end{equation}
For small $|t|$ one may take $M$ to be large, as follows from 
the definition of $\mathscr{C}_M$ (\ref{eq:C-domain}). Moreover, due to the definition of $\mathscr{D}^{\pm}_M$, it is also clear that, when $M$ tends to infinity, the radius of the discs $R(M)$ tends to zero. It follows that for each $i$, $\sigma _i(\mathscr{E},t)$ must tend to either $\tau_1$ or $\tau_2$ in the $t\rightarrow0$ limit. Next, recalling Proposition \ref{propn:qW}, their sum must be an integer, while $2\tau_i(\mathscr{E}, t=0)$ is generically not.
Thus $\sigma_1(\mathscr{E},t)$ and $\sigma_2(\mathscr{E},t)$ cannot tend to the same $\tau_i$, leading to the statement~(\ref{eq:sigma-limit}).
\end{proof}
Lemma \ref{lemma-sigma-limit} then selects two specific zeros of the quantum Wronskian $\sigma_1, \sigma_2$. Using (\ref{eq:adtau}), it is easy to see that the limit (\ref{eq:sigma-limit}) implies 
\begin{equation}
    \si(\mathscr{E},t)(1-\si(\mathscr{E},t))=\frac{1}{2}+\mathscr{E}-\theta_0^2-\theta_t^2+\CO(t)\,.
\end{equation}
Similarly, it can be easily inferred from (\ref{eq:adtau}) that in the $t\rightarrow0$ limit one has
\begin{equation}
    \tau_1(\mathscr{E}, t)+\tau_2(\mathscr{E},t)=1+\mathcal{O}(t)\,.
\end{equation}
Recalling Proposition \ref{propn:qW} \textit{(a)} we conclude that we must have, for every $t$, $\sigma_1+\sigma_2=1$. 
We may then define $v^{\pm}$ through
\begin{subequations}\label{eq:vplusminusdef}
    \begin{align}
     & Q^+(\lambda) = \frac{G^+(\lambda)}{\prod_{i=1}^2\Gamma(1+(\lambda-\sigma_i))}v^+(\lambda)\,, \\
    &Q^-(\lambda) =  t^{-\lambda}\frac{(1-t)G^-(\lambda-1)}{\prod_{i=1}^2\Gamma(1-(\lambda-\sigma_i))}v^-(\lambda-1)\,,
\end{align}
\end{subequations}
By comparison with (\ref{eq:Q-product}), $v^\pm$ can be expressed as infinite products with $\lambda_i=\sigma_i$ (which is consistent with $\sigma_1+\sigma_2=1$). Furthermore, by comparison with (\ref{h-def-Q}), they also satisfy
\begin{equation}\label{eq:hvv}
    v^+(\lambda)v^-(\lambda)=\frac{1}{h(\lambda)}\,.
\end{equation}
We will now show that, under some restrictions on the accessory parameter $\mathscr{E}$ and $t$, the functions $v^{\pm}$ thus defined can be recovered from the solution to a NLIE. First, let us define an auxiliary function $Y(\lambda)$ by
\begin{subequations}\label{Ydef1}
\begin{align}
  \frac{1}{h(\lambda-\tfrac{1}{2})} = 1+tA_{\bm\sigma}(\la-\tfrac{1}{2})Y(\la)\,, \label{eq:vv=1+tAY} 
 \end{align}
 where, after letting $\boldsymbol{\sigma}(\lambda)\equiv \boldsymbol{\sigma}(\lambda;\mathscr{E},t) 
 \coloneq (\lambda-\sigma_1(\mathscr{E},t))(\lambda-\sigma_2(\mathscr{E},t))$, we define
\end{subequations}
\begin{equation}\label{eq:Asigma-def}
    A_{\bm\sigma}(\lambda) \coloneq \frac{\bm a(\lambda)\bm d(\lambda+1)}{\bm\sigma(\lambda)\bm\sigma(\lambda+1)}\,.
\end{equation}

In order to prove our main result, we will fix a real number $s\in (0,1)$,
and assume that
\begin{equation}\label{eq:tau-constraint}
  t\in \mathscr{C}_M\,\quad  \text{and} \quad D_{R(M)}(\tau_i) \subset S\Big(-\frac{1}{2}+s, \frac{1}{2}+s\Big),
\end{equation}
where $S(a,b)$ is the vertical strip $S(a, b) \coloneq \{\lambda \in \mathbb{C} \,|\, a< \Re \lambda < b\}$. 
Recalling the definition of $\tau_i$, $i=1,2$, one may note that the second condition in \rf{eq:tau-constraint} constrains, in particular, the accessory parameter $\mathscr{E}$. We expect similar results 
to hold more generally.

\begin{thm}\label{mainthm} Assume that $Q^+(\la)$ and $Q^-(\la)$ are fundamental solutions of the Baxter equation 
as considered in Theorem \ref{thm:Q-existence}, with parameters $(t,\mathscr{E},\theta_0,\theta_t,\theta_1,\theta_\infty)$ satisfying the constraint \rf{eq:tau-constraint}.
 The function $Y(\lambda;\mathscr{E},t)$ defined in \rf{Ydef1} is then 
a solution to the non-linear integral equation
    \begin{equation}\label{NLIE-Heun}
        \log Y(\lambda;\mathscr{E},t) = \int_{\ii\BR+s}\frac{d\mu}{\pi\ii}\frac{1}{1-(\lambda-\mu)^2}\log\big(1+tA_{\bm\sigma}(\mu-\tfrac{1}{2})Y(\mu;\mathscr{E},t)\big)\,,
    \end{equation}
    from which the functions $Q^+(\la)$ and $Q^-(\la)$ can be recovered by means of (\ref{eq:vplusminusdef})
 together with 
 \begin{subequations}\label{eq:v-integral}
    \begin{align}
        \label{eq:v+inth}\log v^+(\lambda) - \frac{1}{2}\log(1-t) &=-\fint_{\ii\mathbb{R}+s}\frac{d\mu}{2\pi \ii}\frac{1}{\mu-\lambda-\tfrac{1}{2}}\log(1+tA_{\bm\sigma}(\mu-\tfrac{1}{2})Y(\mu))\,, \\
           \label{eq:v-inth}\log v^-(\lambda-1) + \frac{1}{2}\log(1-t) &= \fint_{\ii\mathbb{R}+s}\frac{d\mu}{2\pi\ii}\frac{1}{\mu-\lambda+\tfrac{1}{2}}\log(1+tA_{\bm\sigma}(\mu-\tfrac{1}{2})Y(\mu))\,,
    \end{align}
    abbreviating $Y(\mu)\equiv Y(\mu;\mathscr{E},t)$,
    with integrals defined by taking the principal part at infinity.
\end{subequations}
\end{thm}

The non-linear integral equation \rf{NLIE-Heun} offers an alternative approach to the 
construction of fundamental solutions to the Baxter equation. 
Whenever a solution $Y(\la;\si,t)$ to the NLIE exists, we can use it to construct a pair of functions
$Q^{\pm}_{\rm\sst NLIE}(\la;\si,t)$  by means of \rf{eq:vplusminusdef}
 and \rf{eq:v-integral}. We will argue that $Q^{\pm}_{\rm\sst NLIE}(\la;\si,t)$ 
 are a pair of fundamental solutions to the Baxter equation.
 
Concerning the existence of solutions to the NLIE we have 
the following result.
\begin{propn}\label{thm:NLIE-sol}
    Consider the non-linear integral equation 
    \begin{equation}\label{NLIE-gen}
	   \log Y(\lambda;\sigma,t) = \int_{\ii \mathbb{R}+s} \frac{d\mu}{\pi \ii}\frac{1}{1-(\lambda-\mu)^2}\log(1+ tA_{\bm\sigma}(\mu-\tfrac{1}{2})Y(\mu;\sigma,t))\,,
    \end{equation}
    where $A_{\bm\sigma}(\lambda)$ is defined as in \eqref{eq:Asigma-def}, assuming $s-\frac{1}{2} < \Re \sigma_i < s + \frac{1}{2}$. If $M_\sigma\in\BR_+$ is such that $\abs{A_{\bm\sigma}(\mu-\frac{1}{2})} \leq M_\sigma$ for all $\mu$ on the contour of integration in \rf{NLIE-gen}, the NLIE admits a unique solution $Y(\lambda;\sigma,t)$ in the space of continuous bounded functions
    \begin{equation}
        \mathcal{B}=\{ Y\in C_0(s+\ii\mathbb{R}) : \|Y\|_\infty \leq 2 \}\,,
    \end{equation}
    for $t\in\mathscr{T}_{M_\sigma}$, where 
    $
        \mathscr{T}_{{M}_\sigma} \coloneq \big\{t \in \mathbb{C}: \abs*{t}< \frac{1}{4M_\sigma}\big\} 
    $.
    The solution $Y(\lambda;\sigma,t)$ furthermore satisfies
    \begin{equation} \label{eq:Y-limit}
        \lim_{\lambda\to\pm\ii\infty} Y(s+\lambda) = \frac{1}{1-t} \,,
    \end{equation}
    and $\log((1-t)Y)\in L^2(s+\ii\BR)$ locally uniformly in all parameters.
\end{propn}
The proof is given in Appendix \ref{appendix:NLIE-sol-proof}. 
From $Y(\lambda;\sigma,t)$ one may define functions $Q^\pm_{\rm\sst NLIE}(\lambda;\sigma,t)$
by means of  \eqref{eq:vplusminusdef} 
and \eqref{eq:v-integral}.
We expect that the analytic properties of $Q^\pm_{\rm\sst NLIE}(\lambda;\sigma,t)$
can be deduced from the NLIE using arguments analogous to \cite[App. C.1]{Kozlowski:2010tv}. 
Proposition \ref{propn:qW} should then allow us to prove
that the functions $Q^\pm_{\rm\sst NLIE}(\lambda;\sigma,t)$  
satisfy the Baxter equation. 
It follows from Theorem \ref{mainthm} that 
\begin{equation}\label{QNLIE=Q}
Q^{\pm}_{\rm\sst NLIE}(\la;\si(\mathscr{E},t),t)=Q^{\pm}(\la;\mathscr{E},t).
\end{equation}
It should be possible to 
extend the validity of \rf{QNLIE=Q} significantly by analytic continuation.
\begin{cor} \label{cor:analyticity}
    The functions $Y$ and $v^\pm$ are analytic in all parameters $(t,\sigma,\theta_0,\theta_t,\theta_1,\theta_\infty)$ whenever the NLIE~\eqref{NLIE-Heun} is contractive (cf. Appendix~\ref{appendix:NLIE-sol-proof}).
\end{cor}
\begin{proof}
    For $Y$ this follows automatically from the proof of Proposition~\ref{thm:NLIE-sol}, since every finite iterand starting from $Y_0=(1-t)^{-1}$ is holomorphic, and the iteration converges uniformly in all parameters.
    For $v^\pm$ it follows from analyticity of the integrand in Eq.~\eqref{eq:v-integral} and uniformity of the $L^2$-norm of $\log((1-t)Y)$, which allows us to show that the limit from a proper to improper integral converges uniformly after splitting off the principal value piece.
\end{proof}

\subsection{Floquet Solutions to the Heun Equation}\label{section:floquet}

The following proposition defines two Floquet bases, ${\bf F}^{\pm}(z)= (F^{\pm}_1(z), F^{\pm}_2(z))$ of solutions to the Heun equation~(\ref{eq:Heun}). These have diagonal monodromy around the cutting curve $\gamma$ in Figure \ref{fig:4sphere}, with eigenvalues $e^{2\pi \ii \sigma_i}$.
\begin{propn}\label{prop:floquet}
    The Floquet series
    \begin{align}\label{eq:Floquet-def}
          F^\pm_i(z) =  (z-1)^{\frac{1}{2}-\theta_1}(z-t)^{\frac{1}{2}-\theta_t}\sum_{n\in\BZ}Q^{\pm}(\sigma_i+n)z^{\sigma_i-\frac{1}{2}+\theta_t+n}\,,
    \end{align}
are absolutely convergent on the annulus $|t| <|z|<1$ if and only if $\sigma_i$ are zeros of the quantum Wronskian (\ref{eq:qWpropn}). Moreover, $F^\pm_i(z)$ are solutions to the Heun equation~(\ref{eq:Heun}). 
\end{propn}
\begin{proof}
It follows from the quantum Wronskian~(\ref{eq:qWpropn}) that whenever $W(\sigma_i)=0$ we have that
\begin{equation}\label{eq:eta-def}
    \frac{Q^+(\sigma_i+n)}{Q^-(\sigma_i+n)}=e^{2\pi \ii \eta_i}\,,
\end{equation}
is a constant independent of $n$.  Hence, it follows from the asymptotics~(\ref{eq:Q-asymptotics}) that
\begin{equation}
    Q^{\pm}(\sigma_i+n) \sim 
    \begin{cases}
        (\sigma_i+n)^{-2\theta_1-1}\,, & n \to+\infty\,, \\
        t^{-(\sigma_i+n)} (\sigma_i+n)^{-2\theta_t-1}\,, & n \to-\infty\,.
    \end{cases}
\end{equation}
Since the coefficients do not grow exponentially, the series is absolutely convergent, with radius of convergence given by $\abs{t}<\abs{z}<1$.
The converse statement follows from uniqueness of the Floquet solutions.
\end{proof}
One can therefore construct solutions to the Heun equation with a fixed diagonal monodromy $e^{2\pi\ii \sigma_i}$ by
\begin{enumerate}
    \item Solving the NLIE (\ref{NLIE-Heun});
    \item Computing the solutions to the Baxter equation (\ref{eq:Baxter-generic}) via (\ref{eq:v-integral}) and (\ref{eq:vplusminusdef});
    \item  Computing the Floquet series (\ref{eq:Floquet-def}).
\end{enumerate}
Therefore, the NLIE achieves a solution to the variant of the Riemann-Hilbert problem formulated above, allowing us to construct a basis of solutions to the Heun equation with prescribed diagonal monodromy $\operatorname{diag}(e^{2\pi \ii\si},e^{-2\pi \ii\si})$ around the cutting curve $\gamma$ in Figure \ref{fig:4sphere}. 
This can be made explicit as follows.

\begin{cor} \label{cor:matone}
    For fixed $\sigma$, and under the constraint (\ref{eq:tau-constraint}), the accessory parameter $\mathscr{E}$ of the Heun equation is given by
    \begin{equation}\label{Matone-relation}
        \mathscr{E}(t,\sigma,\theta_j) = \fint_{\ii \mathbb{R}+s}\frac{d\mu}{2\pi\ii} \log[(1+tA_{\bm{\sigma}}(\mu-\tfrac{1}{2})Y(\mu))(1-t)] - \frac{1}{2}\sum_{i=1}^2\sigma_i^2 - f(t,\theta_j)\,,
    \end{equation}
    where $f(t,\theta_j)$ is given by
    \begin{equation}\label{eq:fthetadef}
        f(t,\theta_j) =-\theta_t(2\theta_1+\theta_t)-\theta_0^2+\frac{1}{2}+\frac{2\theta_t\theta_1-\frac{1}{2}}{1-t}\,.
    \end{equation}
\end{cor}

It follows from \rf{QNLIE=Q} that the map $\si\mapsto \mathscr{E}(\si,t)$ defined in this way inverts the
direct monodromy map $\mathscr{E}\mapsto \si(\mathscr{E},t)$. 
This has been proven here under the conditions of Theorem \ref{mainthm}, but one should be able to extend the validity of this result significantly by analytic continuation. We will leave a more detailed analysis of this issue to further studies. 
\begin{rem}
    Using the Baxter equation~\eqref{eq:Baxter-generic} it is in principle possible to compute $\bm\tau(\lambda)$ (and therefore $\mathscr{E}$) from $v^\pm$ evaluated at a finite set of points using polynomial interpolation.
    As a result, the accessory parameter inherits all of the analyticity properties claimed in Corollary~\ref{cor:analyticity}.
\end{rem}
For future use, let us first note that
the limit $t\rightarrow 0$ of the Floquet solutions $F^\pm_i$ defined by (\ref{eq:Floquet-def}) can be 
computed explicitly. If we leave $\sigma_i$ fixed, we find
\begin{subequations}\label{Flimit}
    \begin{align}
        \label{F+limit} 
        \lim_{t\rightarrow 0}F^+_i(z,t)
        &= N_i^+\,z^{\sigma_i}(z-1)^{\frac{1}{2}-\theta_1}\,{_2F_1}\bigg(
        \begin{matrix}
            \sigma_i-\theta_1+\theta_\infty, \sigma_i-\theta_1-\theta_\infty \\ 2\sigma_i
        \end{matrix} 
        \,\bigg|\, z \bigg), \\
        \label{F-limit} 
        \lim_{t\rightarrow 0}F^-_i(w, t)
        &= N_i^-\,w^{-\sigma_i}(1-w)^{\frac{1}{2}-\theta_t}\,{_2F_1}\bigg(
        \begin{matrix}
            1-\sigma_i-\theta_t+\theta_0, 1-\sigma_i-\theta_t-\theta_0 \\ 2-2\sigma_i
        \end{matrix}
        \,\bigg|\, w\bigg), \\
        N_i^+ &= \frac{\Gamma(\sigma_i-\theta_1+\theta_\infty)\Gamma(\sigma_i-\theta_1-\theta_\infty)}{\Gamma(2\sigma_i)} \,, \\
        N_i^- &= (-1)^{\frac{1}{2}-\theta_1}\frac{\Gamma(1-\sigma_i-\theta_t+\theta_0)\Gamma(1-\sigma_i-\theta_t-\theta_0)}{\Gamma(2-2\sigma_i)} \,,
    \end{align}
\end{subequations}
where $w=t/z$.  
The result follows directly from Eq.~\eqref{eq:v-integral} along with continuity of $v^\pm$ at $t=0$ proven in Corollary~\ref{cor:analyticity}.
The hypergeometric functions $_2F_1(a ,b ; c\,|\,z)$ have regular singularities at $z,w=0,1,\infty$ respectively. 

Let us furthermore note that the change of basis matrix $T$ that relates the two Floquet bases~(\ref{eq:Floquet-def}) by ${\bf F}^+(z) = {\bf F}^-(z)T$, can be computed explicitly using the NLIE. Due to (\ref{eq:eta-def}), the matrix $T$ is diagonal: $T=\operatorname{diag}(e^{2\pi \ii \eta_1}, e^{2\pi \ii \eta_2})$ and using (\ref{eq:v-integral}) we find
\begin{align} \label{eq:eta-NLIE}
    2\pi \ii\eta_i ({\sigma},t) &= \sigma_i \log t+\sum_\pm\log \frac{\Gamma(\sigma_i-\theta_1\pm\theta_\infty)}{\Gamma(1-\sigma_i-\theta_t\pm\theta_0)}  -\sum_{j=1}^2\log \frac{\Gamma(1+\sigma_i-\sigma_j)}{\Gamma(1-\sigma_i+\sigma_j)} \nonumber\\ 
    &\quad\;-\int_{\ii\mathbb{R}+s}\frac{d\mu}{2\pi \ii}\left[\frac{1}{\mu-\sigma_i-\tfrac{1}{2}}+\frac{1}{\mu-\sigma_i+\tfrac{1}{2}}\right]\log(1+tA_{\boldsymbol{\sigma}}(\mu-\tfrac{1}{2})Y(\mu))\,.
\end{align}
We will later identify the functions $\eta_i ({\sigma},t)$ defined in \rf{eq:eta-NLIE} 
with certain coordinates on the variety of monodromy data of the Heun equation.

\subsection{A Potential for the Accessory Parameter and Application to CFT}\label{AGT-section}
We are here going to introduce a function $\mathcal{Y}
(\sigma,t)$ allowing us to recover $\mathscr{E}(\si,t)$ as
\begin{equation}
         \label{eq:t-der-S} t \frac{\partial}{\partial t}\mathcal{Y}(\sigma, t)=-\mathscr{E}(\sigma, t)\,.
\end{equation}
To this aim let us define 
 \begin{equation}\label{eq:S-def}
    \mathcal{Y}
(\sigma,t)= \mathcal{Y}^\mathrm{pert}(\sigma,t)+ \mathcal{Y}_0(\sigma)+ \mathcal{Y}^\mathrm{inst}(\sigma,t) + F(t, \theta_j)\,,
\end{equation}
where
\begin{subequations}
    \begin{align}
    \label{eq:S-pert}\mathcal{Y}^\mathrm{pert}(\sigma,t) &= \frac{1}{2}\log t\sum_{i=1}^2\sigma_i^2\,, \\
    \label{eq:S-1-loop} \mathcal{Y}_0(\sigma) &= \sum_{i=1}^2\sum_\pm \left[ \varpi(\sigma_i-\theta_1\pm\theta_\infty) + \varpi(1-\sigma_i-\theta_t\pm\theta_0) \right] - \sum_{i\neq j}\varpi(1+\sigma_i-\sigma_j)\,, \\
    \label{eq:S-inst}\mathcal{Y}^\mathrm{inst}(\sigma,t) &=\fint_{\ii\mathbb{R}+s}\frac{d\mu}{2\pi \ii}\left\{ \frac{\log Y(\mu)}{2}\log\!\left(1+tA_{\boldsymbol{\sigma}}(\mu-\tfrac{1}{2})Y(\mu)\right) \right. \nonumber\\
    &\qquad\qquad\qquad+ \left. \vphantom{\frac{\log Y(\mu)}{2}} \text{Li}_2\!\left(-tA_{\boldsymbol{\sigma}}(\mu-\tfrac{1}{2})Y(\mu)\right) -\mathcal{C}(t) \right\},
\end{align}
\end{subequations}
where we have introduced
\begin{subequations}\label{eq:F,G,C}
    \begin{align}
    &  t \frac{\partial}{\partial{t}}  F(t, \theta_j) = f(t, \theta_j)\,,  \\
    &\mathcal{C}(t) \coloneq  \frac{\log^2(1-t)}{2}+\text{Li}_2\!\left(-\frac{t}{1-t}\right), \\
    &\varpi'(x)= \log \Gamma(x)\,.
\end{align}
\end{subequations}
Note that the integral~(\ref{eq:S-inst}) converges after taking the principal part at infinity as the integrand decays like $1/\mu$, which follows from the limit~\eqref{eq:Y-limit}.
We can prove the following
\begin{propn}\label{prop:gen-fun-opers}
    The function $\mathcal{Y}(\sigma, t)$ defined by Equation~(\ref{eq:S-def}) satisfies the pair of equations
    \begin{subequations}\label{E-eta-S}
    \begin{align}
        \label{eq:sigma-der}\frac{\partial}{\partial \sigma_i}\mathcal{Y}(\sigma, t) &= 2\pi\ii\,\eta_i(\sigma, t)\,,
        \\
      \label{eq:t-der} t \frac{\partial}{\partial t}\mathcal{Y}(\sigma, t)&=-\mathscr{E}(\sigma, t)\,,
    \end{align}
    \end{subequations}
    where $\eta_i(\sigma, t)$ is defined by Equation~(\ref{eq:eta-def}). 
\end{propn}
The proof is analogous to the one in~\cite[App. A]{Baerman:2025uzv}, which we recall in Appendix~\ref{App:gen-fun-opers}.

\begin{rem}
    One of the motivations for interest in the Heun equation is its relation to two-dimensional CFT conformal blocks. As we review in Appendix \ref{App-AGT}, the Heun equation arises as the semiclassical limit of the BPZ equation \cite{Belavin:1984vu} of a  five point conformal block $\mathcal{F}(z)$ (see Eq.~\eqref{eq:F-2}) with primary field insertions at $0,1,t,\infty$ and a degenerate field of Liouville momentum $-b^{-1}/2$ at $z$. When such a limit is taken, the accessory parameter $\mathscr{E}$ must be identified with the logarithmic derivative with respect to $t$ of the semiclassical limit of the four-point conformal block $\mathcal{S}$ (\ref{eq:Matone-rel}). This implies that the functions $\CY$ and $\CS$ can only differ by a function of $\sigma$ which does not depend on $t$.
The remaining freedom can be fixed using the differential equation (\ref{eq:sigma-der}). We will explain 
below how the functions $\eta_i(\sigma, t)$, so far defined as ratios of the two Floquet solutions $F^+_i(z)= e^{2\pi \ii \eta_i}F^-_i(z)$, are related to a Fenchel-Nielsen twist coordinate 
for the space of monodromy data. 

\end{rem}

\subsection{Direct and Inverse Monodromy Problems}\label{sec:monodromy}

The goal of this section is to point out some implications of our main results for the direct and inverse
monodromy problems associated to the Heun equation. 

\subsubsection{Monodromy Data}

The monodromies of the Heun equation define a representation of the fundamental group
of $\mathcal{C}_{0,4}$ within $\mathrm{SL}(2,\BC)$, assigning $2\times 2$-matrices $M_i$, $i=1,2,3,4$, to the closed paths encircling the punctures $z_1=0$, $z_2=t$, $z_3=1$, and $z_4=\infty$, respectively. 
The matrices $M_i$ satisfy the relation $M_1M_2M_3M_4=\mathds{1}$, and the eigenvalues of $M_i$
are determined by the parameters $\theta_i$ as $-e^{\pm 2\pi\ii\theta_i}$, for $i=1,2,3,4$, respectively.
Considering the parameters $\theta_0,\theta_t,\theta_1,\theta_\infty$ as fixed, the monodromies 
of opers on $\mathcal{C}_{0,4}$ are uniquely determined as analytic functions 
of  $(\mathscr{E},t)$.

The space $\CM$ of monodromy data is an algebraic variety, defined by the trace function 
$L_{12}=\mathrm{tr}(M_1M_2)$, $L_{13}=\mathrm{tr}(M_1M_3)$, 
$L_{23}=\mathrm{tr}(M_2M_3)$ satisfying one polynomial equation. This algebraic variety is known as the Klein cubic.  

\subsubsection{Fenchel-Nielsen Type Coordinates}

Fenchel-Nielsen type coordinates for the space of monodromy data $\CM$ can be defined by 
choosing a specific parameterization for the matrices $M_i$ representing  the
generators of the fundamental group \cite{Jimbo}, see \cite[Sect. 3.5]{ILP} for a more detailed discussion.
The resulting definition can be equivalently described 
using explicit parameterizations of the trace functions. 

Coordinates of Fenchel-Nielsen type depend
on a choice of pants decomposition for $\mathcal{C}_{0,4}$. Considering the 
pants decomposition depicted in Figure~\ref{fig:4sphere}, for example, one may define coordinates 
$(\si,\eta)$ such that $L_{12}=2\cos(2\pi\sigma)$. The trace functions
$L_{13}$ and $L_{23}$  are given by more complicated 
expressions depending on $\eta$. $L_{23}$, for example, takes the form 
\begin{equation}
    L_{23}=e^{2\pi \ii\eta}C_+(\si)+C_0(\si)+e^{-2\pi \ii\eta}C_-(\si)\,, 
\end{equation}
with 
\begin{equation}
C_+(\si)C_-(\si)=
\prod_{s,s'=\pm 1}\frac{2\sin\pi(\si+s\theta_0+s'\theta_t)2\sin\pi(\si+s\theta_1+s'\theta_\infty)}{2\sin2\pi\si}\,.
\end{equation}
There is some freedom in the choice of $C_{+}(\si)/C_-(\si)$, related to redefinitions of $\eta$. This freedom is directly related to the freedom in the normalization of Floquet solutions. In order to see this, let us represent the trace functions $L_{ij}=\mathrm{tr}(M_iM_j)$ as
follows. Let $M_i^+$ be the monodromies of the 
Floquet solutions $F^+_i$ around $z_i$   for $i=3,4$, 
and let  $M_j^-$ be the monodromies of $F^-_j$ around $z_j$ for $j=1,2$, respectively. 
This allows us to compute, for example, 
$\mathrm{tr}(M_2M_3)=\mathrm{tr}(M_2^-T_\eta M_{3}^+ T_{\eta}^{-1})$,
with $T_{\eta}$ being the diagonal matrix appearing in the relation between ${\bf F}^{+}$ and ${\bf F}^{-}$.
A change of normalization of the Floquet solutions $F^\pm_i$ would modify the off-diagonal elements 
of the matrices $M_i^+$ and $M_j^-$, and simultaneously the definition of $\eta$, in such a way that
the trace functions $\mathrm{tr}(M_iM_j)$ remain unchanged. 

The space of monodromy data has a canonical Poisson structure first introduced by Goldman. This Poisson structure turns out to have the simple form $\{\si,\eta\}=1$  \cite[Lemma 3.12]{ILP}\cite{Hollands:2017ahy}, identifying the coordinates $\si$ and $\eta$
as Darboux coordinates.\footnote{The coordinate $\eta$ considered here differs from the one defined in \cite{ILP} by a factor of $2\pi$. Abelianisation offers an alternative proof \cite{Hollands:2017ahy}.}

\subsubsection{Generating Function for Submanifold of Opers}

The representations of the fundamental group $\pi_1(\CC_{0,4})$ which are monodromies of 
the Heun operators form a half-dimensional subspace $\mathrm{Op}_{0,4}$ within the space $\CM$. 
This subspace can be described in terms of the Fenchel-Nielsen type coordinates
by an equation of the form $\eta=\eta_{\rm op}^{}(\si,t)$. It is 
known that the function $\eta_{\rm op}(\si,t)$ can be represented as 
\begin{subequations}\label{S-def}
\begin{equation}
\eta_{\rm op}^{}(\si,t)=\frac{1}{2\pi\ii}\frac{\pa}{\pa\si}\CS(\si,t)\,, 
\end{equation}
with $\CS(\si,t)$ being a function that satisfies
\begin{equation}
t\frac{\pa}{\pa t}\CS(\si,t)=-\mathscr{E}(\si,t)\,,
\end{equation}
\end{subequations}
with accessory parameter $\mathscr{E}(\si,t)$ being the solution to the Riemann-Hilbert type problem considered above.

Existence of the function $\CS(\si,t)$ satisfying the equations \rf{S-def}
follows from the known fact that the map $(t,\mathscr{E})\mapsto(\si,\eta)$
defined by the direct monodromy map is symplectic, in the sense that the pullback $d\si\wedge d\eta$
under the monodromy map is proportional to $dt\wedge d\mathscr{E}$~\cite{Kawai,Klimov}.

\subsubsection{Inverse Monodromy Problem}

We have seen how to construct a family of opers on $\mathcal{C}_{0,4}$ parameterized by $(t,\si)$ 
from solutions to the NLIE. This can be done by identifying the accessory parameter $\mathscr{E}$
in the Heun equation with the function $\mathscr{E}(\si,t)$ defined in terms of the solution $Y(\la)$
of the NLIE using \rf{E-eta-S}. This amounts to an explicit form of the reconstruction of 
opers on $\mathcal{C}_{0,4}(t)$ from the piece of monodromy data $\si$.

We are now going to explain how 
the full set of monodromy data $(\si,\eta_{\rm op}^{}(\si,t))$ 
of this family of opers can be expressed in terms of the solutions to the NLIE.
We claim that the pair $(\si, \eta(\si,t))$ appearing on the right side of \rf{E-eta-S}  
represents the monodromy data of the opers on $\mathcal{C}_{0,4}$ defined from the solutions to the NLIE.

In order to see this, one may compare the functions $\CY$ defined from the function $Y$ solving the NLIE with the function $\CS$ defined as the generating function of the submanifold of opers in the space of monodromy data. 
Both functions satisfy a pair of relations of a very similar form, as seen by comparing \rf{E-eta-S} with \rf{S-def}. The crucial observation is that the derivatives of $\CY$ and $\CS$ with respect to $t$ coincide, both being equal to the accessory parameter $\mathscr{E}(\si,t)$. It follows that $\CY$ and $\CS$ can only differ by a function of $\si$ that is $t$-independent. We had observed above that the definition of $\eta_{\rm op}^{}(\si,t)$, and hence $\CS(\si,t)$, depends on normalization choices which can be fixed by considering the limit $t\ra 0$ of $\CS(\si,t)$ as computed in \cite{Teschner:2013tqy,Hollands:2017ahy}. 
With the help of  \rf{Flimit} it is not hard to show that there exists a normalization such that $\eta_{\rm op}^{}(\si,t)=\eta(\si,t)$, implying that $\CY=\CS$ holds after suitably fixing the freedom left by \rf{S-def} to add a constant to $\CS$.

\subsubsection{More Explicit Solution of the Direct Monodromy Problem}

Recall that solutions with fixed accessory parameter $\mathscr{E}$ can be constructed by
computing continued fractions $J^\pm$ (\ref{eq:J-contfrac}),
   computing the solutions to the Baxter equation (\ref{eq:Baxter-generic}) via (\ref{eq:Q-product0}), and
 finding the zeros of the quantum Wronskian (\ref{eq:qWpropn}). Equivalently, one may find the zeros of $h(\lambda)$ defined in (\ref{eq:h-definition}).
One finally needs to compute the Laurent series (\ref{eq:Floquet-def}).
We will now explain how this can be used to compute the monodromy data. 

By means of a suitable normalization of the Floquet solutions one may parameterize
monodromy matrices $M_i$ and trace functions $L_{ij}$ 
through the exponential functions
\[
 u=e^{2\pi\ii \sigma}\,, \qquad v=e^{2\pi\ii\eta}\,.
\] 
As a corollary of our results, we may note that the monodromy data $(u,v)$ can 
be defined in a fairly simple way from the continued fractions.
One may first define
$u(\mathscr{E},t)=e^{2\pi\ii \sigma(\mathscr{E},t)}$, with $\sigma(\mathscr{E},t)$ being a zero of the quantum Wronskian (equivalently of $h(\lambda)$).
As the zeros of the quantum Wronskian form a periodic pattern with period $1$, we see that 
the ambiguity in the choice of a zero does not affect the definition of $u(\mathscr{E},t)$.
We may furthermore define 
\begin{equation}
v(\mathscr{E},t)=\frac{Q^+(\si+n)}{Q^-(\si+n)}\,,
\end{equation}
which is again independent of $n$. In this way one may use the continued fractions to solve the direct
monodromy problem for the Heun equation.

\subsection{Relation to Supersymmetric Gauge Theory}

The functions $\CY$ defined above are 
related to the instanton partition functions of $\mathcal{N}=2$, $N_f=4$, $\operatorname{SU}(2)$ super-Yang-Mills theory in the Nekrasov-Shatashvili limit \cite{Nekrasov:2009rc}. 
The direct quantum field-theoretical computation of the partition functions starts with the definition of the instanton partition functions provided by the instanton calculus in the presence of the Omega-background with parameters $\ep_1$, $\ep_2$
\cite{Nekrasov:2002qd}. The limit $\ep_2\ra 0$ of the instanton partition functions is of special interest \cite{Nekrasov:2009rc}, defining the twisted superpotential $\CW$ 
of a two-dimensional effective field theory.  The sketch of the computation of this limit given in \cite{Nekrasov:2009rc} has been worked out for the case of our interest in \cite{Meneghelli:2013tia,Bourgine:2014yha}. We may now compare the 
formula for the twisted effective superpotential $\CW$ obtained by the methods of 
\cite{Nekrasov:2009rc,Meneghelli:2013tia,Bourgine:2014yha} with the formula \rf{eq:S-def} 
for the function $\CY$ given above. 

In order to do so, let us adopt the  dictionary between
the parameters given by Table~\ref{table:AGT}, as reviewed in Appendix~\ref{App-AGT}.
\begin{table}[ht!]
\begin{center}
\begin{tabular}{c |c}
Heun equation & Gauge Theory \\
$t$& $\exp(2\pi \ii\tau_\mathrm{UV})$\\
$-\ii\hbar \sigma_i + \frac{\ii\hbar}{2}$& $\mathrm{a}_i$\\
$\theta_t\pm \theta_0-\tfrac{1}{2}$& $\ii\frac{\mu_{3,4}}{\hbar}$\\
$\pm\theta_\infty - \theta_{1}-\tfrac{1}{2}$& $\ii\frac{\mu_{1,2}}{\hbar}$
\end{tabular}
\end{center}
\caption{Dictionary between the Heun equation parameters and those of the four dimensional, $\mathcal{N}=2$, $N_f=4$, $\operatorname{SU}(2)$ super-Yang-Mills theory in the NS limit of the Omega background.}
\label{table:AGT}
\end{table}

In table \ref{table:AGT} the following notation is used:
$\tau_\mathrm{UV} = \tfrac{4\pi \ii}{g^2_\mathrm{UV}}$ is the complexified gauge coupling, $\mathrm{a}_i$ are the Coulomb branch parameters, $\sigma\equiv\sigma_1=1-\sigma_2$, $\mu_1,\dots,\mu_4$ are the masses of the $N_f=4$ hypermultiplets. We may then 
consider the limit $s\rightarrow 0$ in the  integral equation~(\ref{NLIE-Heun}) and, for consistency, also in the constraint~(\ref{eq:tau-constraint}).\footnote{We note that the condition $\sigma_i\in S(-\tfrac{1}{2}+s,\tfrac{1}{2}+s)$ along with $\sigma_1+\sigma_2=1$ forces us to take $\Re\sigma_i=\tfrac{1}{2}$ with the understanding that the contour should separate the poles on and off the real line. This constraint is however purely artificial, and is only required if we insist on integrating over the real line.}
Letting $\lambda=\ii \tfrac{y}{\hbar}+s$, $\mu=\ii\tfrac{x}{\hbar}+s$ and $Y(\ii\tfrac{y}{\hbar}+s) = e^{-\varphi(y)}$, we find that the NLIE~(\ref{NLIE-Heun}) reads
\begin{equation}\label{eq:NLIE-phi}
    \varphi(y) = \int_\mathbb{R}\frac{dx}{2 \ii \pi} \frac{-2\ii \hbar}{(x-y)^2+\hbar^2}\log\!\left(1+t\frac{\prod_{j=1}^{4}(x+\mu_j)}{(x^2-\mathrm{a}^2)((x+\ii\hbar)^2-\mathrm{a}^2)}e^{-\varphi(x)}\right),
\end{equation}
where we absorb an infinitesimal and positive imaginary part $\ii \delta$ into the definition of both $\mathrm{a}_1, \mathrm{a}_2$, and we let $\mathrm{a}=\mathrm{a}_1 = -\mathrm{a}_2 +2\ii \delta$. 
Recalling that $\ii \hbar = \epsilon$, we find that the above NLIE is qualitatively the same as the one found in~\cite{Meneghelli:2013tia}, differing only in the signs of $t$ and $\mu_j$, which is due to a difference in gauge theory conventions. 

It is furthermore known that the twisted effective superpotential 
$\CW$ is directly related to the generating function $\CS$ of the submanifold of opers. 
This had been conjectured in \cite{Nekrasov:2014yra}, further developed in \cite{Hollands:2017ahy}, and 
proven in \cite{Jeong:2018qpc}. By combining the  relation between $\CS$ and $\CW$ with
the formula for $\CW$ from the instanton calculus \cite{Nekrasov:2009rc,Meneghelli:2013tia},
one obtains a formula for $\CS$ that is essentially 
equivalent to the formula $\CS=\CY$
obtained here. Our derivation bypasses the use of gauge theory.

\section{Practical Implementation}

In this section we collect analytic checks of our results, and present numerical solutions to the NLIE~\eqref{eq:NLIE-intro}, which is used to compute the accessory parameter $\mathscr{E}_\mathrm{H,CH}(t,\sigma,\theta_j)$ exactly in $t$ and $\sigma$.
The results are shown to match the perturbative expansion of~\cite{Lisovyy:2021bkm} (previously predicted through indirect methods in~\cite{Ferrari:2012gc,Litvinov:2013sxa,Lencses:2017dgf,CarneirodaCunha:2019tia}) for small $t$.
The code for numerical implementation, as well as further details on the computations can be found in the accompanying \texttt{Mathematica} file \texttt{NLIE\_numerics.nb}.

\subsection{Perturbative Expansion}

Following~\cite{Meneghelli:2013tia}, the solution to the NLIE~\eqref{eq:NLIE-intro} and accessory parameter~\eqref{eq:E-intro} may be computed recursively by the ansatz
\begin{equation}
    \varphi(\lambda) = \sum_{i=1}^\infty\varphi_i(\lambda)t^i\,,\qquad \mathscr{E}(t,\sigma,\theta_j) = \sum_{i=0}^\infty \mathscr{E}_i(\sigma,\theta_j)t^i\,,
\end{equation}
and expanding the integrand in Equation~(\ref{eq:NLIE-intro},~\ref{eq:E-intro}) respectively in $t$.
For the accessory parameter $\mathscr{E}(t,\sigma,\theta_j)$, we expect the result to match those of~\cite{Lisovyy:2021bkm} computed through continued fractions.

\subsubsection{Heun}

To compute the accessory parameter to order $t^2$, we need the following relations 
\begin{align} 
    \varphi_1(\lambda) = \int_{\BR}\frac{d\mu}{\pi}\frac{A_{\bm\sigma}(\ii\mu)}{(\lambda-\mu)^2+1}\,,
\end{align}
which follows from expanding Equation~\eqref{eq:NLIE-intro} to order $t$, as well as
\begin{subequations}
\begin{align}
    \mathscr{E}_0(\sigma,\theta_j) &= \sigma(1-\sigma)-\frac{1}{2}-f_0(\theta_j)\,, \\
    \mathscr{E}_1(\sigma,\theta_j) &= -f_1(\theta_j) + \fint_\BR\frac{d\mu}{2\pi}\,(A_{\bm\sigma}(\ii\mu)-1)\,, \\
    \mathscr{E}_2(\sigma,\theta_j) &= -f_2(\theta_j) + \fint_\BR\frac{d\mu}{4\pi}\left( 2A_{\bm\sigma}(\ii\mu)\varphi_1(\mu) - A_{\bm\sigma}(\ii\mu)^2-1 \right),
\end{align}
\end{subequations}
where $f(t,\theta_j) = \sum_{n=0}^\infty f_n(\theta_j)t^n$ can be obtained explicitly from Equation~\eqref{eq:fthetadef}.
Since the integrands are all rational functions of $\mu$, the integrals can be evaluated explicitly in terms of their residues, assuming that $0<\Re\sigma<1$.
This gives
\begin{align} \label{eq:E2inst}
    \mathscr{E}_\mathrm{H}(t,\sigma,\theta_j) &= \delta_\sigma-\delta_0-\delta_t + \frac{(\delta_\sigma-\delta_0+\delta_t)(\delta_\sigma-\delta_\infty+\delta_1)}{2\delta_\sigma}t \nonumber\\ 
    &\quad\;+\left[ \frac{(\delta_\sigma-\delta_0+\delta_t)^2(\delta_\sigma-\delta_\infty+\delta_1)^2}{4\delta_\sigma^2}\left( \frac{1}{\delta_\sigma-\delta_0+\delta_t} + \frac{1}{\delta_\sigma-\delta_\infty+\delta_1} - \frac{1}{2\delta_\sigma} \right) \right. \nonumber\\
    &\qquad\quad+ \left. \frac{\left( \delta_\sigma^2+2\delta_\sigma(\delta_0+\delta_t)-3(\delta_0-\delta_t)^2 \right)\left( \delta_\sigma^2+2\delta_\sigma(\delta_\infty+\delta_1) - 3(\delta_\infty-\delta_1)^2 \right)}{8\delta_\sigma^2(4\delta_\sigma+3)} \right]t^2 \nonumber\\
    &\quad\;+ {\cal O}(t^3)\,,
\end{align}
with $\delta_i \equiv \frac{1}{4}-\theta_i^2$ and $\delta_\sigma \equiv \frac{1}{4}-\left( \sigma-\frac{1}{2} \right)^2$, which perfectly matches the result of~\cite{Lisovyy:2021bkm}.\footnote{Note that due to a difference in convention $\sigma_\text{Here} = \sigma_\text{\!\cite{Lisovyy:2021bkm}}+\frac{1}{2}$.}

\subsubsection{Confluent Heun}

The same exercise may be repeated for the Confluent Heun equation in completely analogous fashion, except that there is no need to subtract the constant part of the integrand, so that instead
\begin{subequations}
\begin{align}
    \mathscr{E}_0(\sigma,\theta_j) &= \sigma(1-\sigma)-\frac{1}{2}-f_0(\theta_j)\,, \\
    \mathscr{E}_1(\sigma,\theta_j) &= -f_1(\theta_j) + \fint_\BR\frac{d\mu}{2\pi}\,A_{\bm\sigma}(\ii\mu)\,, \\
    \mathscr{E}_2(\sigma,\theta_j) &= \fint_\BR\frac{d\mu}{4\pi}\left( 2A_{\bm\sigma}(\ii\mu)\varphi_1(\mu) - A_{\bm\sigma}(\ii\mu)^2 \right),
\end{align}
\end{subequations}
where again the expansion $f(t,\theta_j) = f_0(\theta_j) + f_1(\theta_j)t$ may be read off from Equation~\eqref{eqC:fthetadef}.
Evaluating the integrals explicitly gives
\begin{align} \label{eqC:E2inst}
    \mathscr{E}_\mathrm{CH}(t,\sigma,\theta_j) &= \delta_\sigma-\delta_0-\delta_t - \frac{\theta_*(\delta_\sigma-\delta_0+\delta_t)}{2\delta_\sigma}t \nonumber \\
    &\quad\;+ \left( \frac{\theta_*^2\left( \delta_\sigma^2-(\delta_0-\delta_t)^2 \right)}{8\delta_\sigma^3} - \frac{\left( 3\theta_*^2 + \delta_\sigma \right)\left( \delta_\sigma^2+2\delta_\sigma(\delta_0+\delta_t) - 3(\delta_0-\delta_t)^2 \right)}{8\delta_\sigma^2(3+4\delta_\sigma)} \right)t^2 \nonumber\\
    &\quad\;+ {\cal O}(t^3)\,,
\end{align}
where again $\delta_i\equiv\frac{1}{4}-\theta_i^2$ and $\delta_\sigma\equiv\frac{1}{4}-\left( \sigma-\frac{1}{2} \right)^2$, perfectly matching the result of~\cite{Lisovyy:2021bkm}.\footnote{Again note that $\sigma_\text{Here} = \sigma_\text{\cite{Lisovyy:2021bkm}} + \frac{1}{2}$.} 

\subsection{Numerical Solution} \label{ssec:numerics}

\begin{figure}[ht!]
    \centering
    \begin{subfigure}[ht!]{0.49\linewidth}
        \centering
        \includegraphics[width=0.95\linewidth]{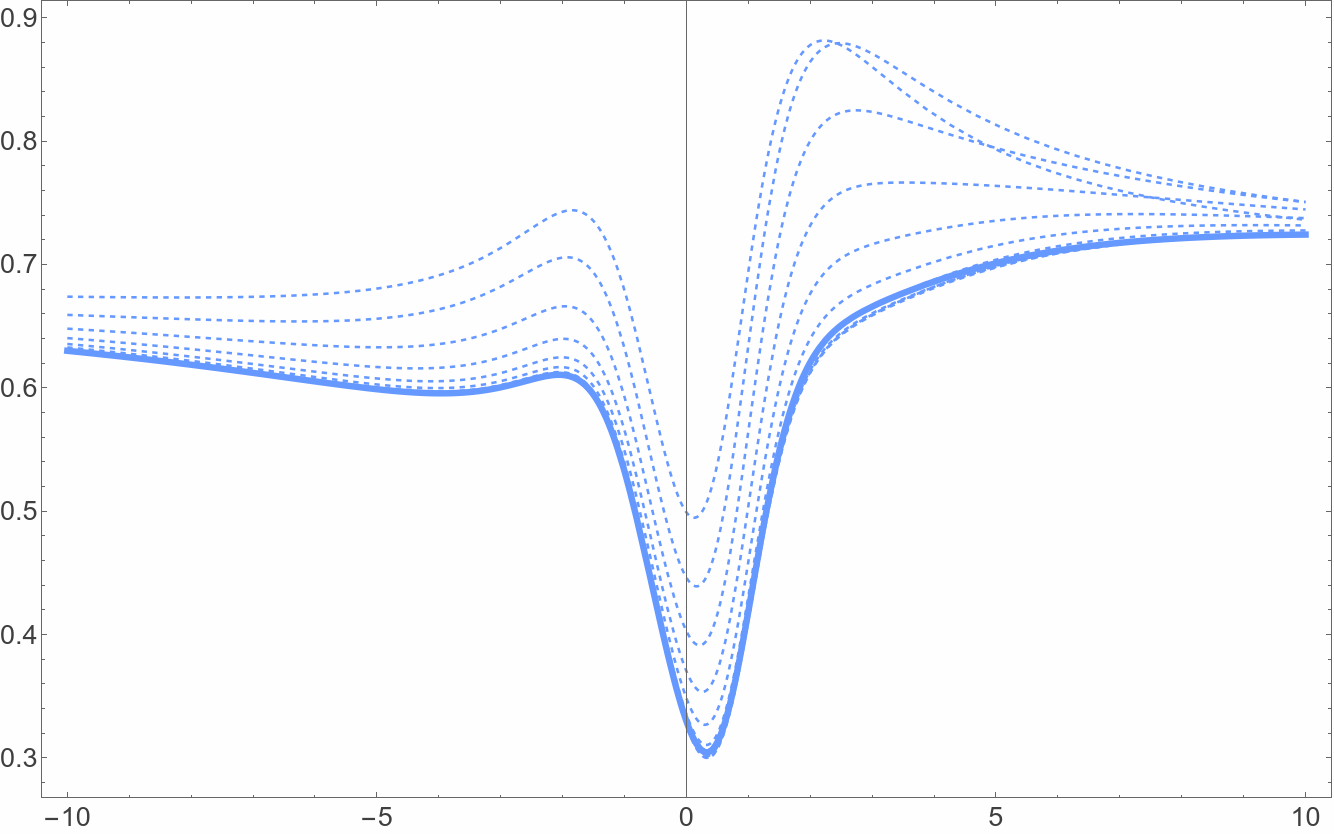}
        \caption{$\Re\varphi_\mathrm{H}(\lambda)$}
    \end{subfigure}
    \begin{subfigure}[ht!]{0.49\linewidth}
        \centering
        \includegraphics[width=0.95\linewidth]{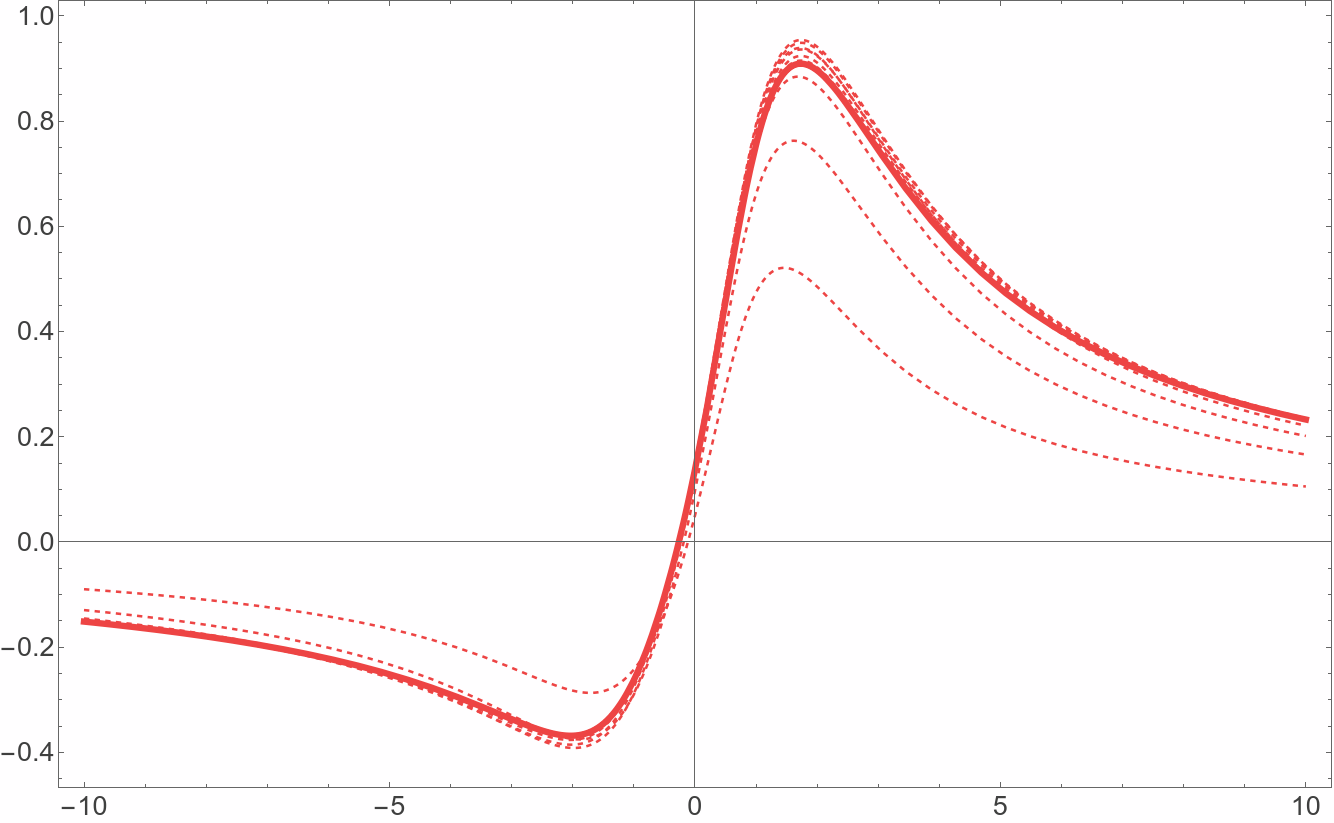}
        \caption{$\Im\varphi_\mathrm{H}(\lambda)$}
    \end{subfigure}
    \caption{Solution $\varphi_\mathrm{H}(\lambda)$ to the NLIE~\eqref{eq:NLIE-intro} with $t=0.5$, $\sigma=\frac{1}{2}+\ii$, $\theta_0=0.37-0.36\ii$, $\theta_t=-0.84+0.04\ii$, $\theta_1=0.13-0.29\ii$, $\theta_\infty=-0.88-0.41\ii$. Dashed lines show $1$ through $10$ iterations, while the solid lines show $100$.}
    \label{fig:HeunNLIE3}
\end{figure}

\begin{figure}[ht!]
    \centering
    \begin{subfigure}[ht!]{0.49\linewidth}
        \centering
        \includegraphics[width=0.95\linewidth]{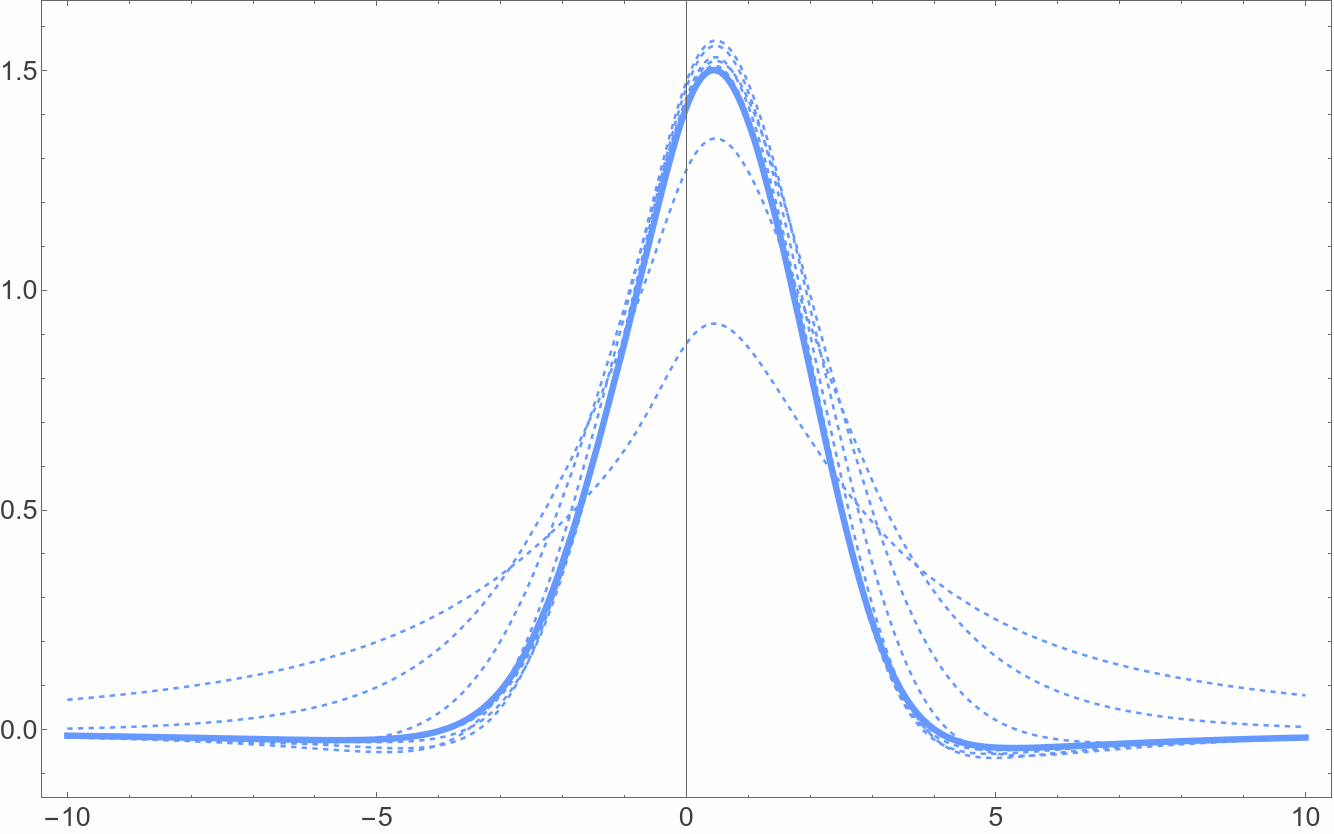}
        \caption{$\Re\varphi_\mathrm{CH}(\lambda)$}
    \end{subfigure}
    \begin{subfigure}[ht!]{0.49\linewidth}
        \centering
        \includegraphics[width=0.95\linewidth]{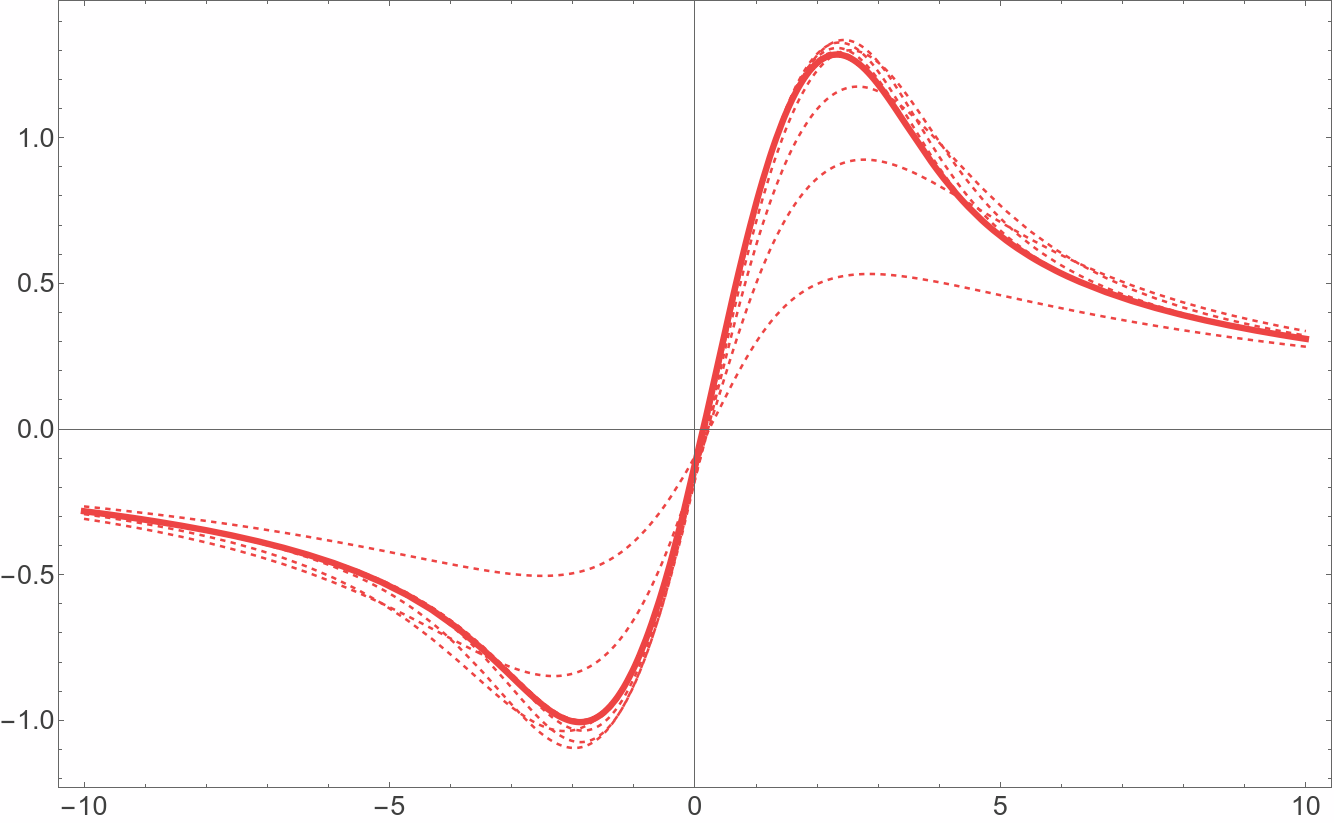}
        \caption{$\Im\varphi_\mathrm{CH}(\lambda)$}
    \end{subfigure}
    \caption{Solution $\varphi_\mathrm{CH}(\lambda)$ to the NLIE~\eqref{eq:NLIE-intro} with $t=3$, $\sigma=\frac{1}{2}$, $\theta_0=-0.11+0.38\ii$, $\theta_t=0.33$, $\theta_*=0.29-0.34\ii$. Dashed lines show $1$ through $10$ iterations, while the solid lines show $100$.}
    \label{fig:CHeunNLIE4}
\end{figure}

\begin{figure}[H]
    \centering
    \begin{subfigure}[ht!]{0.49\linewidth}
        \centering
        \includegraphics[width=0.95\linewidth]{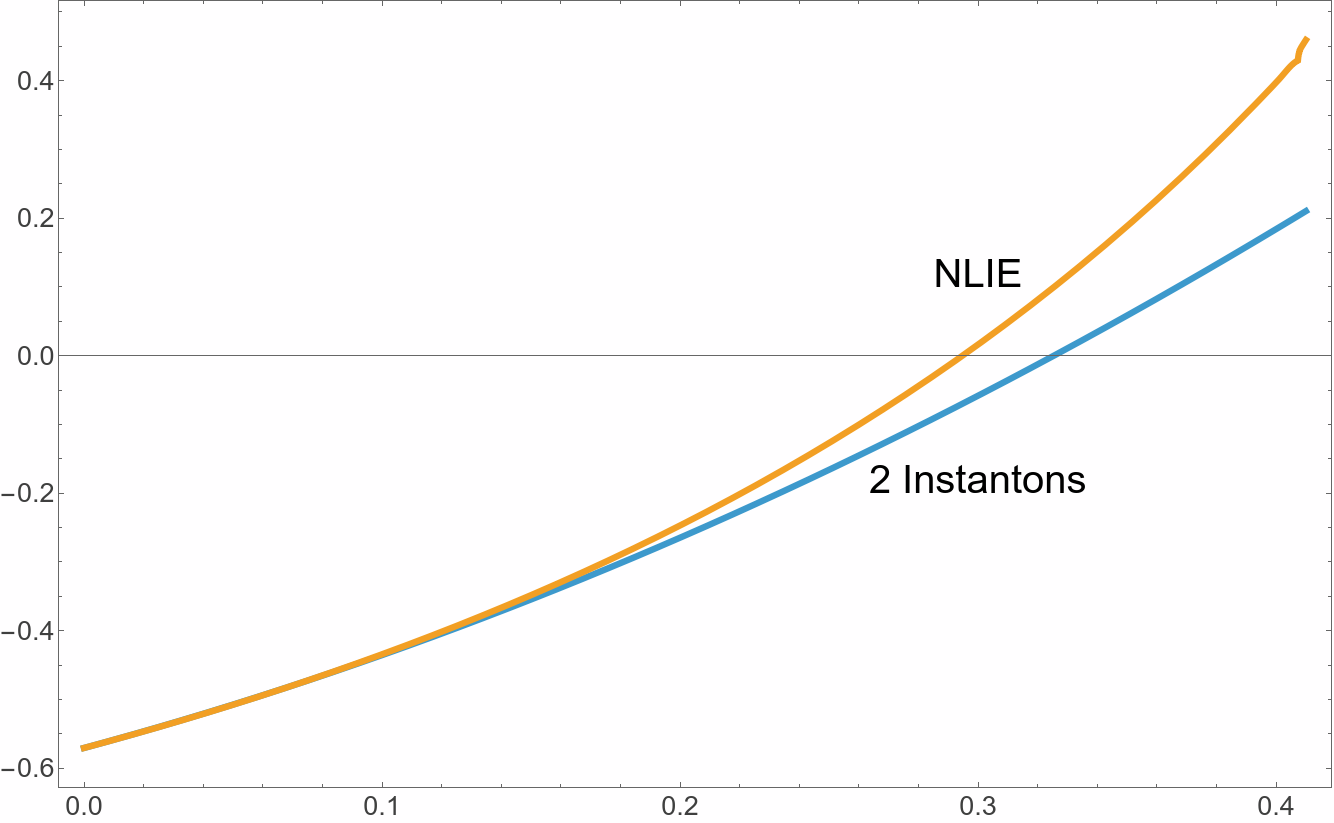}
        \caption{$\Re\mathscr{E}_\mathrm{H}(t)$}
    \end{subfigure}
    \begin{subfigure}[ht!]{0.49\linewidth}
        \centering
        \includegraphics[width=0.95\linewidth]{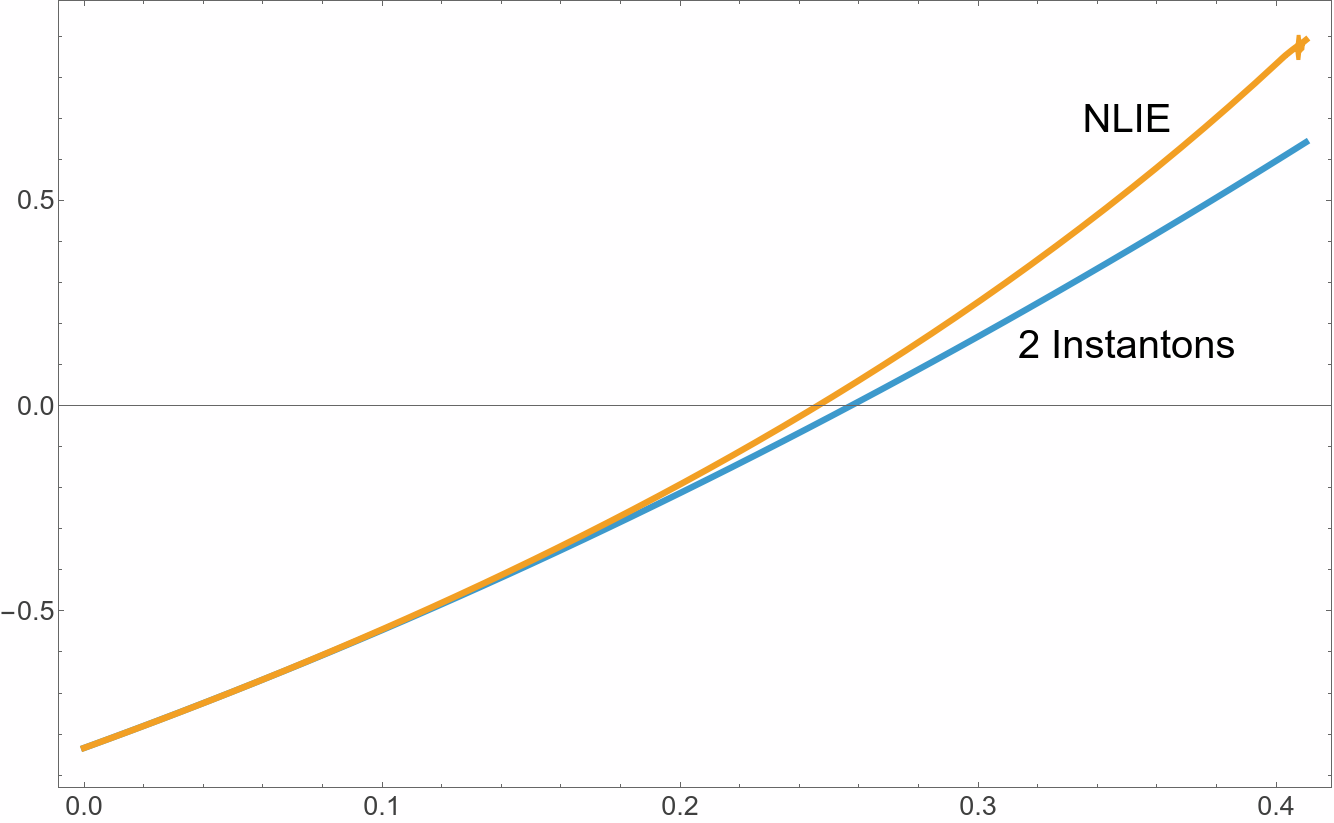}
        \caption{$\Im\mathscr{E}_\mathrm{H}(t)$}
    \end{subfigure}
    \caption{$\mathscr{E}_\text{H}(t)$ with $\sigma=\frac{1}{2}+2\ii$, $\theta_0=0.36+1.64\ii$, $\theta_t=-0.68+1.49\ii$, $\theta_1=0.14-1.07\ii$, $\theta_\infty=-0.79-1.10\ii$. The orange line corresponds to Eq.~\eqref{eq:E-intro}, and the blue line to Eq.~\eqref{eq:E2inst}.}
    \label{fig:HeunE1}
\end{figure}

\begin{figure}[ht!]
    \centering
    \begin{subfigure}[ht!]{0.49\linewidth}
        \centering
        \includegraphics[width=0.95\linewidth]{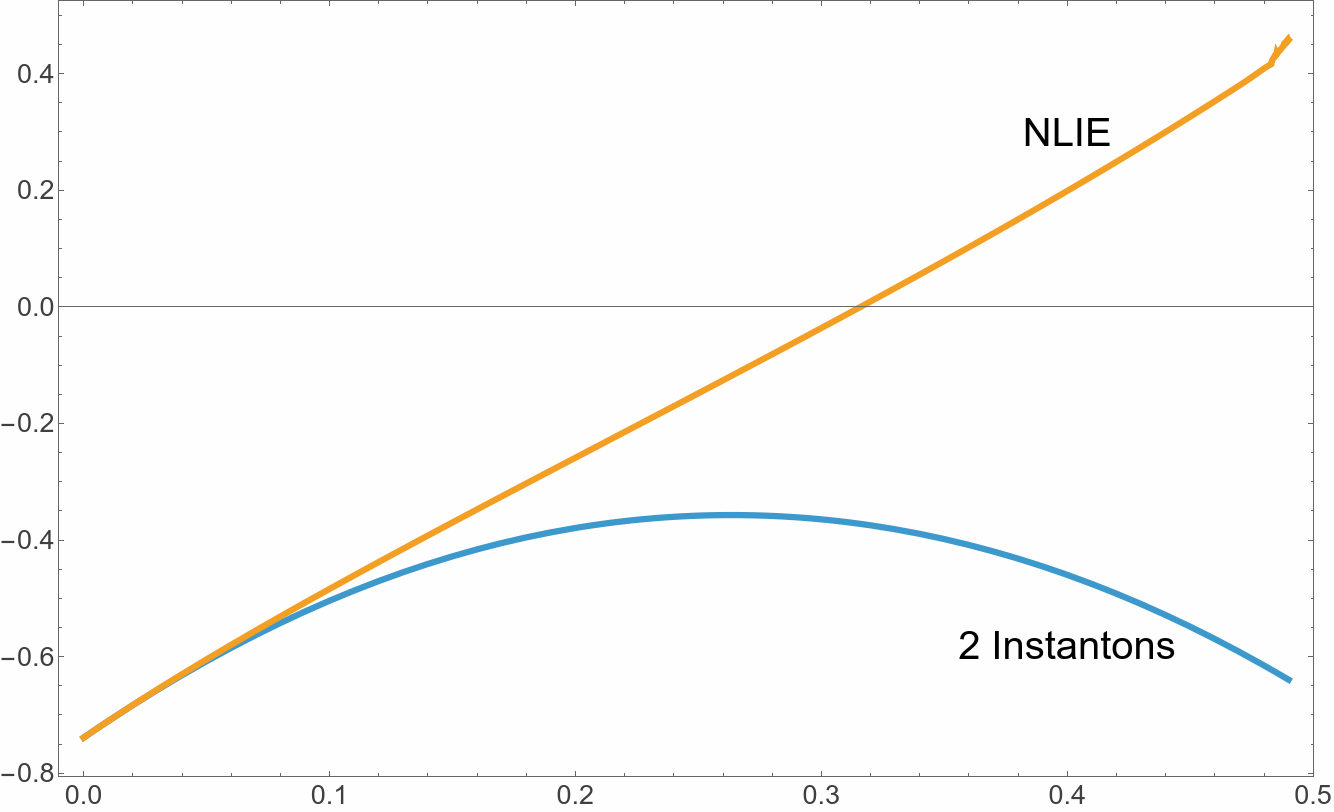}
        \caption{$\Re\mathscr{E}_\mathrm{H}(t)$}
    \end{subfigure}
    \begin{subfigure}[ht!]{0.49\linewidth}
        \centering
        \includegraphics[width=0.95\linewidth]{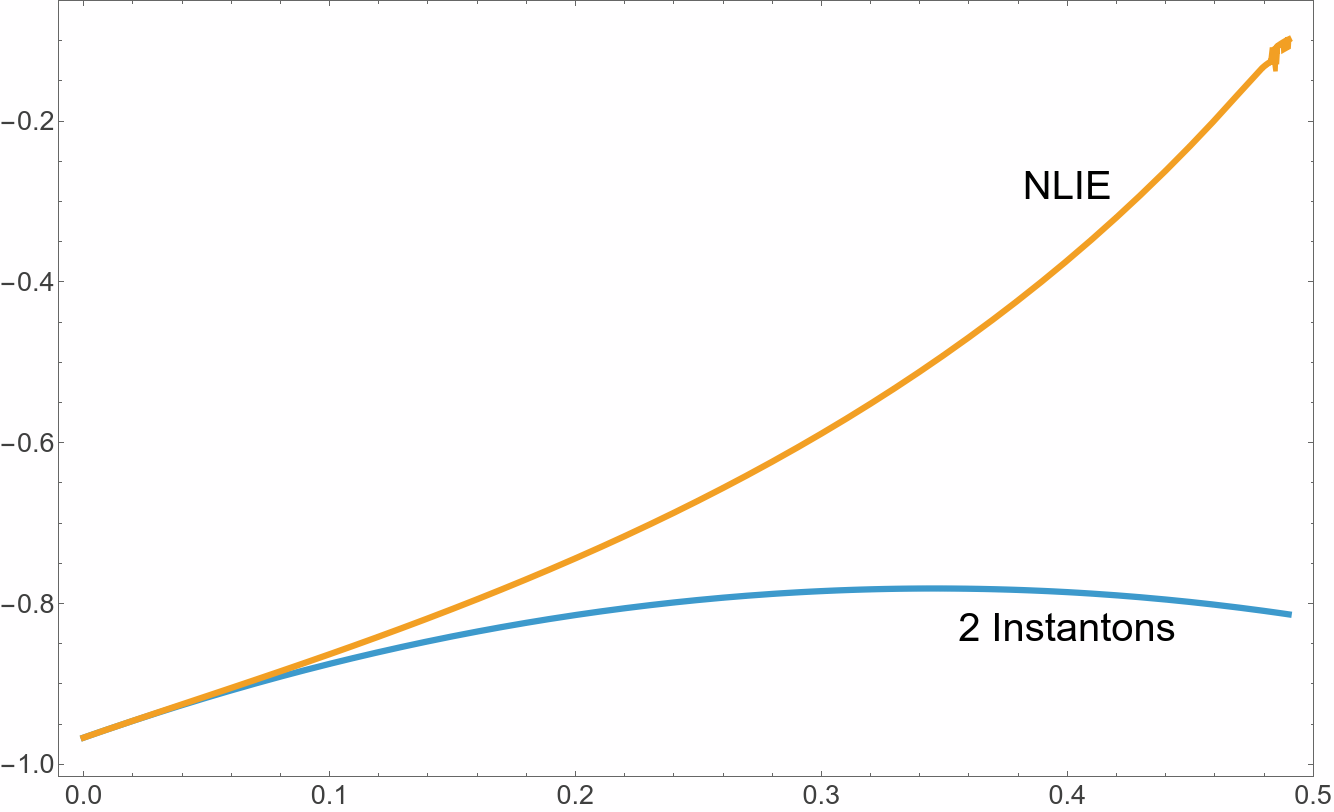}
        \caption{$\Im\mathscr{E}_\mathrm{H}(t)$}
    \end{subfigure}
    \caption{$\mathscr{E}_\text{H}(t)$ with $\sigma=\frac{1}{2}$, $\theta_0=-0.14-0.65\ii$, $\theta_t=-0.73+0.78\ii$, $\theta_1=0.60-0.10\ii$, $\theta_\infty=0.93-0.66\ii$. The orange line corresponds to Eq.~\eqref{eq:E-intro}, and the blue line to Eq.~\eqref{eq:E2inst}.}
    \label{fig:HeunE4}
\end{figure}

\begin{figure}[ht!]
    \centering
    \begin{subfigure}[ht!]{0.49\linewidth}
        \centering
        \includegraphics[width=0.95\linewidth]{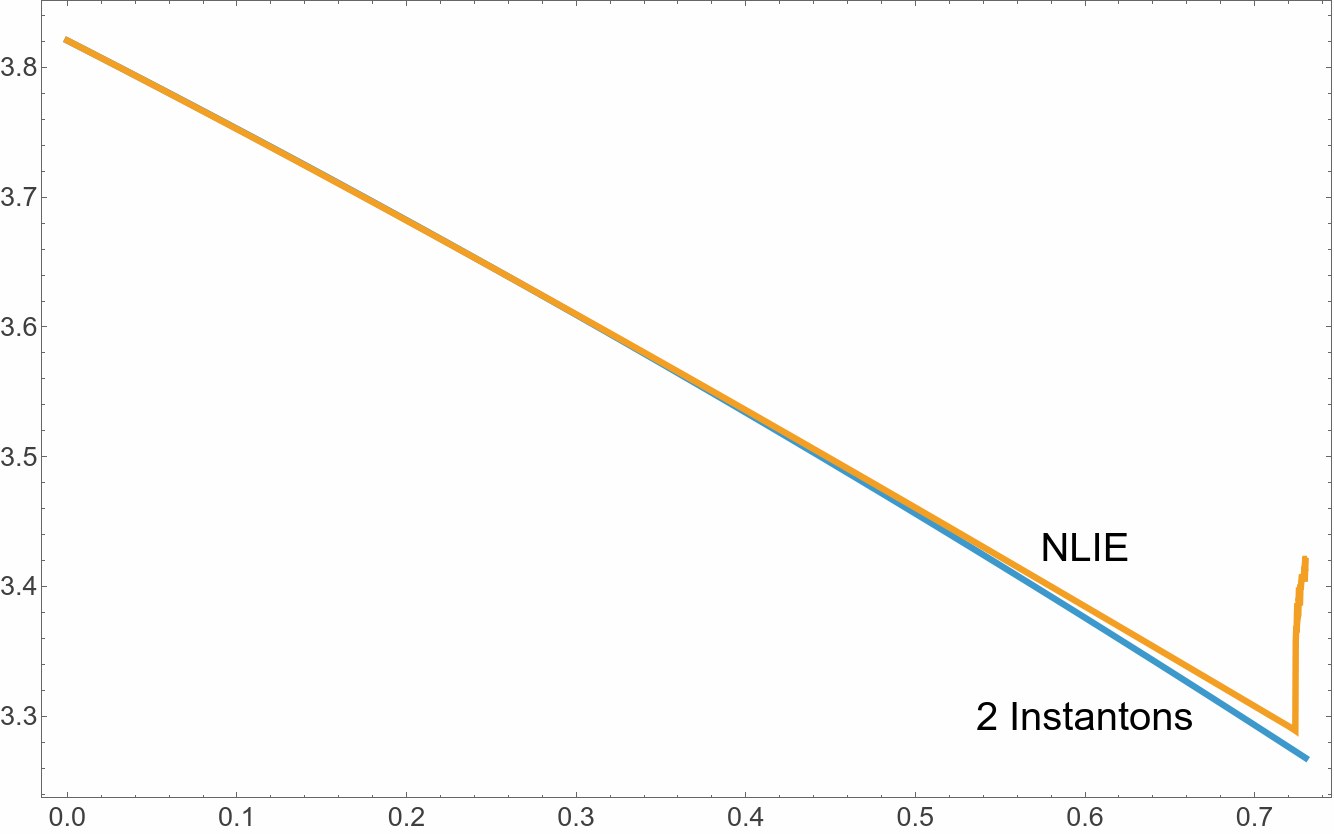}
        \caption{\small $\Re\mathscr{E}_\mathrm{CH}(t)$}
    \end{subfigure}
    \begin{subfigure}[ht!]{0.49\linewidth}
        \centering
        \includegraphics[width=0.95\linewidth]{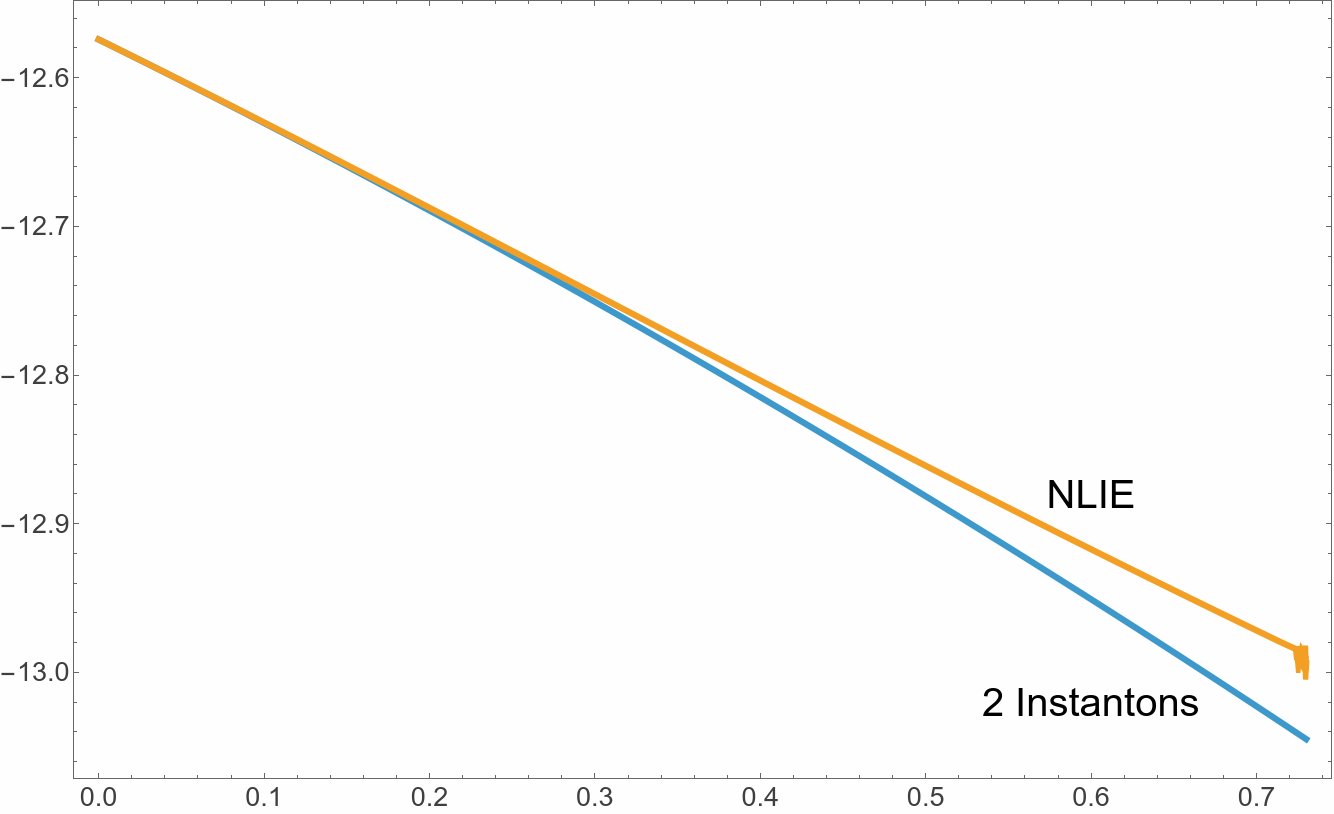}
        \caption{$\Im\mathscr{E}_\mathrm{CH}(t)$}
    \end{subfigure}
    \caption{$\mathscr{E}_\text{CH}(t)$ with $\sigma=\frac{1}{2}+2\ii$, $\theta_0=-1.73+2.36\ii$, $\theta_t=1.97-1.12\ii$, $\theta_*=-1.53+1.11\ii$. The orange line corresponds to Eq.~\eqref{eq:E-intro}, and the blue line to Eq.~\eqref{eqC:E2inst}.}
    \label{fig:CHeunE1}
\end{figure}

\begin{figure}[H]
    \centering
    \begin{subfigure}[ht!]{0.49\linewidth}
        \centering
        \includegraphics[width=0.95\linewidth]{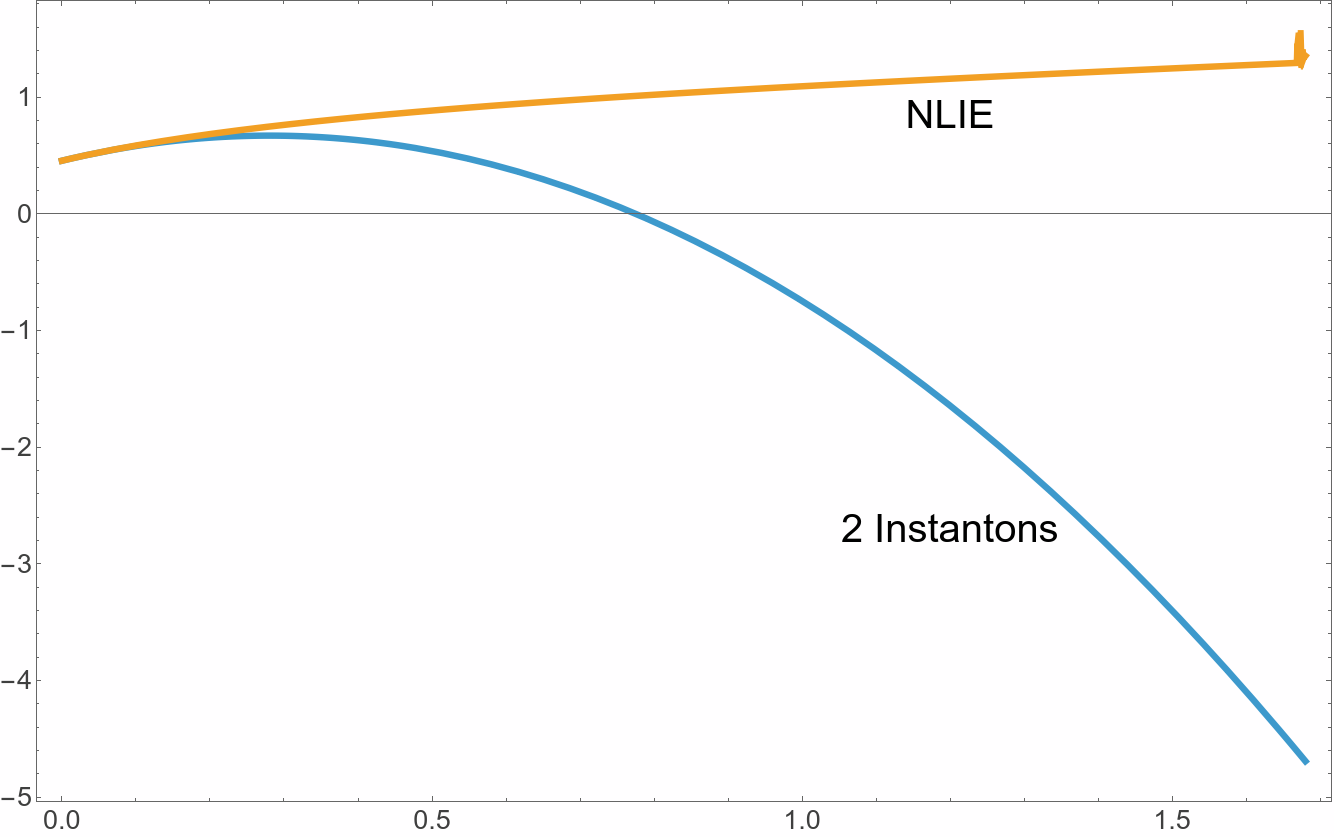}
        \caption{$\Re\mathscr{E}_\mathrm{CH}(t)$}
    \end{subfigure}
    \begin{subfigure}[ht!]{0.49\linewidth}
        \centering
        \includegraphics[width=0.95\linewidth]{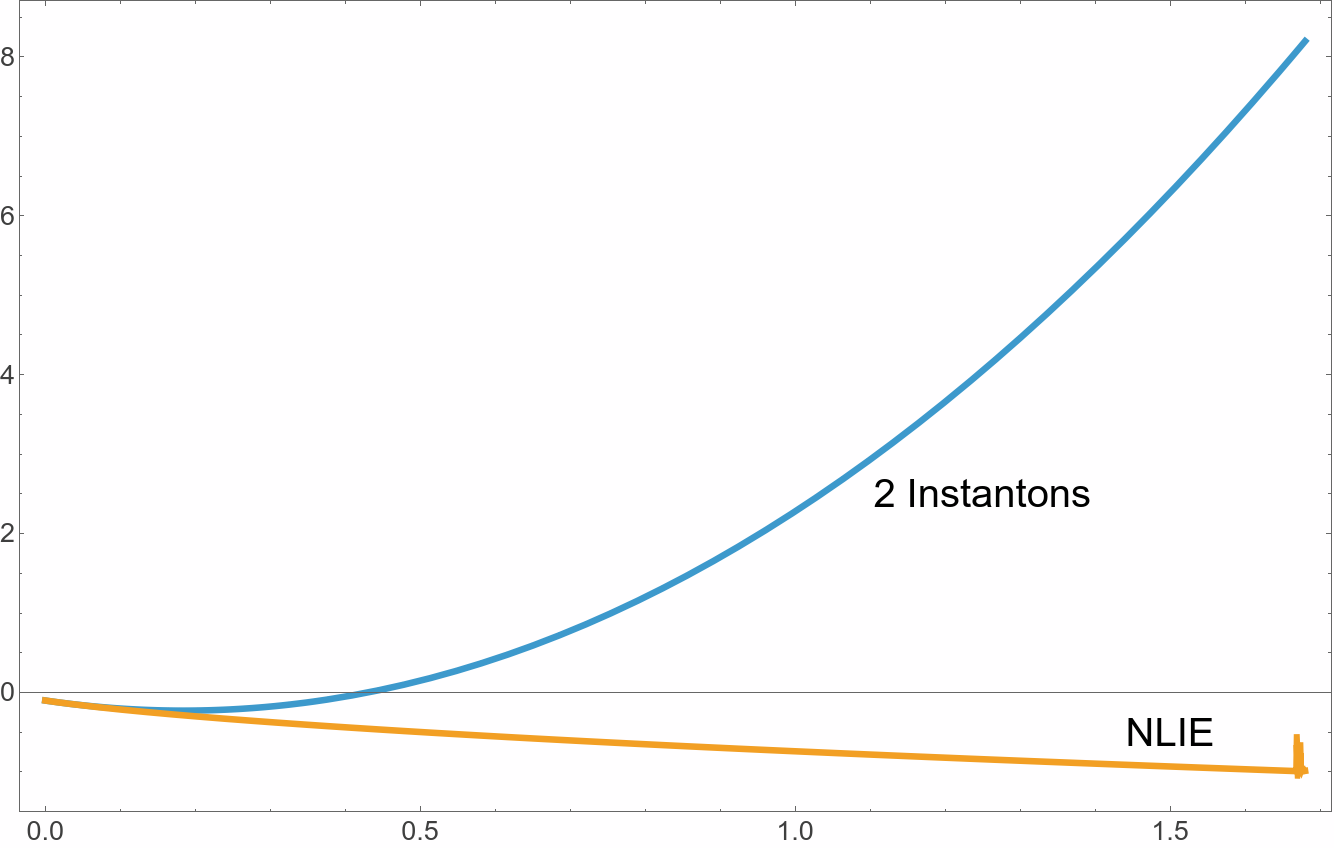}
        \caption{$\Im\mathscr{E}_\mathrm{CH}(t)$}
    \end{subfigure}
    \caption{$\mathscr{E}_\text{CH}(t)$ with $\sigma=\frac{1}{2}$, $\theta_0=-0.59-0.33\ii$, $\theta_t=0.75-0.32\ii$, $\theta_*=0.76+0.90\ii$. The orange line corresponds to Eq.~\eqref{eq:E-intro}, and the blue line to Eq.~\eqref{eqC:E2inst}.}
    \label{fig:CHeunE3}
\end{figure}

The NLIE~\eqref{eq:NLIE-intro} can also be solved numerically by iteration~\cite{vanTongeren:2016hhc}, which was shown to converge in a certain domain in Proposition~\ref{thm:NLIE-sol}.
This provides a concrete and remarkably efficient strategy for numerical solution, which we have implemented in the accompanying \texttt{Mathematica} file \texttt{NLIE\_numerics.nb}.\footnote{We were later made aware of the resource function \texttt{ThermodynamicBetheAnsatzSolve}~\cite{TBASolver}, with which the same results should be achievable. For transparency we elected to use our own implementation.}
In both cases, the solution converges very rapidly, with 100 iterations being more than sufficient, while remaining computationally inexpensive, see Figures~\ref{fig:HeunNLIE3} and~\ref{fig:CHeunNLIE4}.
Additionally, this leads to a straightforward numerical method for computing the accessory parameters $\mathscr{E}_\text{H,CH}$. 
The result of this is depicted for several examples in Figures~\ref{fig:HeunE1},~\ref{fig:HeunE4} (Heun) and Figures~\ref{fig:CHeunE1},~\ref{fig:CHeunE3} (Confluent Heun), and shows good agreement with the 2-instanton approximations~(\ref{eq:E2inst},~\ref{eqC:E2inst}) when $t$ is small.

In both cases we observe that for sufficiently large $t$, the plotted accessory parameter no longer appears to be smooth in $t$, which is consistent with the fact that the iteration only converges conditionally. 
Empirically we observe that this seems to occur when $1+tA_{\bm\sigma}(\ii\mu)\exp\varphi(\mu) = 0$ for some $\mu\in\BR$, such that the logarithm in equations~\eqref{eq:NLIE-intro} and~\eqref{eq:E-intro} becomes singular.
We expect that this may be circumvented by a suitable modification of the NLIE.

\begin{figure}[H]
    \centering
    \begin{subfigure}[ht!]{0.49\linewidth}
        \centering
        \includegraphics[width=0.95\linewidth]{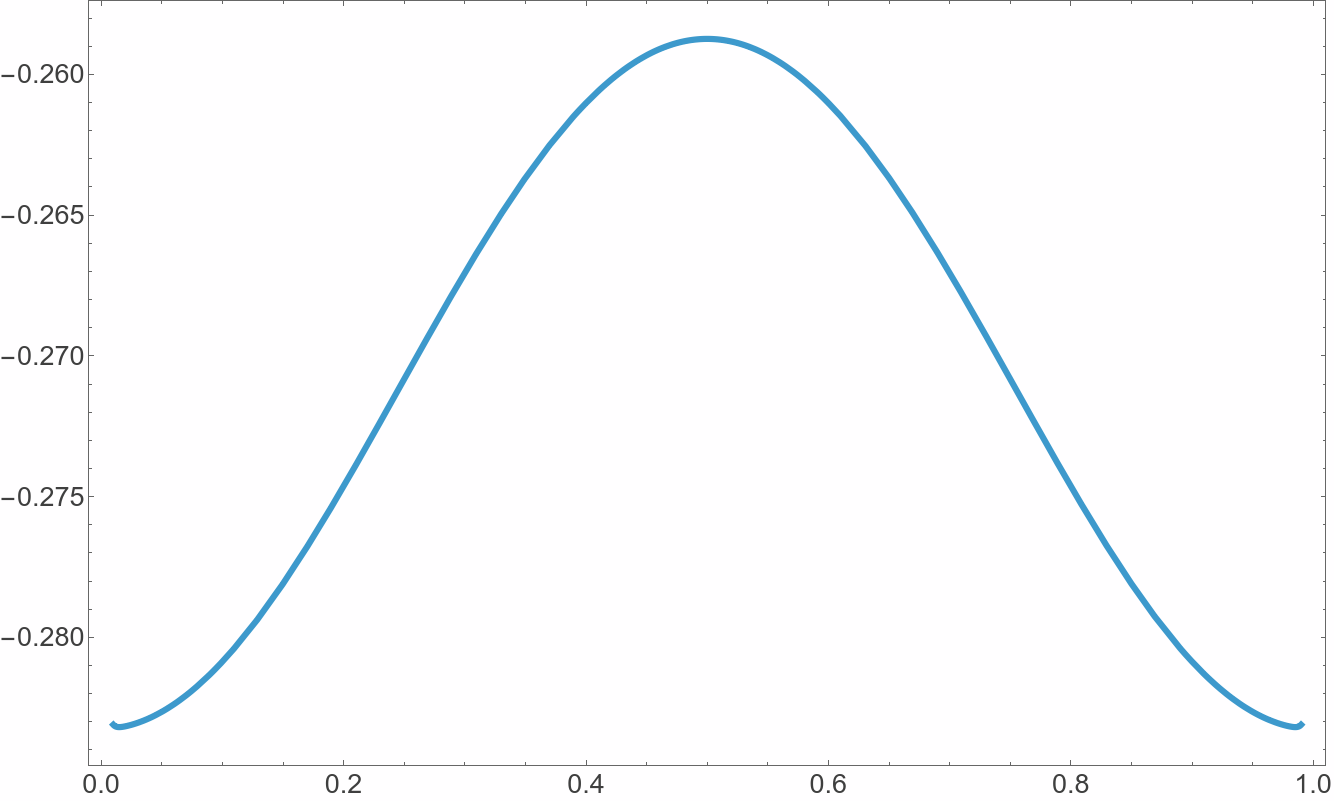}
        \caption{$\Re\mathscr{E}_\mathrm{H}(\sigma)$}
    \end{subfigure}
    \begin{subfigure}[ht!]{0.49\linewidth}
        \centering
        \includegraphics[width=0.95\linewidth]{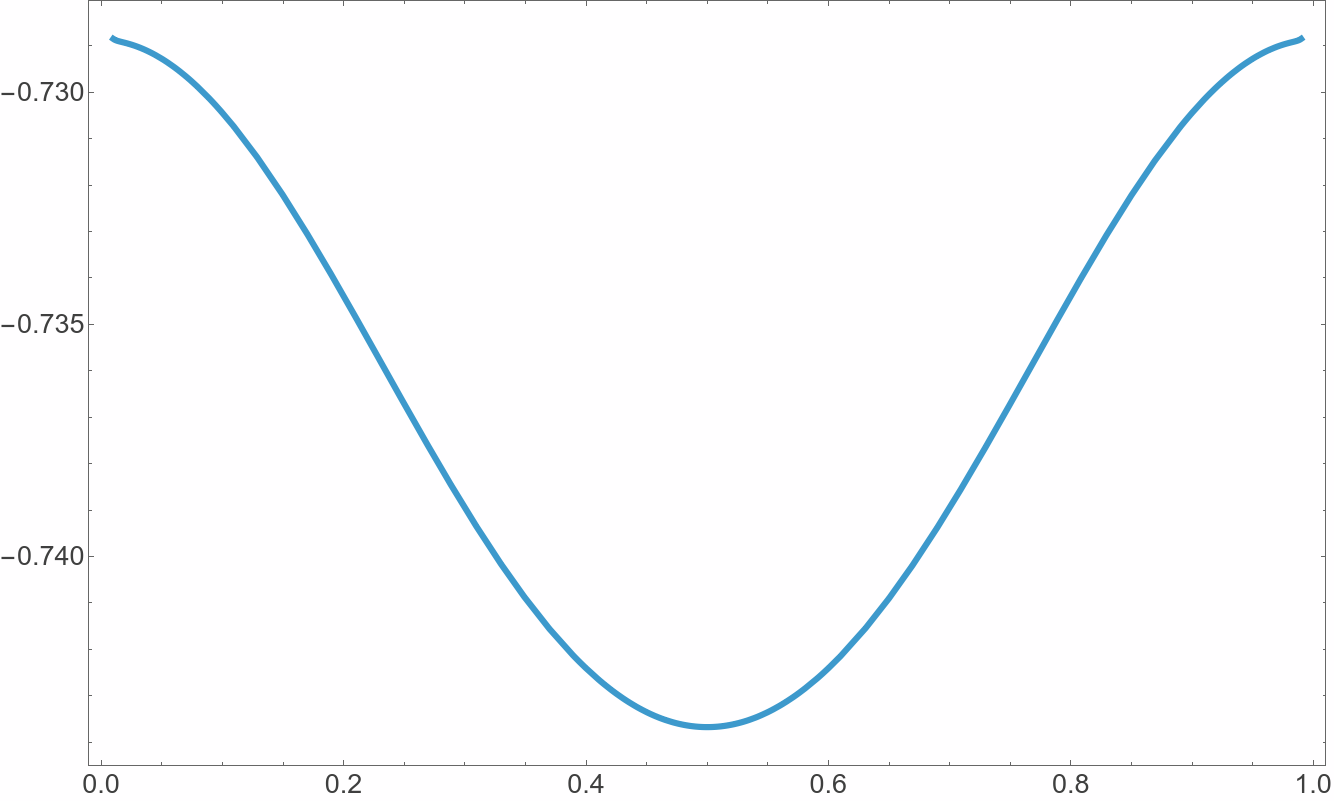}
        \caption{$\Im\mathscr{E}_\mathrm{H}(\sigma)$}
    \end{subfigure}
    \caption{$\mathscr{E}_\text{H}(\sigma)$ with $t=0.2$, $\theta_0=-0.14-0.65\ii$, $\theta_t=-0.73+0.78\ii$, $\theta_1=0.60-0.10\ii$, $\theta_\infty=0.93-0.66\ii$.}
    \label{fig:HeunES}
\end{figure}

\begin{figure}[H]
    \centering
    \begin{subfigure}[ht!]{0.49\linewidth}
        \centering
        \includegraphics[width=0.95\linewidth]{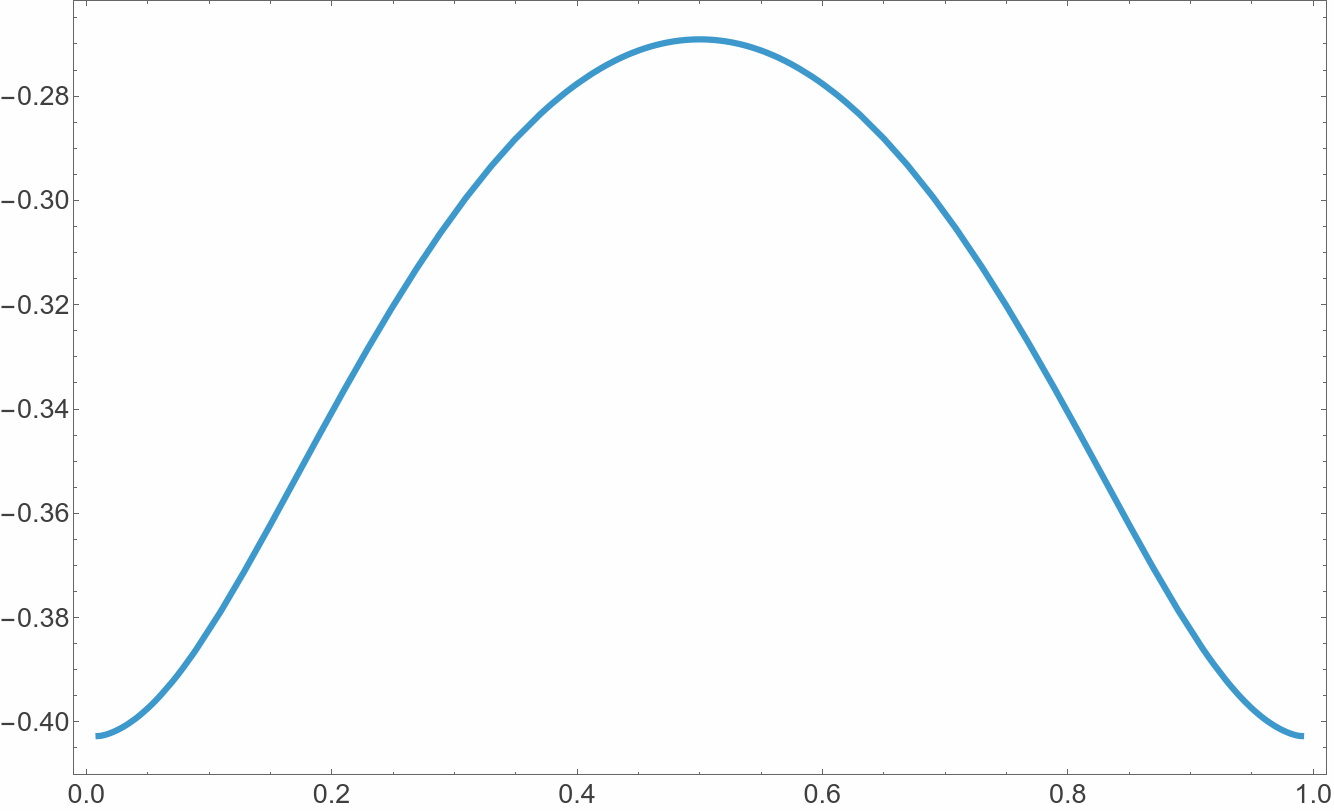}
        \caption{$\Re\mathscr{E}_\mathrm{CH}(\sigma)$}
    \end{subfigure}
    \begin{subfigure}[ht!]{0.49\linewidth}
        \centering
        \includegraphics[width=0.95\linewidth]{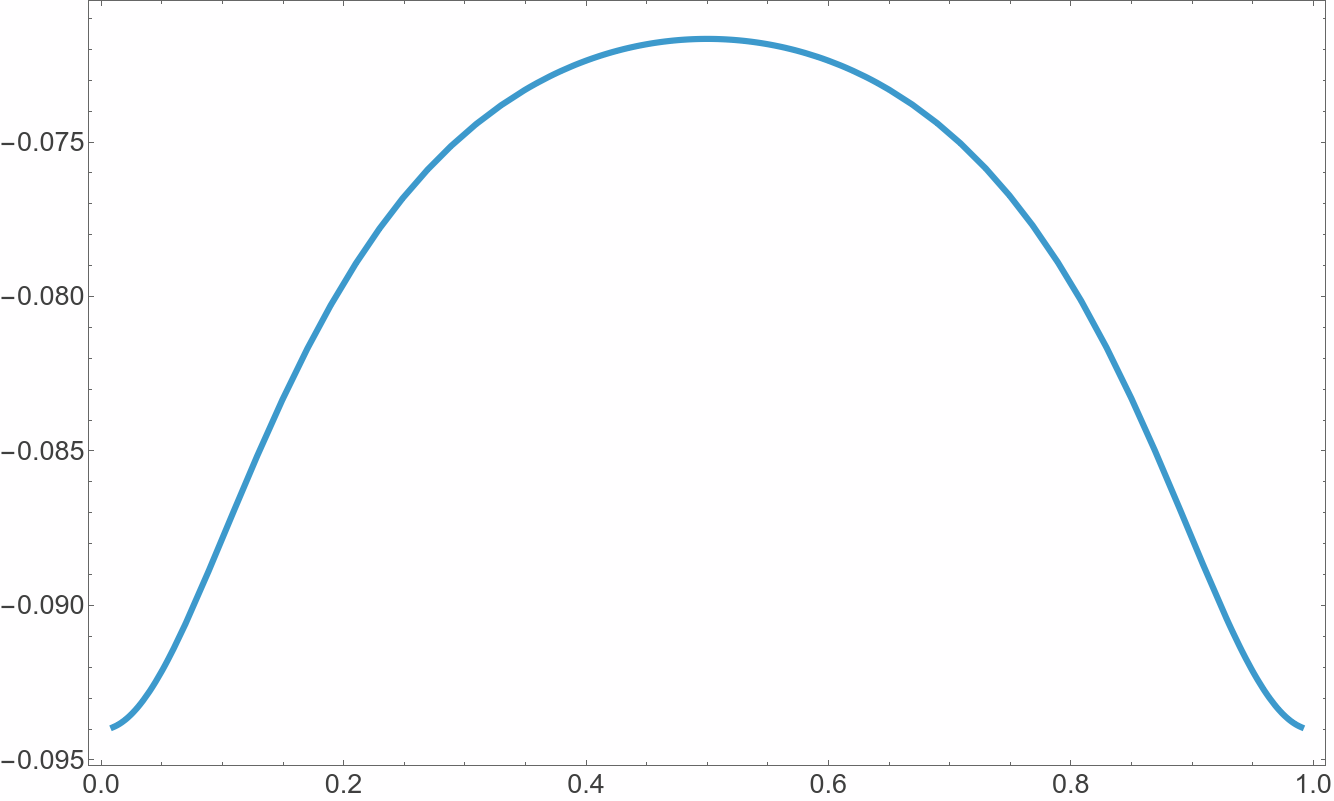}
        \caption{$\Im\mathscr{E}_\mathrm{CH}(\sigma)$}
    \end{subfigure}
    \caption{$\mathscr{E}_\text{CH}(\sigma)$ with $t=0.2$, $\theta_0=-0.11+0.38\ii$, $\theta_t=0.33$, $\theta_*=0.29-0.34\ii$.}
    \label{fig:CHeunES}
\end{figure}

Another regime in which the perturbative approach fails is near the resonant points $\sigma_i=0,1$.
From the perturbative solutions~(\ref{eq:E2inst}, \ref{eqC:E2inst}) one might expect these points to be singular, and it is known that this persists at any finite order in $t$.
However these singularities are actually spurious, and disappear when the full resummation is considered~\cite{Jeong:2026rge}.
It is gratifying that when computed using the NLIE, these points are regular as can be inferred by taking $s\neq1/2$ in Eq.~\eqref{Matone-relation} and was verified numerically in Figures~\ref{fig:HeunES} for Heun and~\ref{fig:CHeunES} for Confluent Heun.

\FloatBarrier

\FloatBarrier

{\bf Acknowledgements.} 
We would like to thank Simon Ekhammar, Alba Grassi, Daniele Gregori, Sebastian Harris, Lotte Hollands, Sylvain Lacroix, Oleg Lisovyy, Francesco Mangialardi, Enrico Marchetto, Andrew Neitzke, Tommaso Pedroni, and Paul Ryan for insightful discussions.
The authors are funded by the Deutsche Forschungsgemeinschaft (DFG, German Research Foundation) under Germany's Excellence Strategy -- EXC 2121 ``Quantum Universe'' -- 390833306 and the Collaborative Research Center -- SFB 1624 ``Higher structures, moduli spaces and integrability'' -- 506632645.

\appendix

\section{Proofs}

Here we collect the proofs of certain technical results in the main text.

\subsection{Uniform Asymptotics of the Continued Fractions}\label{uniform-asymptotics-section}

In Lemmas~\ref{lem:Q-convergence},~\ref{lem:Q-asymptotics}, and Corollary~\ref{cor:matone} we require certain bounds coming from uniformity of the asymptotic expansion of the continued fractions $J^\pm$, which we prove here.
\begin{lem}\label{lem-uniform-asymptotics}
    The continued fractions $J^\pm$ from Equation~\eqref{eq:J-contfrac} possess an asymptotic expansion
    \begin{equation}
        J^\pm(\lambda) \sim 1 + \sum_{n=1}^\infty \frac{c^\pm_n}{\lambda^n}\,,\qquad \abs{\arg(\pm\lambda)}\leq\pi-\varepsilon\,,\qquad0<\varepsilon<\pi\,.
    \end{equation}
\end{lem}
\begin{proof}

We will restrict to the case of $J^+$, as $J^-$ is completely analogous.
Throughout this proof we will take $\lambda$ in the domain $\abs{\lambda}\geq\lambda_0$ and $\abs{\arg\lambda}\leq\pi-\varepsilon$.
In particular it is easy to see that for $\lambda_0$ sufficiently large, we always remain within the domain of validity of Worpitzky's theorem, assuring uniform convergence of $J^+$ by Lemma~\ref{lem:J-convergence}.
Furthermore for $\lambda=\abs{\lambda}e^{\ii\varphi}$ we have
\begin{equation} \label{eq:geom-ineq}
    \abs{\lambda+n} = \abs{e^{-\ii\frac{\varphi}{2}}(\lambda+n)} \geq \Re(e^{\ii\frac{\varphi}{2}}(\abs{\lambda}+n)) = (\abs{\lambda}+n)\cos\frac{\varphi}{2} \geq (\abs{\lambda}+n)\sin\frac{\varepsilon}{2}\,.
\end{equation}

In order to simplify some formulas, let us define the map
\begin{equation} 
    F_\lambda(J) = \frac{1}{1+t-tA(\lambda+1)J}\,.
\end{equation}
Clearly $J^+(\lambda)$ is a solution to $J^+(\lambda) = F_\lambda(J^+(\lambda+1))$.
The asymptotic expansion can then be computed order by order by solving
\begin{equation}
    J^+_N(\lambda) - F_\lambda(J^+_N(\lambda+1)) = R_N(\lambda) = {\cal O}(\lambda^{-N-1})\,.
\end{equation}
In particular since the left hand side is rational, this implies a uniform bound
\begin{equation} \label{eq:remainderbound}
    \abs{R_N(\lambda)} \leq \frac{D_N}{\abs{\lambda}^{N+1}}\,,
\end{equation}
for $\lambda_0$ sufficiently large.
From the Riccati equation we then have
\begin{align}
    J^+(\lambda) - J^+_N(\lambda) &= F_\lambda(J^+(\lambda+1)) - F_\lambda(J^+_N(\lambda+1)) - R_N(\lambda) \nonumber\\
    &= \frac{tA(\lambda+1)[J^+(\lambda+1) - J^+_N(\lambda+1)]}{(1+t-tA(\lambda+1)J^+(\lambda+1))(1+t-tA(\lambda+1)J^+_N(\lambda+1))} - R_N(\lambda) \nonumber\\
    &\eqcolon E_N(\lambda)[J^+(\lambda+1) - J^+_N(\lambda+1)] - R_N(\lambda)\,.
\end{align}
In particular we can infer from the uniform convergence of $J^+$ (see Lemma~\ref{lem:J-convergence}) that $\lim_{\abs{\lambda}\to\infty}E_N(\lambda) = t$.
Since $\abs{t}<1$, it follows by continuity that by making $\lambda_0$ sufficiently large we can ensure 
\begin{equation} \label{eq:EN-inequality}
    \abs{E_N(\lambda)}\leq\rho_N<1\,.
\end{equation}
By iteration we thus obtain the bound
\begin{align} \label{eq:J-JN-inequality}
    \abs{J^+(\lambda)-J^+_N(\lambda)} &\leq \rho_N\abs{J^+(\lambda+1)-J^+_N(\lambda+1)} + D_N\abs{\lambda}^{-N-1} \nonumber\\
    &\leq \rho_N^K\abs{J^+(\lambda+K)-J^+_N(\lambda+K)} + D_N\sum_{k=0}^{K-1}\frac{\rho_N^k}{\abs{\lambda+k}^{N+1}} \nonumber\\
    &\leq D_N\sum_{k=0}^\infty \frac{\rho_N^k}{\abs{\lambda+k}^{N+1}} \leq \frac{D_N}{\sin(\varepsilon/2)^{N+1}(1-\rho_N)}\frac{1}{\abs{\lambda}^{N+1}} \eqcolon \frac{C_N}{\abs{\lambda}^{N+1}}\,,
\end{align}
where in going from the second to the third line we have used the fact that the first term vanishes as $K\to\infty$ since $J^+-J^+_N\to0$ and $\rho<1$, and in the last inequality we have used Eq.~\eqref{eq:geom-ineq} and evaluated the remaining geometric series.
This provides the required bounds.
\end{proof}

\subsection{Proof of Theorem \texorpdfstring{\ref{mainthm}}{2}}
\subsubsection{A Wiener-Hopf Factorization for \texorpdfstring{$v^{\pm}$}{v+-}}\label{WH-section}
We start by considering the integral
\begin{align}
    I(\lambda) &=-\fint_{\ii\mathbb{R}+s}\frac{d\mu}{2\pi \ii}\frac{1}{\mu-\lambda+\tfrac{1}{2}}\log h(\mu-\tfrac{1}{2})\nonumber
    \\ &= \fint_{\ii\mathbb{R}+s}\frac{d\mu}{2\pi \ii}\frac{1}{\mu-\lambda+\tfrac{1}{2}}\left[\log v^{+}(\mu-\tfrac{1}{2})+\log v^{-}(\mu-\tfrac{1}{2})\right] \nonumber\\
    &\eqcolon  I^+(\lambda) + I^-(\lambda)\,.
\end{align}
Recall that by definition (\ref{eq:h-definition}) $h(\mu)$ is holomorphic on $\mathscr{D}^+_M \cap \mathscr{D}^-_M $; moreover, as argued in Lemma \ref{lemma-sigma-limit}, $h(\la)$ only vanishes in the complement of $\mathscr{D}^+_M \cap \mathscr{D}^-_M $. Therefore, since $\ii \BR +s-\tfrac{1}{2}$ is a subset of $\mathscr{D}^+_M \cap \mathscr{D}^-_M $ due to the constraint~(\ref{eq:tau-constraint}). Thus, the integrand is non-singular due to the assumption that $\lambda \in S(-\tfrac{1}{2}+s,\tfrac{1}{2}+s)$.
Furthermore, due to the definition of $h(\lambda)$~(\ref{eq:h-definition}), one has 
\begin{equation}\label{eq:h-limit}
    \lim_{\Im \lambda \rightarrow \pm \infty}h(\lambda) = 1-t\,, \qquad \text{for} \;t \in \mathscr{C}_M\,,
\end{equation}
where we have used the limit~(\ref{eq:lim-con-frac}). Then the integral converges after taking the principal part at infinity due to (\ref{eq:h-limit}). In the second line we use the relation~(\ref{eq:hvv}) and in the third we split the integral into the sum of two integrals $I^{\pm}(\lambda)$. Let us now argue that these are individually well-defined.

First, observe that $v^\pm(\lambda)$ are holomorphic and non-vanishing on $\mathscr{D}^\pm_M$.  Indeed, given the analytic properties of $Q^{\pm}$ established in Theorem \ref{thm:Q-existence}, it follows from the definition of $v^{\pm}$ (\ref{eq:vplusminusdef}) that they only have poles at $\sigma_{1,2} -\mathbb{Z}_{>0}$ and $\sigma_{1,2}+\mathbb{Z}_{\geq 0} $: these are located in the complement of $\mathscr{D}^{\pm}_M$ due to the inequality (\ref{eq:h-inequality}). To argue the absence of zeros, recall that it follows from the definition (\ref{eq:vplusminusdef}) and~\eqref{eq:Q-product} that functions $v^\pm$ satisfy the infinite products
\begin{subequations}\label{v-infprods}
            \begin{align}
       \label{eq:v+infprod}v^+(\lambda) &=\prod_{n=0}^{\infty}\frac{\boldsymbol{\tau}(\lambda+1+n)}{J^+(\lambda+n)\boldsymbol{\sigma}(\lambda+n+1)}\,,\\
       \label{eq:v-infprod}
        v^-(\lambda) &=\frac{1}{1-t}\prod_{n=0}^{\infty}\frac{\boldsymbol{\tau}(\lambda-n)}{J^-(\lambda-n)\boldsymbol{\sigma}(\lambda-n)}\,,
    \end{align}
\end{subequations}
which, due to the constraint (\ref{eq:tau-constraint}) and holomorphicity of $J^\pm(\la)$ on $\mathscr{D}^\pm_M$ by Lemma~\ref{lem:J-convergence}, do not vanish on $\mathscr{D}^\pm_M$.
Thus, under the assumption~(\ref{eq:tau-constraint}), it follows that $\log v^\pm(\mu-\tfrac{1}{2})$ are holomorphic on the right/left half-plane $\mathbb{H}_\pm\coloneq \{\mu \in \mathbb{C} \,| \pm\Re \mu \geq \pm s\}$.

Second, it follows from the uniform convergence of the infinite products~\eqref{eq:Q-product} (cf. Lemma~\ref{lem:Q-asymptotics}) that for $t\in \mathscr{C}_M$ and for $\abs{\arg (\pm\la)} \leq \pi -\varepsilon$ 
\begin{equation}\label{eq:v-lim}
    \lim_{\stackrel{|\lambda| \rightarrow \infty}{} } v^+(\lambda) = 1\,, \qquad \lim_{\stackrel{|\lambda| \rightarrow \infty}{} } v^-(\lambda) = \frac{1}{1-t}\,,
\end{equation}
where the limit may be taken along any path (cf. Lemma \ref{lem-uniform-asymptotics}), in particular along every vertical line.
Therefore, due to the decay of the integrand, $I^+(\lambda)$ converges absolutely, while $I^-(\lambda)$ converges after taking the principal value at infinity.

\begin{figure}[ht!]
    \centering
   \begin{tikzpicture}[scale=1.3]

    \draw[->] (-3.2,0) -- (3.2,0) node[right] {$\Re \lambda$};
    \draw[->] (0,-2.8) -- (0,2.8) node[above] {$\Im \lambda$};

    \draw[dashed] (-0.4,-2.8) -- (-0.4,2.8);
    \draw[dashed] (0.6,-2.8) -- (0.6,2.8);

    \node[left, font=\tiny] at (-0.5,-0.2) {$-\tfrac{1}{2}+s$};
    \node[right, font=\tiny] at (0.6,-0.2) {$\tfrac{1}{2}+s$};

    \draw[very thick, ->]
        (0.58,-2.3)
        -- (0.58,2.3)
        arc[start angle=90,end angle=270,radius=2.3];

    \draw[very thick, ->]
        (0.62,-2.3)
        -- (0.62,2.3)
        arc[start angle=90,end angle=-90,radius=2.3];

    \node at (-1.8,1) {$\mathcal{C}^-$};
    \node at (3.1,1) {$\mathcal{C}^+$};

    \draw (0.35, 1) circle (0.2);
    \draw (-0.15, -1) circle (0.2);
\end{tikzpicture}
    \caption{Integration contours $\mathcal{C}^\pm$ (the radius $R$ of the arcs tends to infinity). The dashed lines indicate the strip $S\left(-\tfrac{1}{2}+s, \tfrac{1}{2}+s\right)$, while the discs are $D_{\tau_1}$ and $D_{\tau_2}$, within which there may be poles of $J^-$ (cf. Figure~\ref{fig:Dplusminus}).}
    \label{fig:int-contour}
\end{figure}
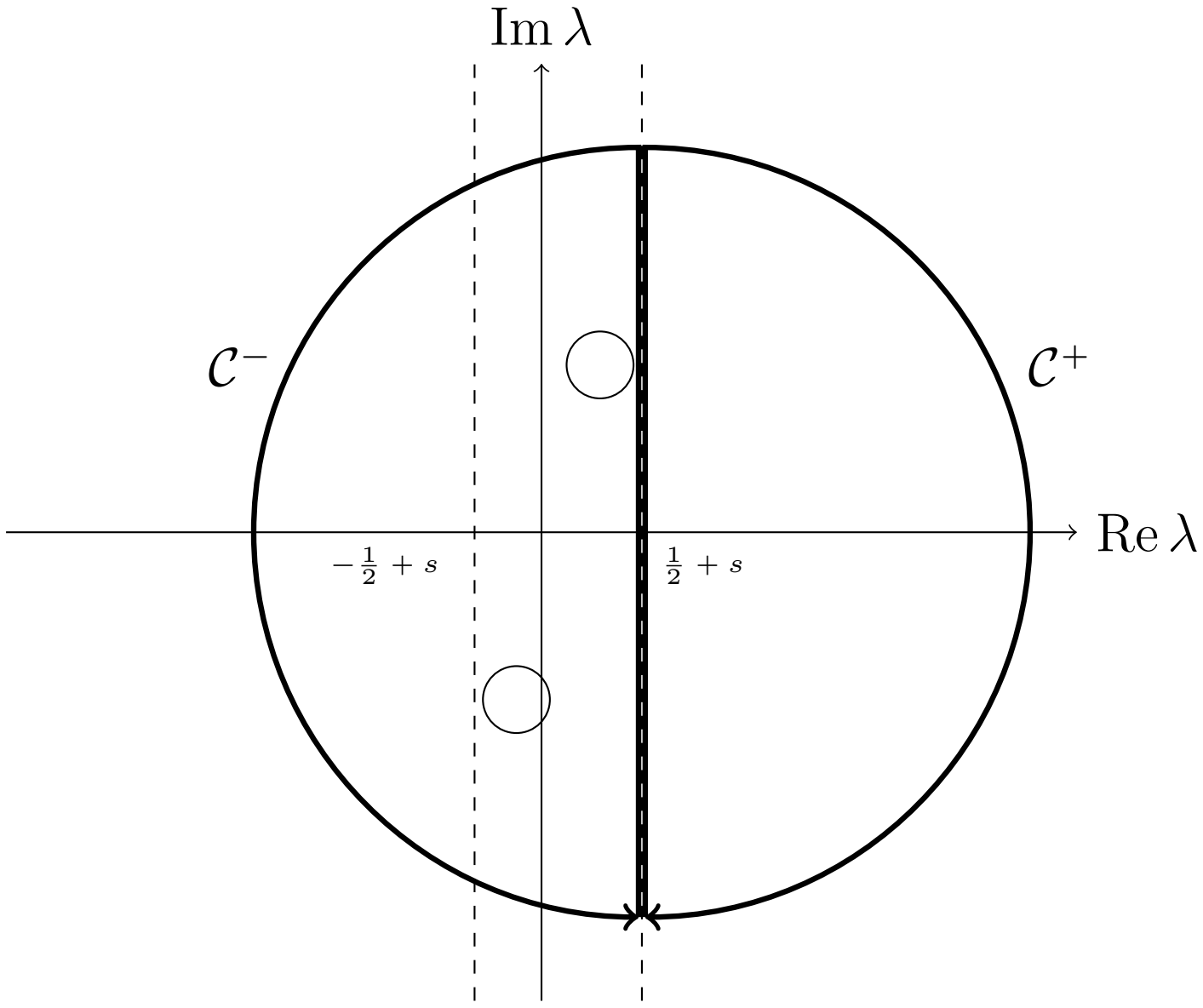

We now need to compute $I^+(\lambda), I^-(\lambda)$ separately. Let us focus on $I^+(\lambda)$ first. 
\begin{itemize}
    \item We close the contour by an arc at infinity on $\mathbb{H}_+$, like the contour $\mathcal{C}^+$ in Figure~\ref{fig:int-contour}. Under the constraint~(\ref{eq:tau-constraint}), one has $\mathbb{H}_+ \subset \mathscr{D}^+_M
    $, hence we can use the limit in~(\ref{eq:v-lim}). Then it is clear that the integrand decays faster than $1/|\mu|$. Hence, the contribution coming from closing the contour by an arc at infinity vanishes.
    \item     Recall that $\log v^+ (\lambda-\tfrac{1}{2})$ is holomorphic in $\mathbb{H}_+$, and thus inside the integration contour. Then, having assumed 
   $\lambda \in S(-\tfrac{1}{2}+s, \tfrac{1}{2}+s)$, we observe that
    the $\lambda$-dependent pole of the integrand, located at $\mu^+_\infty(\lambda) = \lambda-\tfrac{1}{2}$ does not belong to the right half-plane: $\mu^+_\infty(\lambda) \notin \mathbb{H}_+$. Hence the residue theorem yields no contribution.
\item Having shown that both the residue theorem and the integral along the arc at infinity yield no contribution, we conclude
\begin{align}
    I^+(\lambda) =0\,.
\end{align}
\end{itemize}
Next we focus on $I^-(\lambda)$, proceeding in an analogous fashion.

\begin{itemize}
    \item We close the contour by an arc at infinity on $\mathbb{H}_-$, like the contour $\mathcal{C}^-$ in Figure~\ref{fig:int-contour}. Under the constraint~(\ref{eq:tau-constraint}), one has $\mathbb{H}_-\subset \mathscr{D}^-_M
    $, hence we can use the limit in~(\ref{eq:v-lim}). Then we find that the integrand of $I^-(\lambda)$ decays as than $1/|\mu|$ . Hence, the contribution coming from closing the contour by an arc at infinity is non-vanishing, but  it is a finite constant $C^-$. Letting $\mu = Re^{\ii\theta}+s$, we have
\begin{align}\label{eq:arc-infinity-left}
    C^- &= \lim _{R\rightarrow \infty} \int_{\tfrac{\pi}{2}}^{\tfrac{3\pi}{2}}d\theta\,\frac{R\ii e^{\ii\theta}}{2\pi \ii}\frac{1}{Re^{\ii\theta}+s-\lambda+\tfrac{1}{2}}\left[\log v^{-}(Re^{\ii\theta}+s-\tfrac{1}{2})\right] \nonumber\\
    &= \int_{\tfrac{\pi}{2}}^{\tfrac{3\pi}{2}}\frac{d\theta}{2\pi}\,(-\log(1-t))=-\frac{1}{2}\log(1-t)\,,
\end{align}
where in the second line we have plugged in the limit~(\ref{eq:v-lim}).
\item     Recall that $\log v^- (\lambda -\tfrac{1}{2})$ is holomorphic in $\mathbb{H}_-$, and thus inside the integration contour. Then, having assumed 
$\lambda \in S(-\tfrac{1}{2}+s, \tfrac{1}{2}+s)$, we observe that
the $\lambda$-dependent pole of the integrand, located at $\mu^-_\infty(\lambda) = \lambda-\tfrac{1}{2}$, now belongs to the left half-plane: $\mu^-_\infty(\lambda) \in \mathbb{H}_-$. Hence the residue theorem will yield
\begin{equation}\label{eq:contour-left}
    \oint_\mathcal{C^-}\frac{d\mu}{2\pi \ii} \frac{1}{\mu-\lambda+\tfrac{1}{2}}\log v^{-}(\mu-\tfrac{1}{2})= \log v^-(\lambda-1)\,,
\end{equation}
where $\mathcal{C}^-$ is the closed contour on the left-plane $\mathbb{H}_-$ (and therefore is counterclockwise).
\item Taking the difference we find
\begin{align}\label{eq:I-final}
    I^-(\lambda) = \log v^-(\lambda-1)-C^-= \log v^-(\lambda-1) + \frac{1}{2}\log(1-t)\,,
\end{align} as claimed by Equation~(\ref{eq:v-inth}).

\end{itemize}
In order to retrieve the integral representation~\eqref{eq:v+inth} for $v^+(\lambda)$, one proceeds as before to compute the integral
\begin{equation}
      \tilde{I}(\lambda) =-\fint_{\ii\mathbb{R}+s}\frac{d\mu}{2\pi \ii}\frac{1}{\mu-\lambda-\tfrac{1}{2}}\log h(\mu-\tfrac{1}{2})\,.
\end{equation}
\subsubsection{The Non-Linear Integral Equation}
Let us reconsider the quantum Wronskian (\ref{eq:qWpropn}). When writing it in terms of the functions $v^\pm$ defined in (\ref{eq:vplusminusdef}), one finds (by comparison)
\begin{equation}
    v^+(\lambda)v^-(\lambda) -tA_{\boldsymbol{\sigma}}(\la)v^+(\lambda+1)v^-(\lambda-1)=1\,.
\end{equation}
Comparing with the definition of $Y(\la)$ given by (\ref{Ydef1}), we immediately conclude that $
Y(\la)=v^+(\la+\tfrac{1}{2})v^-(\la-\tfrac{3}{2})$. Then it suffices to use the Wiener-Hopf factorization to express $\log v^+(\la-\tfrac{1}{2})v^-(\la-\tfrac{1}{2})$ to find the Non-Linear Integral Equation (\ref{NLIE-Heun}).

\subsection{Proof of Proposition\texorpdfstring{~\ref{thm:NLIE-sol}}{ 2}}\label{appendix:NLIE-sol-proof}

The proof will, following \cite{Fring:1999mn}, use 
the Banach fixed point theorem (see e.g. \cite{zeidler1995applied}), recalled here for 
convenience. 
\begin{thm}[Banach]
    Let $\mathcal{B}$ be a non-empty closed set in a Banach space and let $L$ be an operator which maps $\mathcal{B}$ $q$-contractively into itself, i.e. for all $f,g\in\mathcal{B}$ and some fixed $q\in[0,1)$
    \begin{equation}
        \| L[f] - L[g] \| \leq q \| f-g \|\,,
    \end{equation}
    Then one has
    \begin{itemize}
        \item There exists a unique fixed point $\varphi^*$ in $\mathcal{B}$ solving the equation 
            \begin{equation}
                \varphi^*(\lambda) = L[\varphi^*](\lambda) \,.
            \end{equation}
        \item The  sequence 
            $
            \varphi_{n+1}(\lambda) \coloneq L[\varphi_n](\lambda)
            $
            converges to the solution $\varphi^*$. 
        \item The error of the iteration procedure is estimated as
            \begin{equation}
                \| \varphi^* - \varphi_n \| \leq \frac{q^n}{1-q} \| \varphi_1 - \varphi_0 \|
                \quad \text{and} \quad 
                \|\varphi^* - \varphi_{n+1} \| \leq \frac{q}{1-q} \| \varphi_{n+1}-\varphi_n \|\,.
            \end{equation}
        \item The rate of convergence is determined by
            $
                \| \varphi^* - \varphi_{n+1} \| \leq q \| \varphi^* - \varphi_n \| 
            $.
    \end{itemize}
\end{thm}
Let $K(\mu)\coloneq[\pi\ii(1-\mu^2)]^{-1}$.
We will apply this theorem to the operator
\begin{equation}
	L[f](\lambda) = \int_{\CC} d\mu \, K(\lambda-\mu)\ell[f](\mu)\,,\qquad \ell[f](\mu)\coloneq
    \log(1+tA_{\bm\sigma}(\mu-\tfrac{1}{2})e^{f(\mu)})\,,
\end{equation}
with $\CC\coloneq s+\ii\mathbb{R}$,
allowing us to represent the NLIE in the form of a fixed point equation
\begin{equation}
     L[\varphi](\lambda)=\varphi(\lambda)\,,\qquad \ell[f](\mu)\coloneq
    \log(1+tA_{\bm\sigma}(\mu-\tfrac{1}{2})e^{f(\mu)})\,.
\end{equation}
We note that  $L$ can be represented as a convolution, 
$ L[f](\lambda) 
    = ({K}*\ell[f])(\lambda)
    $
where the kernel ${K}$ is a bounded function with unit integral. 

We shall consider the Banach space $\mathcal{B}_\infty(\CC)$ of complex-valued  
bounded functions $\vf:\CC\ra\BC$ with supremum norm,  and for any $R>0$ let us consider the closed subset
\begin{equation}
    \mathcal{B}_R=\{ \varphi\in L^\infty(\CC) : \|\varphi\|_\infty \leq \log R \}\,.
\end{equation}
$A_{\bm\sigma}$ is a rational function which tends to $1$ at infinity. As the poles 
of $A_{\bm\si}$ have finite minimal distance from the contour, there exists 
a positive real number $M_\si$ such that $\|A_{\bm\sigma}\|_{\infty}^{}\leq M_\sigma$. It will be convenient to 
define $x \coloneq \abs{t} M_{\sigma} R$. 
We will see that $R$ can be chosen such that
$x<1$, ensuring that the logarithm in the definition of $\ell[\vf](\mu)$ is well-defined for all $\mu\in\CC$.

We will next show that there exists $R>0$ such that the 
operator $L$ maps $\CB_R$ into itself, i.e. 
\begin{equation}\label{Ball-into-ball}
    \|\varphi\|_\infty\leq\log R \implies \| L[\varphi] \|_\infty \leq \log R \,.
\end{equation} 
Indeed, by using the Young inequality for convolutions we find\footnote{For future use, we state the following two equations for general $p$-norms. For convergence of the iteration we only require $p=\infty$.}
\begin{equation}\label{eq:ineq-conv}
    \|L[\varphi]\|_p^{}=\|{K}*\ell[\varphi]\|_p^{}\leq  \|\ell[\varphi]\|_p^{}\,,\quad p\in[1,\infty] \,.
\end{equation}
\rf{Ball-into-ball} therefore requires
$
    \|\ell[\varphi]\|_\infty \leq-\log(1-x)\leq\log R 
$,
which holds if $R(1-|t|M_\sigma R)\geq 1$, or equivalently $x(1-x)\geq |t|M_\sigma$.
Consistency  requires that $\frac{1}{4}\geq |t|M_\sigma$. 

It remains to show that the map $L:\CB_R\to\CB_R$ is contractive to apply Banach's theorem. Let $f,g\in\mathcal{B}_R$. 
We can use the definition of $L$ and \eqref{eq:ineq-conv} to get 
\begin{equation}\label{eq:contrL}
    \begin{aligned}
    \| L[f]-L[g] \|_p 
    &= \| K*(\ell[f]-\ell[g]) \|_p
    \leq \|\ell[f]-\ell[g]\|_p \\
       &= 
        \left\| \int_0^1 d\theta \, \frac{d}{d\theta} \ell[g-\theta(f-g)] \right\|_p \\
        &= \left\| \int_0^1 d\theta \, \frac{tA_{\bm\sigma}(y)e^{g(y)-\theta(f(y)-g(y))}}{1+tA_{\bm\sigma}(y)e^{g(y)-\theta(f(y)-g(y))}} \, (f-g)(y)  \right\|_p \\
        &\leq \max_{0\leq\theta\leq1}\left\| \frac{tA_{\bm\sigma}e^{g-\theta(f-g)}}{1+tA_{\bm\sigma}e^{g-\theta(f-g)}} \right\|_\infty \, \| f-g \|_p 
        \leq {\frac{x}{1-x}} \, \| f-g \|_p \,,
    \end{aligned}
\end{equation}
where we first used Young's and then H\"older's inequality. Setting $p=\infty$, we see that $L$ is contractive if $\frac{x}{1-x}<1$, hence $x<\frac{1}{2}$. This can be satisfied if  $\abs{t}M_\sigma<\frac{1}{4}$ and $R=2$. 
The NLIE therefore has a unique solution under these conditions. 

Using dominated convergence we have for $\varphi_\infty\coloneq-\log(1-t)$
\begin{equation}
    \lim_{\lambda\to s\pm\ii\infty}\varphi_n(\lambda) = \varphi_\infty \implies \lim_{\lambda\to s\pm\ii\infty} \varphi_{n+1}(\lambda) = \int_{\ii\BR} d\mu\, K(\mu)\lim_{\lambda\to s\pm\ii\infty}\ell[\varphi_n](\lambda-\mu) = \varphi_\infty\,,
\end{equation}

which proves Eq.~\eqref{eq:Y-limit} by induction.

We will now show that the ball defined by the $L^2$-norm is preserved by the iteration, that is there exists a constant $0<R_2<\infty$ such that
\begin{equation}\label{eq:L2phi}
    \|\varphi - \varphi_\infty\|_2\leq R_2 \quad\implies\quad \|L[\varphi]-\varphi_\infty\|_2 \leq R_2 \,,
\end{equation}
for all $\varphi\in\CB_R$.
To see this we compute
\begin{equation}
    \|L[\varphi]-\varphi_\infty\|_2 
    \leq \|L[\varphi]-L[\varphi_\infty] \|_2
    +  \|L[\varphi_\infty]-\varphi_\infty \|_2
    \leq \frac{x}{1-x}R_2 + b\,,
\end{equation}
where $b=\|\ell[\varphi_\infty]-\varphi_\infty\|_2\geq\|L[\varphi_\infty]-\varphi_\infty\|_2$ (which does not depend on $\varphi$), and we have used the triangle inequality and~\eqref{eq:contrL} for $p=2$.
Choosing $R_2=\frac{b(x-1)}{2x-1}$ one obtains Eq.~\eqref{eq:L2phi}. Since the solution is unique in $\CB_R$ it follows that $\log((1-t)Y)\in L^2(\CC)$, and in particular also $\ell[\varphi-\varphi_\infty]\in L^2(\CC)$.

For both norms it is clear that the relevant constants can be chosen locally uniformly in all parameters, thereby ensuring uniform convergence of the contraction, as well as uniformity of the $L^2$-norm.

We may finally note that the proof will work for more general choices of $\CC$, allowing us to study the analytic continuation of solutions to the NLIE with respect to $\sigma$.

\subsection{Proof of Corollary\texorpdfstring{~\ref{cor:matone}}{ 2}}
Let us consider the following integral, which is well-defined by the same arguments in Section~\ref{WH-section}
\begin{align}
  - \int_{-\ii R+s}^{\ii R+s}\frac{d\mu}{2\pi \ii}2\log h(\mu-\tfrac{1}{2}) &= \int_{-\ii R+s}^{\ii R+s}\frac{d\mu}{2\pi \ii}[(\mu+\tfrac{1}{2})^{2}-(\mu-\tfrac{1}{2})^{2}]\frac{h'(\mu-\tfrac{1}{2})}{h(\mu-\tfrac{1}{2})} \nonumber\\
  &\quad\;- \frac{1}{2\pi\ii}\Big[2\mu \log h(\mu-\tfrac{1}{2})\Big]_{-\ii R+s}^{+\ii R+s}\,,
\end{align}
where we have integrated by parts.  It is easy to infer from the definition (\ref{eq:h-definition}) that $h(\lambda)$ satisfies the difference equation
\begin{equation}\label{eq:h-diff-eq}
    h(\la +1)=\frac{h(\lambda)J^-(\lambda+1)}{J^+(\lambda)}\,.
\end{equation}
We can then write
\begin{gather}\label{eq:integrlas-lim}
     \lim_{R\rightarrow \infty}\left\{ -\int_{-\ii R+s}^{\ii R+s}\frac{d\mu}{2\pi \ii}2\log h(\mu-\tfrac{1}{2}) + \Big[2\mu \log h(\mu-\tfrac{1}{2})\Big]_{-\ii R+s}^{+\ii R+s} \right\} \\ \nonumber
     = \lim_{R\rightarrow \infty}\left\{\int_{-\ii{R}+1/2+s}^{\ii{R}+1/2+s}\frac{d\mu}{2\pi \ii}\mu^2 \left[\frac{h'(\mu)}{h(\mu)}+\frac{J^{+'}(\mu-1)}{J^+(\mu-1)}- \frac{J^{-'}(\mu)}{J^-(\mu)}\right] -\int_{-\ii{R}-1/2+s}^{\ii{R}-1/2+s}\frac{d\mu}{2\pi \ii}\mu^2 \frac{h'(\mu)}{h(\mu)}\right\},
\end{gather}
where in the second line we use Equation~(\ref{eq:h-diff-eq}) and where both limits are finite. Indeed, due to Equation~(\ref{eq:lim-con-frac}), one has for $ t \in \mathscr{C}_M$
\begin{align}
    \lim_{\Im \lambda \rightarrow \pm\infty}h(\lambda)=1-t \,, \qquad \lim_{\Im \lambda \rightarrow \pm\infty}J^\pm(\lambda)=1\,.
\end{align}
Hence, after canceling the divergent pieces, the integrands of each integral in Equation~(\ref{eq:integrlas-lim}) decay as $1/\mu$ at both $\mu \rightarrow \pm \ii \infty +s$, and therefore the limit converges. We now rewrite the second line of Equation~(\ref{eq:integrlas-lim}) as
\begin{align}\label{eq:second-line}
   \mathcal{I}_h + \mathcal{I}_{J} &\coloneq \lim_{R\rightarrow \infty}\left\{\int_{-\ii{R}+1/2+s}^{\ii{R}+1/2+s}\frac{d\mu}{2\pi \ii}\mu^2 \frac{h'(\mu)}{h(\mu)} -\int_{-\ii{R}-1/2+s}^{\ii{R}-1/2+s}\frac{d\mu}{2\pi \ii}\mu^2 \frac{h'(\mu)}{h(\mu)} \right\} \nonumber\\ 
   &\quad\;+ \lim_{R\rightarrow \infty}\int_{-\ii{R}+1/2+s}^{\ii{R}+1/2+s}\frac{d\mu}{2\pi \ii}\mu^2 \left[\frac{J^{+'}(\mu-1)}{J^+(\mu-1)}- \frac{J^{-'}(\mu)}{J^-(\mu)}\right],
\end{align}
where both limits are finite for the same reason as before. The first limit $\mathcal{I}_h$ can be computed by closing the contour at infinity. The integrals that run from $\mu=\tfrac{1}{2}+s+\ii R$ to $-\tfrac{1}{2}+s+\ii R$ and from  $\mu= -\tfrac{1}{2}+s+\ii R$ to $+\tfrac{1}{2}+s+\ii R$, which need to be subtracted from the contour integral, give a contribution of $C_h$ and $-C_h$ respectively, where $h(\lambda) \sim (1-t)(1 + C_h\lambda^{-1})$ for $\Im \lambda \rightarrow \pm\infty$. Hence, the two contributions are finite separately, but they cancel. We can then compute $\mathcal{I}_h$ by residue theorem.
Under the constraint (\ref{eq:tau-constraint}), the only poles of $h$ inside the strip $S(-\tfrac{1}{2}+s, \tfrac{1}{2}+s)$ are the poles $\lambda^-_{\infty, k}$ of $J^-$ (inside the same strip). While we remain agnostic as to their number, there must be only finitely many of them, as if that were not the case $J^-(\la)$ would not be meromorphic on the full complex plane.
\footnotetext{
That the singularities of $J^{\pm}$ must be poles can be understood as follows. The analytic continuation of $J^{\pm}$ on the whole complex plane can be implemented by fixing $\lambda$ in a strip $S$ of width $1$ contained in $\mathscr{D}_M^{\pm}$ and then use the Riccati equation (\ref{eq:Riccati}) in the form
\begin{equation}\label{eq:Riccati2}
    J^{\pm}(\lambda\mp1) =\frac{1}{t+1-tA(\lambda)J^{\pm}(\lambda)}\,,
\end{equation}
to extend the solutions to a strip to the left (right) of the chosen one. If $J^{\pm}(\lambda)$ is meromorphic on $S$, then clearly $J^\pm(\lambda\mp 1)$ is meromorphic as it is a ratio of holomorphic functions. As Lemma \ref{lem:J-convergence} ensures that $J^\pm$ are holomorphic on $\mathscr{D}^\pm_M$ (which contains a vertical strip $S$), it follows by induction that $J^\pm$ can only develop poles.} 
Hence we find
\begin{equation}
    \mathcal{I}_h=\sum_{i=1}^2 \sigma_i^2-\sum_k (\lambda^-_{\infty, k})^2\,.
\end{equation}
Let us now compute $\mathcal{I}_{J}$. We can deal with the first and second term separately by closing the contours in the right and left plane respectively (i.e. by considering contours $\mathcal{C}^\pm$ like in Figure~\ref{fig:int-contour}).
We then evaluate the contour integral by the residue theorem and subtract the contribution from the arcs at infinity. 
As before, due to the constraint~(\ref{eq:tau-constraint}), the residue theorem applied to contour integral closed on the right plane will yield $0$.
Conversely the one closed to the left will receive contributions from the zeros of $J^-(\lambda)$ at $\tau_{1,2}$ and its poles. Subtracting the integrals along the arcs at infinity we find
\begin{align}\label{eq:Ijr}
    \mathcal{I}_{J} &= -\sum_{i=1}^2\tau_i^2+ \sum_k (\lambda^-_{\infty, k})^2 + \lim_{R\rightarrow \infty}\left[\int_{\tfrac{\pi}{2}}^{-\tfrac{\pi}{2}}\frac{d\theta\, \ii Re^{\ii\theta}}{2\pi \ii}(Re^{\ii\theta}+\tfrac{1}{2}+s)^2 \frac{J^{+'}(Re^{\ii\theta}-\tfrac{1}{2}+s)}{J^+(Re^{\ii\theta}-\tfrac{1}{2}+s)} \right. \nonumber\\
    & \qquad\qquad\qquad\qquad\;- \left. \vphantom{\int_{\tfrac{\pi}{2}}^{\tfrac{3\pi}{2}}} \int_{\tfrac{\pi}{2}}^{\tfrac{3\pi}{2}}\frac{d\theta\, \ii Re^{\ii\theta}}{2\pi \ii} (Re^{\ii\theta}+\tfrac{1}{2}+s)^2\frac{J^{-'}(Re^{\ii\theta}+\tfrac{1}{2}+s)}{J^-(Re^{\ii\theta}+\tfrac{1}{2}+s)} \right],
\end{align}

where we have substituted $\mu=\tfrac{1}{2}+s+Re^{\ii\theta}$. We now use the uniform asymptotic expansions (cf. Lemma \ref{lem-uniform-asymptotics})
\begin{align}\label{eq:cont-frac-expansion}
J^{\pm}(\lambda \mp \tfrac{1}{2}+s)\sim 1 +\frac{C}{\lambda}+\frac{D^{\pm}-C(s\mp \tfrac{1}{2})}{\lambda^2}\,, \qquad |\lambda|\rightarrow \infty\,,\; \lambda \in \mathscr{D}^{\pm}_M\,,
\end{align}
where, as it can be easily inferred from the Riccati equations (\ref{eq:Riccati})
\begin{equation}\label{eq:CDD}
    C = \frac{t}{1-t}a_1\,,\qquad D^\pm = \frac{t(a_2+2a_1C+C^2)\mp C}{1-t}\,.
\end{equation}
and we have defined
\begin{equation}
      A(\lambda) =1+\frac{a_1}{\lambda}+\frac{a_2}{\lambda^2} + {\cal O}(\lambda^{-3})\,, \qquad |\lambda|\rightarrow \infty\,.
\end{equation}
It is then easy to find the uniform asymptotic expansions
\begin{subequations}
\begin{align}
    \frac{{J^+}'(Re^{\ii\theta}-\tfrac{1}{2}+s)}{J^+(Re^{\ii\theta}-\tfrac{1}{2}+s)} \sim - \frac{C}{(Re^{\ii\theta})^2}+\frac{d^+}{(Re^{\ii\theta})^{3}}\,, \qquad R\to \infty\,,\; \theta \in \left(-\frac{\pi}{2},\frac{\pi}{2}\right), \\ 
    \frac{{{J^-}'(Re^{\ii\theta}+\tfrac{1}{2}+s)}}{J^-(Re^{\ii\theta}+\tfrac{1}{2}+s)} \sim - \frac{C}{(Re^{\ii\theta})^2}+\frac{d^-}{(Re^{\ii\theta})^{3}}\,, \qquad R\to \infty\,,\; \theta \in \left(\frac{\pi}{2},\frac{3\pi}{2}\right),
\end{align}
\end{subequations}
 where we find by comparison with~(\ref{eq:cont-frac-expansion}) that
\begin{equation}\label{eq:d+-}
d^{\pm}=-2D^{\pm} +C^2+2sC\mp C\,.
\end{equation}
Hence, availing ourselves of  the uniformity of the asymptotics established in Lemma~\ref{lem-uniform-asymptotics} (which in particular are valid along any angular direction in the right and left plane respectively), we can substitute the asymptotics inside the integral, so that Equation~(\ref{eq:Ijr}) reads 
\begin{gather}
    \lim_{R\rightarrow \infty} \left[-CR \int_{\tfrac{\pi}{2}}^{\tfrac{3\pi}{2}}\frac{\ii d\theta e^{\ii\theta}}{2\pi \ii} + CR \int_{\tfrac{\pi}{2}}^{-\tfrac{\pi}{2}}\frac{\ii d\theta e^{\ii\theta}}{2\pi \ii}+\frac{ -C-2Cs+d^+}{2}+\frac{-C-2Cs+d^-}{2}\right] \nonumber\\  
    = \frac{d^++ d^-}{2}-C-2Cs\,.
\end{gather}
Putting all together, we have shown that
\begin{equation}\label{eq:Ih+IJ}
    \mathcal{I}_h+\mathcal{I}_J = \sum_{i=1}^2 \sigma_i^2 -\sum_{i=1}^2\tau_i^2+ \frac{d^+ +d^-}{2}-C-2Cs\,.
\end{equation}
To complete the proof, we need to compute the boundary term in Equation~(\ref{eq:integrlas-lim}). The limit can be recast in the form
\begin{align}
      \lim_{R\rightarrow \infty}\left\{ \Big[2\mu \log h(\mu-\tfrac{1}{2})\Big]_{-\ii R+s}^{+\ii R+s} \right\} &= \lim_{R\rightarrow \infty} \left[2\ii R\left(\log(1-t)+\frac{C_h}{\ii R-\tfrac{1}{2}+s}\right) \right. \nonumber\\
      &\qquad\quad\;\;\,- \left. (-2\ii R)\left(\log(1-t)+\frac{C_h}{-\ii R-\tfrac{1}{2}+s}\right)\right] \nonumber\\
      &= \lim_{R \rightarrow \infty} 4\ii R\log(1-t)\,.
\end{align}
So the first limit in Equation~(\ref{eq:integrlas-lim}) reads
\begin{equation}\label{eq:first-line}
   -\lim_{R\rightarrow \infty}\left\{ \int_{-\ii R+s}^{iR+s}\frac{d\mu}{2\pi\ii}2\log h(\mu-\tfrac{1}{2})+\frac{2R}{\pi}\log(1-t) \right\} = -2\fint_{\ii\mathbb{R}+s}\frac{d\mu}{2\pi \ii}\log\!\left(\frac{h(\mu-\tfrac{1}{2})}{1-t} \right),
\end{equation}
where the last integral converges after taking the principal value at infinity.
To summarise,  the first line of~(\ref{eq:integrlas-lim})  equals~(\ref{eq:first-line}), while the second line, recast in the form~(\ref{eq:second-line}), equals~(\ref{eq:Ih+IJ}). Hence we find
\begin{align}\label{eq:accessory-final-resul}
    -2\fint_{\ii\mathbb{R}+s}\frac{d\mu}{2\pi \ii}\log\!\left(\frac{h(\mu-\tfrac{1}{2})}{1-t} \right)&= \sum_{i=1}^2 \sigma_i^2 -\sum_{i=1}^2\tau_i^2+ \frac{d^+ +d^-}{2}-C-2Cs \nonumber\\
    &\eqcolon 2\mathscr{E} + \sum_{i=1}^2\sigma_i^2+ 2f(t, \theta_j)\,.
\end{align}
In order to compute the right-hand side, we use Equations~(\ref{eq:d+-},~\ref{eq:cont-frac-expansion}) to express $d^{\pm}$ and $C$ in terms of $\theta_j$ and $a_1, a_2$, which in turn can be easily related to $\sum_{i=1}^2\tau_i$ and $\tau_1\tau_2$. These can be directly read off from Equation~(\ref{eq:adtau}). Upon plugging everything in, we find that the right-hand side can be written in this form (note that there is no $s$ dependence on the right-hand side)
where $f(t, \theta_j)$ is given by (\ref{eq:fthetadef}). The above~(\ref{eq:accessory-final-resul}) is the desired~(\ref{Matone-relation}) 
after using the definition of $Y(\la)$ (\ref{Ydef1}).
\subsection{Proof of Proposition\texorpdfstring{~\ref{prop:gen-fun-opers}}{ 4}} \label{App:gen-fun-opers}
\begin{proof}
Strictly speaking one should in the following always split off the constant and $\mu^{-1}$ pieces of the integrands, and compute the principal values separately, with the remainder being absolutely convergent.
Since the result is the same, we omit this step for brevity.
We find it convenient to define
\begin{equation}\label{eq:Theta-def}
    \Theta(\mu) =(tA_{\boldsymbol{\sigma}}(\mu-\tfrac{1}{2}))^{-1}\,,
\end{equation} 
and $X(\mu)= Y(\mu)(\Theta(\mu))^{-1}$, which by~(\ref{NLIE-Heun}) satisfies the NLIE
\begin{equation}\label{eq:X-NLIE}
    \log (X(\lambda)\Theta(\lambda)) = \int_{\ii\BR+s}\frac{d\mu}{2\pi \ii}K(\lambda-\mu)\log(1+X(\mu))\,,
\end{equation}
where we define the kernel
\begin{equation}
    K(\lambda-\mu)=K(\mu-\lambda) = \frac{-2}{(\lambda-\mu)^2-1}\,.
\end{equation}
In this notation, the instanton part $\mathcal{Y}^{inst}(\sigma, t)$ in~(\ref{eq:S-inst}) reads
\begin{equation}
    \mathcal{Y}^\mathrm{inst}(\sigma,t) =\int_{\ii\mathbb{R}+s}\frac{d\mu}{2\pi \ii}\left\{\frac{\log X(\mu)\Theta(\mu)}{2}\log(1+X(\mu)) +\text{Li}_2(-X(\mu)) -\mathcal{C}(t)\right\}.
\end{equation}
To prove~(\ref{eq:sigma-der}) we compute
\begin{align}\label{eq:dS-dsigma}
    \frac{\partial   \mathcal{Y}^\mathrm{inst}(\sigma,t)}{\partial \sigma_i} &= \int_{\ii\BR+ s} \frac{d \mu}{2\pi\ii }\left[ \frac{\partial_i \log (X(\mu)\Theta(\mu))}{2}\log(1+X(\mu)) \right. \nonumber\\
    &\qquad\qquad\quad\;\;\, + \frac{\log(X(\mu)\Theta(\mu))}{2}\frac{X(\mu)}{1+X(\mu)}\partial_i\log X(\mu) \nonumber\\
    &\qquad\qquad\quad\;\;\, - \left.\vphantom{\frac{1}{2}}{\log(1+X(\mu))\partial_i\log X(\mu)} \right] \equiv I_1+I_2-I_3\,.
\end{align}
The terms in the first two lines of Equation~(\ref{eq:dS-dsigma}) can be written using the NLIE~(\ref{NLIE-Heun}) as 
integrals $I_1$ and $I_2$
\begin{align}
    I_1= &\int_{\ii\BR+ s} \frac{d \mu}{2\pi\ii }\frac{\partial_i \log (X(\mu)\Theta(\mu))}{2}\log(1+X(\mu)) \nonumber\\
    =&\frac{1}{2}\int_{\ii\BR+ s}\frac{d\mu}{2\pi\ii}  \int_{\ii\BR+ s}\frac{d\mu'}{2\pi\ii} K(\mu-\mu')[\partial_i\log(1+X(\mu'))]\log(1+X(\mu)) \nonumber\\ 
    = &\frac{1}{2}\int_{\ii\BR+ s}\frac{d\mu}{2\pi\ii}  \int_{\ii\BR+ s}\frac{d\mu'}{2\pi\ii} K(\mu-\mu')\frac{X(\mu')}{1+X(\mu')}[\partial_i\log(X(\mu'))]\log(1+X(\mu))\,,
\end{align}
\begin{align}
    I_2 &= \int_{\ii\BR+ s}\frac{d\mu}{2\pi\ii} \frac{\log(X(\mu)\Theta(\mu))}{2}\frac{X(\mu)}{1+X(\mu)}\partial_i\log X(\mu) \nonumber \\
    &=\frac{1}{2} \int_{\ii\BR+ s}\frac{d\mu}{2\pi\ii}  \int_{\ii\BR+s}\frac{d\mu'}{2\pi\ii} K(\mu-\mu')\log(1+X(\mu'))\frac{X(\mu)}{1+X(\mu)}[\partial_i\log(X(\mu))]\,,
\end{align}
respectively.
Hence $I_1=I_2$, after exchanging $\mu'$ and $\mu$ in one of the integrals and observing that $K(\mu'-\mu)=K(\mu-\mu')$.
The third term in Equation~(\ref{eq:dS-dsigma}) can be written as
\begin{align}
    I_3 = \int_{\ii\BR+ s} \frac{d \mu}{2\pi\ii }\log(1+X(\mu))\partial_i\log X(\mu) &= \int_{\ii\BR+ s} \frac{d \mu}{2\pi\ii }\log(1+X(\mu))\partial_i\log (X(\mu)\Theta(\mu)) \nonumber\\ 
   &\quad\;-\int_{\ii\BR+ s} \frac{d \mu}{2\pi\ii }\log(1+X(\mu))\partial_i\log \Theta(\mu)\,.
\end{align}
The first term in the equation above is clearly equal to $2I_1=I_1+I_2$, so these three contributions cancel.
It now suffices to observe that, recalling the definition~(\ref{eq:Theta-def}), one has 
\begin{equation}\label{d_theta=P}
    \partial_i\log \Theta(\mu)  = -\frac{1}{\mu-\sigma_i-\tfrac{1}{2}}- \frac{1}{\mu-\sigma_i+\tfrac{1}{2}}\,,
\end{equation}
to conclude that
\begin{equation}
    \frac{\partial \mathcal{Y}^\mathrm{inst}(\sigma,t)}{\partial \sigma_i} = -\int_{\ii\BR+ s}\frac{d \mu}{2\pi\ii}\left[\frac{1}{\mu-\sigma_i-\tfrac{1}{2}}+ \frac{1}{\mu-\sigma_i+\tfrac{1}{2}}\right]\log(1+X(\mu))\,.
\end{equation}
After comparing with~(\ref{eq:eta-NLIE}), it is straightforward to check that~(\ref{eq:sigma-der}) holds.

To prove~(\ref{eq:t-der}) we begin by computing
\begin{subequations}
\begin{align}
    &\frac{\partial}{\partial\log t} \mathcal{C}(t) =  \frac{\partial}{\partial\log t} \left[\frac{\log^2(1-t)}{2}+\text{Li}_2\!\left(-\frac{t}{1-t}\right)\right] =\log(1-t)\,, \\
    &\frac{\partial}{\partial \log t} \log(1+X(\mu))      
    = \frac{X(\mu)}{1+X(\mu)}\left( \frac{\partial \log X(\mu)}{\partial \log t}\right), \\ 
    &\frac{\partial \log (X(\mu)\Theta(\mu))}{\partial \log t} 
    = \int_{\ii\BR+ s} \frac{d\mu'}{2\pi\ii}K(\mu-\mu')  \frac{X(\mu')}{1+X(\mu')}\left( \frac{\partial \log X(\mu')}{\partial \log t}\right).
\end{align}
\end{subequations}
where in the last line we have used the NLIE~(\ref{eq:X-NLIE}). Hence we write
\begin{align}
 \frac{\partial  \mathcal{Y}^\mathrm{inst}(\sigma, t)}{\partial \log t} &= \int_{\ii\BR+ s}\frac{d\mu}{2\pi\ii}\left[ \frac{1}{2}\log 
    (X(\mu)\Theta(\mu)) \frac{X(\mu)}{1+X(\mu)}\left( \frac{\partial \log X(\mu)}{\partial \log t}\right) \right. \nonumber\\
    &\qquad\qquad\qquad\;\,+ \frac{1}{2} \frac{\partial \log (X(\mu)\Theta(\mu))}{\partial \log t}\log(1+X(\mu)) \\ 
    &\qquad\qquad\qquad\;\,-\left. \log(1+X(\mu))\left(1 +\frac{\partial \log (X(\mu)\Theta(\mu))}{\partial \log t}\right)-\log(1-t) \right]. \nonumber
\end{align}
Collecting the terms, we find
\begin{align}\label{eq:dS-dt}
  \frac{\partial  \mathcal{Y}^\mathrm{inst}(\sigma, t)}{\partial \log t}&=-\int_{\ii\BR+ s}\frac{d\mu}{2\pi\ii}\log[(1+X(\mu))(1-t)]\nonumber\\
  &\quad\;+\frac{1}{2}\int_{\ii\BR+ s}\frac{d\mu}{2\pi\ii}\left\{\log 
    (X(\mu)\Theta(\mu))\frac{X(\mu)}{1+X(\mu)}\left(\frac{\partial \log 
    (X(\mu))}{\partial \log t}\right) \right. \nonumber\\
  &\qquad\qquad\qquad\qquad \left. -\log(1+X(\mu))\frac{\partial \log 
    (X(\mu)\Theta(\mu))}{\partial \log t}\right\}.
\end{align}
We now show that the second integral vanishes. Writing it as $J_1-J_2$, using~(\ref{eq:X-NLIE}) we find
\begin{subequations}
\begin{align}
    J_1 &=\int_{\ii\BR+ s}\frac{d\mu'}{2\pi\ii}\frac{d\mu}{2\pi\ii}K(\mu-\mu')\log(1+X(\mu'))\frac{X(\mu)}{1+X(\mu)}\left(\frac{\partial \log X(\mu)}{\partial \log t}\right), \\
    J_2&= \int_{\ii\BR+ s}\frac{d\mu'}{2\pi\ii}\frac{d\mu}{2\pi\ii}\log(1+X(\mu))K(\mu-\mu')\frac{X(\mu')}{1+X(\mu')}\left( \frac{\partial \log X(\mu')}{\partial \log t}\right).
    \end{align}
\end{subequations}
In the latter integral, it is now sufficient to rename $\mu' \to \mu, \mu \to \mu'$ and again use $K(\mu'-\mu) =K(\mu-\mu')$ to conclude that $J_1=J_2$, therefore the second integral in Equation~(\ref{eq:dS-dt}) vanishes. 
Hence we have proved that
\begin{equation}
     \frac{\partial}{\partial\log t}   \mathcal{Y}^\mathrm{inst}(\sigma,t) = -\int_{\ii\BR+ s} \frac{d\mu}{2\pi \ii} \log[(1+X(\mu))(1-t)]\,,
\end{equation}
using now Equation~(\ref{Matone-relation}) and recalling the definitions in~(\ref{eq:F,G,C}), it is straightforward to obtain~(\ref{eq:t-der}).
\end{proof}

\section{Generalization to the Confluent Heun Equation}

We now consider the confluent Heun equation~(\ref{eqC:CHeun}) and look for solutions with the same technique used for the Heun equation.\footnote{We note that the same should also be possible for the confluence limits H$_{\mathrm{III}_1}$ and H$_{\mathrm{III}_2}$ in the notation of~\cite{Lisovyy:2021bkm}. The case of H$_{\mathrm{III}_3}$ (Mathieu) was worked out in~\cite{Kozlowski:2010tv,Baerman:2025uzv}. Due to improved convergence the use of continued fractions can be avoided in favor of infinite determinants following~\cite{Gutzwiller:1980yx,Kozlowski:2010tv}.}
As before, we will construct Floquet solutions having diagonal monodromy around a cutting curve that now separates the singularities at $0,t$ from the irregular singularity at $\infty$. We will therefore make the ansatz
\begin{equation}
F(z) = \sum_{n\in\BZ}c_nz^{\sigma+n} = (z-t)^{\frac{1}{2}-\theta_t}e^\frac{z}{2}\sum_{n \in \BZ} q_n z^{\sigma-\frac{1}{2}+\theta_t +n}\,,
\end{equation}
where $|z|>|t|$.
Plugging this ansatz in~(\ref{eqC:CHeun}) we find a three-term recurrence relation for $q_n=q_n(\sigma)$
\begin{equation}\label{eqC:recurrence}
    \boldsymbol{\tau}(\sigma+n)q_n(\sigma)=t\boldsymbol{a}(\sigma+n)q_{n+1}(\sigma)+\bm{d}(\sigma+n)q_{n-1}(\sigma)\,,
\end{equation}
where $\bm{\tau}(\lambda), \bm{a}(\lambda)$ are polynomials of degree two and $\bm{d}(\lambda)$ is a polynomial of degree one. Explicitly, they read \cite[App. B]{Lisovyy:2021bkm}
\begin{subequations}\label{eqC:a-d-tau}
\begin{align}
    \bm{a}(\lambda) &= (\lambda-\theta_0+\theta_t)(\lambda+\theta_0+\theta_t)
    \equiv(\lambda+\ii \tfrac{\mu_1}{\hbar})(\lambda+\ii \tfrac{\mu_2}{\hbar})\,, 
    \\
    \bm{d}(\lambda) &= -\lambda+1+\theta_*\equiv-(\lambda+\ii \tfrac{\mu_3}{\hbar}-1)\,,
    \\
    \bm{\tau}(\lambda)  &= \lambda^2
- \lambda\left(1+t\right) +\mathscr{E}
+\frac{1}{2}
+\frac{t}{2}
-\theta_0^2
-\theta_t^2
-t(\theta_t-\theta_*)
  \\ \nonumber &\equiv (\lambda-\tau_1)(\lambda-\tau_2)\,.
\end{align}    
\end{subequations}
We now let $q_n(\sigma)= Q(\sigma+n)$, where $Q(\lambda)$ is a solution to the Baxter equation 
\begin{equation}\label{eqC:Baxter}
    \bm{\tau}(\lambda)Q(\lambda)= t\boldsymbol{a}(\lambda)Q(\lambda+1) +\bm{d}(\lambda)Q(\lambda-1) \,,
\end{equation}
This can be solved in an analogous way to the Baxter equation (\ref{eq:Baxter-generic}) found for the Heun equation, as we will sketch in the following section.

\subsection{Solutions to the Baxter Equation}

As in Theorem~\ref{thm:Q-existence}, we can argue for the existence of a pair of fundamental solutions to the Baxter equation~\eqref{eqC:Baxter}, which can be constructed via continued fractions.

\begin{thm} \label{thmC:Q-existence}

There exists a pair of fundamental solutions $Q^\pm$ to the Baxter equation~\eqref{eqC:Baxter} with the following properties
\begin{enumerate}[(i)]
    \item They are non-vanishing meromorphic functions in $\lambda\in\BC$, with poles only at $\lambda=\theta_*-\BZ_{n\geq0}$ for $Q^+$ and $\lambda=1-\theta_t\pm\theta_0+\BZ_{\geq0}$ for $Q^-$.
    \item As $\abs\lambda\to\infty$, they behave asymptotically as
    \begin{subequations}\label{eqC:Qasymptotics}
    \begin{align}
        Q^+(\lambda) &\sim e^{\ii\pi\lambda}\lambda^{-\theta_*-1}\Gamma(\lambda)^{-1}\,, &\abs{\arg(+\lambda)}<\pi\,, \\
        Q^-(\lambda) &\sim t^{-\lambda}(-\lambda)^{-2\theta_t-1}\,, &\abs{\arg(-\lambda)}<\pi\,.
    \end{align}
\end{subequations}
\end{enumerate}

\end{thm}
The construction of these solutions is entirely analogous to the one for the Heun case (see Section \ref{HE-section}).
Defining the continued fractions
\begin{equation}\label{eqC:Jcont-frac}
    J^{\pm}(\lambda) = \cfrac{1}{1-\cfrac{tA(\lambda\pm1)}{1-\cfrac{tA(\lambda\pm2)}{1-\dots}}} = 4\K_{n=0}^{\infty}\!\left(\frac{a^\pm_n}{1}\right),\qquad A(\lambda) = \frac{\bm a(\lambda)\bm d(\lambda+1)}{\bm\tau(\lambda)\bm\tau(\lambda+1)}\,,
\end{equation}
where $a_0^+=a_0^-=1/4$,  $a^\pm_n = -tA(\lambda\pm n)$ for $n \in \mathbb{Z}_{>0}$. When it regards to convergence properties of these continued fractions, it is straightforward to prove the analogue of Lemma \ref{lem:J-convergence}, where however we now have uniform convergence on
\begin{equation}
    \mathscr{C}_M\coloneq \left\{t \in \mathbb{C}: |t|<\frac{1}{4M}, |t|<1\right\}.
\end{equation}
The solutions $Q^\pm$ are then given by the infinite products
\begin{subequations} \label{eqC:Q-product}
\begin{align}
    Q^+(\lambda) &= \frac{G^+(\lambda)}{\prod_{i=1}^2\Gamma(1+\lambda-\la_i)}\prod_{n=0}^\infty \frac{\bm\tau(\lambda+n+1)}{\bm\la(\lambda+n+1)}\frac{1}{J^+(\lambda+n)}\,, \\
    Q^-(\lambda) &= t^{-\lambda}\frac{G^-(\lambda-1)}{\prod_{i=1}^2\Gamma(1-\lambda+\la_i)} \prod_{n=0}^\infty \frac{\bm\tau(\lambda-n-1)}{\bm\la(\lambda-n-1)}\frac{1}{J^-(\lambda-n-1)}\,,
\end{align}
\end{subequations}
where $\bm\lambda(\lambda) = (\lambda-\lambda_1)(\lambda-\lambda_2)$ with the complex numbers $\lambda_i$ satisfying $\lambda_1+\lambda_2=1$ and
\begin{equation}
    G^+(\lambda) = e^{\ii\pi\lambda}\Gamma(\lambda-\theta_*)\,,\qquad G^-(\lambda-1) = \prod_\pm\Gamma(1-\lambda-\theta_t\pm\theta_0)\,.
\end{equation}
The proof of Theorem~\ref{thmC:Q-existence} is then the same as that of Theorem~\ref{thm:Q-existence}, so we will not restate it.
One can then compute the quantum Wronskian of these solutions analogously to Proposition~\ref{propn:qW}.
\noindent\begin{propn}~
\begin{enumerate}
    \item The quantum Wronskian of the solutions $Q^\pm$ defined in Equation~\eqref{eqC:Q-product} is given by
    \begin{equation} \label{eqC:qWpropn}
        W[Q^+, Q^-](\lambda)  = (-1)^{\sigma_1+\sigma_2-1}t^{-\lambda-1}G^+(\lambda)G^-(\lambda)\frac{\prod_{i=1}^{2}\sin(\pi(\lambda-\sigma_i))}{\pi^2}\,,
    \end{equation}
    where $\sigma_i$ are a pair of complex numbers satisfying $\sigma_1+\sigma_2\in\BZ$ defined implicitly through the above formula.
    \item Conversely, given two functions $Q^\pm_{\bm\sigma}$ satisfying the analytic properties stated in Theorem~\ref{thmC:Q-existence}, and with quantum Wronskian~\eqref{eqC:qWpropn}, they satisfy a Baxter equation of the form
    \begin{equation}
      \bm\tau_{\bm\sigma}(\lambda)Q^\pm_{\bm\sigma}(\lambda) = t\bm a(\lambda)Q^\pm_{\bm\sigma}(\lambda+1) + \bm d(\lambda)Q^\pm_{\bm\sigma}(\lambda-1) \,,
    \end{equation}
    where $\bm\tau_{\bm\sigma}$ is a monic polynomial of degree two.
\end{enumerate}

\end{propn}
The proofs are the same as for Proposition~\ref{propn:qW}.

\subsection{Integral Representations and NLIE}
As in the case of Heun, we will now find integral representations to the solutions $Q^{\pm}$ of the Baxter equation (\ref{eqC:Baxter}).
To do so, we first fix unambiguously an origin in the lattice of the zeros of the quantum Wronskian by imposing the limit
\begin{equation}
    \lim_{t\rightarrow0}\sigma_i(\mathscr{E},t)= \tau_i
\end{equation}
which must hold for a pair of zeros of the quantum Wronskian by the same arguments leading to Lemma \ref{lemma-sigma-limit}. After introducing $h(\la)$ and $Y(\la)$ in a similar way as in (\ref{eq:h-definition}), (\ref{Ydef1}) we prove the following
\begin{thm}\label{Cmainthm} Assume that $Q^+(\la)$ and $Q^-(\la)$ are fundamental solutions of the Baxter equation 
(\ref{eqC:Baxter}). Let us fix $s\in (0,1)$. Under the constraint
\begin{equation}\label{eqC:tau-constraint}
   D_{\tau_i}(R(M)) \subset S\left(-\frac{1}{2}+s, \frac{1}{2}+s\right) \quad \text{and} \quad t\in \mathscr{C}_M,
\end{equation}
for $\lambda \in S(-\tfrac{1}{2}+s,\tfrac{1}{2}+s)$, the function $Y(\lambda;\mathscr{E},t)$ is
a solution to the equation
    \begin{equation}\label{NLIE-CHeun}
        \log Y(\lambda;\mathscr{E},t) = \int_{\ii\BR+s}\frac{d\mu}{\pi\ii}\frac{1}{1-(\lambda-\mu)^2}\log\big(1+tA_{\bm\sigma}(\mu-\tfrac{1}{2})Y(\mu;\mathscr{E},t)\big)\,,
    \end{equation}
    from which the functions $Q^+(\la)$ and $Q^-(\la)$ can be recovered by the formula
    \begin{align} \label{eqC:vplusminusdef}
     Q^+(\lambda) = \frac{G^+(\lambda)}{\prod_{i=1}^2\Gamma(1+(\lambda-\sigma_i))}v^+(\lambda)\,,\qquad Q^-(\lambda) =  t^{-\lambda}\frac{G^-(\lambda-1)}{\prod_{i=1}^2\Gamma(1-(\lambda-\sigma_i))}v^-(\lambda-1)\,,
\end{align}
together with the Wiener-Hopf factorization
\begin{subequations}\label{eqC:v-integral}
    \begin{align}
        \label{eq:v+intY}\log v^+(\lambda)  &=-\int_{\ii\mathbb{R}+s}\frac{d\mu}{2\pi \ii}\frac{1}{\mu-\lambda-\tfrac{1}{2}}\log\big(1+tA_{\bm\sigma}(\mu-\tfrac{1}{2})Y(\mu;\mathscr{E},t)\big)\,, \\
           \label{eq:v-intY}\log v^-(\lambda-1)&= \int_{\ii\mathbb{R}+s}\frac{d\mu}{2\pi\ii}\frac{1}{\mu-\lambda+\tfrac{1}{2}}\log\big(1+tA_{\bm\sigma}(\mu-\tfrac{1}{2})Y(\mu;\mathscr{E},t)\big)\,.
    \end{align}
\end{subequations}
\end{thm}
Thanks to the faster decay of $A_{\bm\sigma}(\la)$, which implies that $\lim_{\Im \la \rightarrow \pm \infty}Y(\la)=1$, the integrals are now absolutely convergent.
\subsection{Application to the Confluent Heun Equation}

Having constructed two solutions $Q^{\pm}$ to the Baxter equation (\ref{eqC:Baxter}) with prescribed asymptotics~\eqref{eqC:Qasymptotics}, we can proceed as before to define two bases of Floquet solutions $\mathbf{F}^\pm=(F^\pm_1, F_2^\pm)$ to the Confluent Heun Equation, having diagonal monodromy around the cutting curve $\gamma$ in Figure~\ref{figC:3sphere}.
\begin{propn}\label{propC:floquet}
    The Floquet series
    \begin{align}\label{eqC:Floquet-def}
          F^\pm_i(z) =  (z-t)^{\frac{1}{2}-\theta_t}e^\frac{z}{2}\sum_{n\in\BZ}Q^{\pm}(\sigma_i+n)z^{\sigma_i-\frac{1}{2}+\theta_t+n}\,,
    \end{align}
where $Q^{\pm}(\lambda)$ are given by~(\ref{eqC:Q-product}), are absolutely convergent for $|t| <|z|$ if and only if  $\sigma_i$ are zeros of the quantum Wronskian. Moreover, $F^\pm_i(z)$ are solutions to the Confluent Heun equation~(\ref{eqC:CHeun}).
\end{propn}
The Floquet bases are related by ${\bf F}^+(z)={\bf F}^-(z)T$, where $T= \text{diag}(e^{2\pi \ii \eta_1}, e^{2\pi \ii \eta_2})$ and $\eta_i$ are defined like in (\ref{eq:eta-def}). Using (\ref{eqC:v-integral}), one finds
\begin{align} \label{eqC:eta-NLIE}
    2\pi \ii\eta_i ({\sigma},t) &= \sigma_i (\log t+\ii\pi)+\log \frac{\Gamma(\sigma_i-\theta_*)}{\prod_\pm\Gamma(1-\sigma_i-\theta_t\pm\theta_0)} - \sum_{j=1}^2\log \frac{\Gamma(1+\sigma_i-\sigma_j)}{\Gamma(1-\sigma_i+\sigma_j)} \nonumber\\ 
    &\quad\;- \int_{\ii\mathbb{R}+s}\frac{d\mu}{2\pi\ii}\left[\frac{1}{\mu-\sigma_i-\tfrac{1}{2}}+\frac{1}{\mu-\sigma_i+\tfrac{1}{2}}\right]\log(1+tA_{\boldsymbol{\sigma}}(\mu-\tfrac{1}{2})Y(\mu))\,
\end{align}
Moreover, following the same proof outlined in Corollary~\ref{cor:matone}, we can relate the accessory parameter to the monodromy $\sigma_i$ by
    \begin{equation}\label{CH:Matone-relation}
        \mathscr{E}(t,\sigma,\theta_j) = \fint_{\ii \mathbb{R}+s}\frac{d\mu}{2\pi\ii} \log(1+tA_{\bm{\sigma}}(\mu-\tfrac{1}{2})Y(\mu)) - \frac{1}{2}\sum_{i=1}^2\sigma_i^2 - f(t,\theta_j)\,,
    \end{equation}
    where now
    \begin{equation} \label{eqC:fthetadef}
    f(t,\theta_j) = -\theta_0^2-\theta_t^2+t\theta_t\,.
\end{equation}

\subsection{Semiclassical Irregular Conformal Block}\label{CAGT-section}
The Confluent Heun equation~(\ref{eqC:CHeun}) can also be viewed as the semiclassical limit of the BPZ operator for a four-point conformal block $\mathcal{F}(z)$ with a degenerate field inserted at $z/t$, two primary fields at $0,1$ and an irregular state of rank $1$ at $\infty$. As reviewed in Appendix \ref{AppC:AGT}, by the AGT correspondence~\cite{Alday:2009aq,Gaiotto:2009ma}
the semiclassical limit $\mathcal{W}$ of the three-point conformal block $\mathcal{F}$ is identified with the logarithm of the Nekrasov partition function of the $\mathcal{N}=2$,  four-dimensional $N_f=3$, $\operatorname{SU}(2)$ gauge theory in NS limit of the Omega background,  $F_\mathrm{NS}$.
This allows us to establish a dictionary between the parameters of the Confluent Heun equations and the gauge theory parameters, summarised in Table \ref{tableC:AGT}
\begin{table}[ht!]
\begin{center}
\begin{tabular}{c |c}
Confluent Heun equation & Gauge Theory \\
$\ii\hbar t$& $q$\\
$-\ii\hbar \sigma_i + \frac{\ii\hbar}{2}$& $\mathrm{a}_i$\\
$\theta_t\pm \theta_0$& $\ii\frac{\mu_{1,2}}{\hbar}$\\
$\theta_*$& $-\ii\frac{\mu_{3}}{\hbar}$
\end{tabular}
\end{center}
\caption{Dictionary between the  Confluent Heun equation parameters and  those of the four dimensional, $\mathcal{N}=2$, $N_f=3$, $\operatorname{SU}(2)$ super-Yang-Mills theory in the NS limit of the Omega background.}
\label{tableC:AGT}
\end{table}
where we denote by $q$ the dynamically generated scale (i.e. the instanton counting parameter), and the relation between $\mathscr{E}$ and $F_\mathrm{NS}$ is given by (\ref{eqC:access-param-W}).

As it was the case for Heun, the NLIE provides an integral representation of the semiclassical conformal block, which now involves an irregular state (see Appendix \ref{AppC:AGT}). Namely
\begin{equation}\label{eqC:S-def}
    \mathcal{Y}
(\sigma,t)= \mathcal{Y}^\mathrm{pert}(\sigma,t)+ \mathcal{Y}_0(\sigma)+\mathcal{Y}^\mathrm{inst}(\sigma,t) + F(t,\theta_j)\,, 
\end{equation}
where, 
\begin{subequations}
    \begin{align}
    \label{eqC:S-pert}\mathcal{Y}^\mathrm{pert}(\sigma,t) &= \frac{1}{2}(\log t+\ii \pi)\sum_{i=1}^2\sigma_i^2\,, \\
    \label{eqC:S-1-loop} \mathcal{Y}_0(\sigma) &= \sum_{i=1}^2\varpi(\sigma_i-\theta_*) + \sum_{i=1}^2\sum_\pm\varpi(1-\sigma_i-\theta_t\pm\theta_0) - \sum_{i\neq j}\varpi(1+\sigma_i-\sigma_j) \,,\\
    \label{eqC:S-inst}\mathcal{Y}^\mathrm{inst}(\sigma,t) &=\fint_{\ii\mathbb{R}+s}\frac{d\mu}{2\pi \ii}\left\{\frac{\log Y(\mu)}{2}\log\!\left(1+tA_{\boldsymbol{\sigma}}(\mu-\tfrac{1}{2})Y(\mu)\right) +\text{Li}_2\!\left(-tA_{\boldsymbol{\sigma}}(\mu-\tfrac{1}{2})Y(\mu)\right)\right\}.
\end{align}
\end{subequations}
with the same conventions as in (\ref{eq:F,G,C}).
Note that the integral~(\ref{eqC:S-inst}) converges after taking the principal part at infinity as the integrand decays like $1/\mu$, as it can be inferred (using its relation to the continued fractions) that $\lim_{\Im \lambda\rightarrow \pm\infty}Y(\lambda)=1\,$. Then, as before, we prove that
\begin{propn}\label{propC:gen-fun-opers}
    The function $\mathcal{Y}(\sigma, t)$ defined by~(\ref{eqC:S-def}) satisfies the equations
\begin{subequations}
    \begin{align}
        \label{eqC:sigma-der}\frac{\partial}{\partial \sigma_i}\mathcal{Y}(\sigma, t) &= 2\pi\ii\,\eta_i(\sigma, t)\,, \\
      \label{eqC:t-der} t \frac{\partial}{\partial t}\mathcal{Y}(\sigma, t)&=-\mathscr{E}(\sigma, t)\,,
    \end{align}
\end{subequations}
\end{propn}
The proof is completely analogous to that provided in Appendix~\ref{App:gen-fun-opers}. Comparing with Equation~(\ref{eqC:access-param-W}) we conclude that
\begin{equation}
    \mathcal{\tilde {Y}}(\sigma, t) \coloneq \mathcal{Y}(\sigma, t) + \log t\left[\sigma_1\sigma_2+\theta_0^2+\theta_t^2-\frac{1}{2} \right],
\end{equation}
coincides with the semiclassical irregular conformal block $\mathcal{W}(t)$ up to a zeroth-order term, as they both satisfy the same differential Equation~(\ref{eqC:t-der}) and~(\ref{eqC:access-param-W}).
By the AGT correspondence~\cite{Alday:2009aq,Gaiotto:2009ma} this implies that $\tilde{\mathcal{Y}}(\sigma, t)$ coincides with the instanton part of the Nekrasov free energy of $\mathcal{N}=2$, $N_f=3$, $\operatorname{SU}(2)$ super-Yang-Mills theory in the Nekrasov-Shatashvili limit of the Omega background, $F_\mathrm{NS}(t)$.
The precise matching between the parameters of the Confluent Heun equation and those of the gauge theory is summarised in Table~\ref{tableC:AGT} and reviewed in Appendix~\ref{AppC:AGT}.

Using the AGT dictionary from Table~\ref{tableC:AGT}, upon redefining $Y(\tfrac{\ii x}{\hbar}+s)=e^{-\varphi(x)}$ and taking the $s\rightarrow 0$ limit the NLIE~(\ref{NLIE-CHeun}) can be recast in the form
\begin{equation}
    \varphi(y) = -\int_{\mathbb{R}}\frac{dx}{\pi}\frac{\hbar}{(y-x)^2+\hbar^2}\log\!\left(1+\ii\hbar t\frac{\prod_{j=1}^3(x+\mu_j+\ii\tfrac{\hbar}{2})}{(x^2-\mathrm{a}^2)((x+\ii\hbar)^2-\mathrm{a}^2)}e^{-\varphi(x)}\right),
\end{equation}
where we absorb an infinitesimal and positive imaginary part $\ii \delta$ into the definition of both $\mathrm{a}_1, \mathrm{a}_2$ and we let $\mathrm{a}=\mathrm{a}_1 = -\mathrm{a}_2 +2\ii \delta$. Again, we find agreement with the NLIE derived in ~\cite{Meneghelli:2013tia}.\footnote{The shift by $\ii \hbar/2$ is due to the fact that here we employ the convention where fundamental and antifundamental matter are exchanged by $\mu_j \rightarrow-\mu_j$, following~\cite{Gaiotto:2009ma}. 
}
\subsection{Weak Coupling Limit}
As for Heun, we may compute the weak coupling limit $t\rightarrow 0$ of the Floquet solutions (\ref{eqC:Floquet-def}):
\begin{subequations}
\begin{align}
    \lim_{t\rightarrow 0}F_i^+(z, t)
    &= e^{z/2}(-z)^{\sigma_i}\frac{e^{-\pi\ii \theta_*}\Gamma(\sigma_i-\theta_*)}{\Gamma(2\sigma_i)}{_1F_1}\!\left(
    \begin{matrix}
    \sigma_i-\theta_* \\ 2\sigma_i
    \end{matrix}
    \,\middle|\, -z \right), \\ 
   \lim _{t\rightarrow 0}F_i^-(w,t)
    &= w^{-\sigma_i}(1-w)^{\frac{1}{2}-\theta_t}\frac{\prod_\pm\Gamma(1-\sigma_i-\theta_t\pm\theta_0)}{\Gamma(2-2\sigma_i)}{_2F_1}\!\left(
    \begin{matrix}
        \{ 1-\sigma_i-\theta_t\pm\theta_0 \} \\ 2-2\sigma_i
    \end{matrix}
    \,\middle|\, w \right),
\end{align}
\end{subequations}
where $w=t/z$ . In the first sum we recognize a hypergeometric function $_1F_1$ with infinite radius of convergence, while the prefactor makes it manifest that the rank of the singularity at infinity is $1$; in the second we recognize a hypergeometric function $_2F_1$, so that the limit function has three regular singularities at $w=0,1,\infty$ and with diagonal monodromy around $w=0$. 

\section{AGT Dictionary for the Heun Equation}\label{App-AGT}

Here we review the relevant results of~\cite{Alday:2009aq}, which identify the Nekrasov partition function $\mathcal{Z}(\mathrm{a}, g_{\mathrm{UV}} \,|\, \mu_j, \epsilon_{1,2})$ of the $\mathcal{N}=2$, $d=4$, $N_f=4$, $\operatorname{SU}(2)$ gauge theory in the Omega background and the four-point Virasoro conformal block
\begin{equation}\label{eq:F-1}
    \mathcal{F}(\alpha, t \,|\, \alpha_j, b)=
\begin{tikzpicture}[baseline={(0,-.5ex)}]

\draw (-2,0) -- (2,0);

\draw (-0.8,0) -- (-0.8,1);
\draw (0.8,0) -- (0.8,1);

\fill (-0.8,0) circle (1.5pt);
\fill (0.8,0) circle (1.5pt);
\fill (-2,0) circle (1.5pt);
\fill (2,0) circle (1.5pt);
\fill (-0.8,1) circle (1.5pt);
\fill (0.8,1) circle (1.5pt);

\node[above]  at (-2,0) {$\alpha_{\infty}$};
\node[above] at (2,0) {$\alpha_0$};

\node[above] at (-0.8,1) {$\alpha_1$};
\node[above] at (0.8,1) {$\alpha_t$};

\node[below]  at (-2,0) {$\infty$};
\node[below] at (2,0) {$0$};

\node[below] at (-0.8,0) {$1$};
\node[below] at (0.8,0) {$t$};

\node[above] at (0,0) {$\alpha$};

\end{tikzpicture}\,,
\end{equation}
where each label denotes a state of Liouville momentum $\alpha_j$.
In particular, we clarify the relation between the parameters of $\mathcal{Z}(\mathrm{a}, g_{\mathrm{UV}} \,|\, \mu_j, \epsilon_{1,2})$, namely
\begin{itemize}
    \item the Omega-deformation parameters $\epsilon_1,\epsilon_2$;
    \item     the masses $\mu_j$, $j=1,\dots,4$ of the hypermultiplets;
    \item     the Coulomb branch parameter $\mathrm{a}$;
    \item the  gauge coupling $g_\mathrm{UV}$;
\end{itemize}
and the parameters of a conformal block $\mathcal{F}(\alpha, t \,|\, \alpha_j, b)$ with external representations at $0,t,1,\infty$ 
\begin{itemize}
    \item the central charge $c=1+6( b+b^{-1})^2$;
    \item the conformal weights $\Delta_j= \alpha_j(b+b^{-1}-\alpha_j)$,  of the external representations ($j=0,t,1,\infty$);
    \item the conformal weight $\Delta=\alpha( b+b^{-1}-\alpha)$ of the internal representation;
    \item the position $t$ of the chiral vertex operator with momentum $\alpha_t$. 
\end{itemize}
We also explain how such a dictionary, upon taking the semiclassical limit, allows us to identify the parameters of the Heun equation~(\ref{eq:Heun}) with those of gauge theory, as in Table~\ref{table:AGT}. 

\subsection{Basic Dictionary}

Letting the central charge of the Virasoro algebra be $c=1+6( b+b^{-1})^2$,~\cite{Alday:2009aq} identifies the Omega-deformation parameters $\epsilon_1,\epsilon_2$ with $b$ via 
\begin{equation}\label{eq:epsilon-dictionary}
    \begin{dcases}
    \epsilon_1=\tfrac{b}{R} \,,\\
    \epsilon_2=\tfrac{1}{bR} \,,
    \end{dcases}
\end{equation}
where $R$ has units of length.

The conformal weights of the external representation are functions of the masses of the hypermultiplets as follows:
\begin{equation}\label{eq:ext-weight}
       \begin{cases}
        \Delta_{\infty} = \left(\frac{b}{2}+ \frac{1}{2b}-R\frac{\mu_1-\mu_2}{2}\right) \left(\frac{b}{2}+ \frac{1}{2b}+R\frac{\mu_1-\mu_2}{2}\right), \\
        \makebox[0pt][l]{$\Delta_1$}\hphantom{\Delta_{\infty}} = R\frac{\mu_1+\mu_2}{2}\left(b+\frac{1}{b}-R\frac{\mu_1+\mu_2}{2}\right), \\
        \makebox[0pt][l]{$\Delta_t$}\hphantom{\Delta_\infty} = R\frac{\mu_3+\mu_4}{2}\left(b+\frac{1}{b}-R\frac{\mu_3+\mu_4}{2}\right), \\
        \makebox[0pt][l]{$\Delta_{0}$}\hphantom{\Delta_\infty}=\left(\frac{b}{2}+ \frac{1}{2b}-R\frac{\mu_3-\mu_4}{2}\right) \left(\frac{b}{2}+ \frac{1}{2b}+R\frac{\mu_3-\mu_4}{2}\right).
    \end{cases}
\end{equation}
The Coulomb branch parameter $\mathrm{a}$ is related to the Liouville momentum $\alpha$ and the conformal weight $\Delta$ of the internal representation by
\begin{equation}\label{eq:int-weight}
    R\mathrm{a} = \alpha-\tfrac{b}{2}-\tfrac{1}{2b} \quad\implies\quad \Delta = (\tfrac{b}{2}+\tfrac{1}{2b}+R\mathrm{a})(\tfrac{b}{2}+\tfrac{1}{2b}-R\mathrm{a})\,,
\end{equation}
where the l.h.s is dimensionless since $\mathrm{a}$ has units of mass, being the expectation value of a scalar field in four dimensions.

Finally the gauge coupling $g_\mathrm{UV}$ is related to $t$ by $t= \exp{2\pi \ii \tau_\mathrm{UV}}$, where $\tau_\mathrm{UV} = \tfrac{4\pi \ii}{g_\mathrm{UV}}$.

\subsection{ Semiclassical/NS limit: External Representations}
We now consider another conformal block 
\begin{equation}\label{eq:F-2}
    \mathcal{F}(z;\alpha, t \,|\, \alpha_j, b)=
    \begin{tikzpicture}[baseline={(0,-.5ex)}]

\draw (-2,0) -- (2,0);

\draw (-0.8,0) -- (-0.8,1);
\draw (0.8,0) -- (0.8,1);

\draw[decorate, decoration={snake, amplitude=1.5pt, segment length=7pt}]
  (0,0) -- (0,1);

\fill (-0.8,0) circle (1.5pt);
\fill (0.8,0) circle (1.5pt);
\fill (-2,0) circle (1.5pt);
\fill (2,0) circle (1.5pt);
\fill (0,0) circle (1.5pt);
\fill (-0.8,1) circle (1.5pt);
\fill (0.8,1) circle (1.5pt);

\node[above]  at (-2,0) {$\alpha_{\infty}$};
\node[above] at (2,0) {$\alpha_0$};

\node[above] at (-0.8,1) {$\alpha_1$};
\node[above] at (0.8,1) {$\alpha_t$};

\node[below]  at (-2,0) {$\infty$};
\node[below] at (2,0) {$0$};

\node[below] at (-0.8,0) {$1$};
\node[below] at (0.8,0) {$t$};
\node[below] at (0,0) {$z$};

\node[above] at (-0.4, 0) {$\alpha_{\pm}$};
\node[above] at (0.4, 0) {$\alpha$};

\node[above] at (0,1) {$-\tfrac{1}{2b}$};


\end{tikzpicture}\,,
\end{equation}
obtained from the former by adding a degenerate field with Liouville momentum $\alpha_z\equiv\alpha_{2,1}=-1/2b$ at $z$, with $|t|< |z|< 1$.
The BPZ operator for the block with the degenerate state is 
\begin{align}
   \mathcal{D}_{\mathrm{BPZ}} &= b^{2}\partial_z^2 -\frac{2z-1}{z(z-1)}\partial_z + \frac{t(t-1)}{z(z-1)(z-t)}\partial_t + \frac{\Delta_1}{(z-1)^2} +\frac{\Delta_t}{(z-t)^2}+\frac{\Delta_0}{z^2} \nonumber\\
   &\quad\;+ \frac{\Delta_{\infty}-\Delta_1-\Delta_t-\Delta_0-\Delta^{}_z}{z(z-1)}\,,
\end{align}
where $\Delta_z = \alpha_z(b+b^{-1}-\alpha_z)$. 

On the gauge theory side, the Nekrasov-Shatashvili (NS) limit amounts to $\epsilon_2 \rightarrow 0$.
Using the dictionary~(\ref{eq:epsilon-dictionary}), this is equivalent on the CFT side to $b \rightarrow \infty, R\rightarrow\infty$, while $\epsilon\equiv\epsilon_1$ remains constant. In the following we will choose $\epsilon=\ii\hbar$, where $\hbar \in \mathbb{R}^+$.
Defining
\begin{equation}
    \delta_j = \lim_{\stack{b\rightarrow \infty}{R\rightarrow\infty}}b^{-2}\Delta_j\,, \qquad j=0,t,1,\infty\,,
\end{equation}
and taking the limit while substituting $b/R=\ii\hbar$, we find
\begin{equation}
    \begin{cases}
        \delta_{\infty}= \frac{1}{4} + \frac{(\mu_1-\mu_2)^2}{4\hbar^2}\,, \\
        \delta_{1}= -\ii\frac{\mu_1+\mu_2}{2\hbar} +\frac{(\mu_1+\mu_2)^2}{4\hbar^2}\,,\\
        \delta_t=-\ii\frac{\mu_3+\mu_4}{2\hbar}+\frac{(\mu_3+\mu_4)^2}{4\hbar^2}\,,\\
         \delta_{0}= \frac{1}{4} + \frac{(\mu_3-\mu_4)^2}{4\hbar^2}\,,
    \end{cases}
\end{equation}
while the contribution of $\Delta_z$ vanishes in this limit. 

By Zamolodchikov's exponentiation conjecture~\cite{ZamolodchikovExponentiation},\footnote{See~\cite{Desiraju:2024fmo} for a proof in the case of the one-punctured torus, as well as~\cite{Besken:2019xod,Gerbershagen:2026cam} for recent developments for other configurations.} the conformal block behaves like
\begin{equation}\label{eq:Zam-formula}
    \mathcal{F}(z)\sim \exp\!\left({-b^{2}\mathcal{W}}\right)F(z)\,,
 \end{equation}
 in this limit, where 
 \begin{equation}
     \mathcal{W}=-\lim_{\stack{b\rightarrow\infty}{R \rightarrow \infty}}b^{-2}\log\mathcal{F}(\alpha(b, R), t \,|\, \alpha_j(b,R), b)\,,
 \end{equation}
 is the semiclassical limit of the conformal block $\mathcal{F}(\alpha, t \,|\, \alpha_j, b)$.
Thanks to Equation~(\ref{eq:Zam-formula}), we can compute the semiclassical limit of the BPZ operator, thereby obtaining the Heun differential operator of~(\ref{eq:Heun}). Specifically
\begin{subequations}
 \begin{gather}\label{eq:BPZ-Heun}
    \lim_{b\rightarrow\infty} b^{-2}\mathcal{D}_\text{BPZ} \mathcal{F}(z)= 
    \exp\!\left({-b^{2}\mathcal{W}}\right)\mathcal{D}_{\text{Heun}}F(z)\,, \\
    \mathcal{D}_{\text{Heun}}=\partial_z^2 - \frac{\mathscr{E}(1-t)}{z(z-1)(z-t)} + \frac{\delta_1}{(z-1)^2} +\frac{\delta_t}{(z-t)^2}+\frac{\delta_0}{z^2} + \frac{\delta_{\infty}-\delta_1-\delta_t-\delta_0}{z(z-1)}\,,
 \end{gather}
\end{subequations}
where, having fixed in (\ref{eq:F-2}) an internal momentum $\alpha$, $F(z)$ is a solution to the Heun equation with diagonal monodromy, and the accessory parameter $\mathscr{E}$ is identified by~(\ref{eq:Zam-formula}) with 
\begin{equation}\label{eq:Matone-rel}
     -\mathscr{E}= t\partial_t\mathcal{W}\,.
\end{equation}
By comparison with the Heun equation~(\ref{eq:Heun}) we find the dictionary
\begin{equation}
    \begin{cases}
   - \theta^2_0 = \left(\frac{\mu_3-\mu_4}{2\hbar}\right)^2, \\
    -\theta_t^2 = \left(\frac{\mu_3+\mu_4}{2\hbar}-\frac{\ii}{2}\right)^2, \\
     -\theta_1^2 = \left(\frac{\mu_1+\mu_2}{2\hbar}-\frac{\ii}{2}\right)^2, \\
     -\theta_{\infty}^2 =\left(\frac{\mu_1-\mu_2}{2\hbar}\right)^2.
    \end{cases}
\end{equation}
If we choose\footnote{To compare with Table~\ref{table:AGT}, a choice of sign matters only for $\theta_{t,1}$. The choice of sign in $\theta_{t, 1}$ amounts to choosing whether $\mu_{3,4}$ and $\mu_{1,2}$ are fundamental or antifundamental.}
\begin{equation}\label{eq:theta-to-mass}
    \begin{cases}
        \theta_t= \ii\left(\frac{\mu_3+\mu_4}{2\hbar}-\frac{\ii}{2}\right), \\
        \theta_1= -\ii\left(\frac{\mu_1+\mu_2}{2\hbar}-\frac{\ii}{2}\right),
    \end{cases}
\end{equation}
we retrieve the matching of Table~\ref{table:AGT}.

\subsection{ Semiclassical/NS limit: Internal Representation}

Upon insertion of the degenerate field at $z$, there will be two internal representations of Liouville momenta $\alpha, \alpha_{\pm}$ where $\alpha_{\pm}= \alpha \pm 1/2b$ is fixed by the fusion rules: the two possible choices of sign correspond to two different solutions $\mathcal{F}^{\pm}(z)$ to the BPZ equation with fixed $\alpha$. The monodromy of the conformal block $\mathcal{F}(z)$ around the cycle $\gamma$ in Figure~\ref{fig:4sphere} is given by 
\begin{equation}\label{eq:CB-monodromy}
    \mathcal{F}(e^{2\pi\ii }z) = e^{2\pi\ii (\Delta_{\alpha_\pm}-\Delta_\alpha-\Delta_{-1/2b})}\mathcal{F}(z)\,,
\end{equation}
where the conformal weights are easily computed to be
\begin{equation}
    \begin{cases}
        \Delta_{\a_+} =\alpha b-\alpha^2+\frac{1}{2}+\frac{1}{4b^2}\,, \\
        \Delta_{\a_-}=\alpha b-\alpha^2+\frac{2\alpha}{b}-\frac{1}{2} -\frac{3}{4b^2}\,, \\
        \Delta_\alpha= \alpha b + \frac{\alpha}{b} -\alpha^2\,, \\
        \Delta_{-1/2b}= -\frac{1}{2}-\frac{3}{4b^2}\,.
    \end{cases}
\end{equation}
Hence, the solutions to the BPZ equation have monodromy eigenvalues
\begin{align}\label{eq:braiding}
    \exp(2\pi \ii ( \Delta_{\alpha_+}-\Delta_\alpha-\Delta_{-1/2b}))& = \exp\!\left(2\pi \ii \left(-\frac{\alpha}{b}+1+\frac{1}{b^2}\right)\right), \nonumber\\ 
     \exp(2\pi \ii ( \Delta_{\alpha_-}-\Delta_\alpha-\Delta_{-1/2b})) &= \exp\!\left(2\pi \ii \frac{\alpha}{b}\right).
\end{align}
We then consider the NS/semiclassical limit $b\rightarrow\infty, R\rightarrow\infty$, while simultaneously rescaling $\alpha \rightarrow \alpha (b)$ such that $\alpha(b)$ grows linearly in $b$. In this limit, the monodromy eigenvalues of the conformal block $\mathcal{F}(z)$ must be identified with those of the solutions to the Heun equation due to~(\ref{eq:BPZ-Heun}), namely with $\exp(2\pi \ii \sigma_i)$, $i=1,2$. Explicitly, comparing with~(\ref{eq:braiding}), we have
\begin{equation}\label{eq:sigma-1}
    \sigma_1 = \lim_{b\rightarrow\infty} -\frac{\alpha (b)}{b}+1+\frac{1}{b^2} = 1-\lim_{b\rightarrow\infty} \frac{\alpha (b)}{b}\,,
\end{equation}
and consistently with the sum of $\sigma_{1,2}$ being $1$,
\begin{equation}
    \sigma_2  =  \lim_{b\rightarrow\infty} \frac{\alpha (b)}{b}= 1-\sigma_1\,.
\end{equation}
Then using Equations~(\ref{eq:int-weight}) and~(\ref{eq:sigma-1}), we can relate the Coulomb branch parameter $\mathrm{a}$ to the monodromy data via
\begin{equation}\label{eq:a1-to-sigma1}
   \lim_{\stack{b\rightarrow\infty}{R\rightarrow\infty}} \frac{R\rm a}{b}= -\ii\frac{\rm a}{\hbar} = \lim_{b\rightarrow\infty}\frac{\alpha(b)-\tfrac{b}{2}-\tfrac{b^{-1}}{2}}{b}=-\sigma_1+\frac{1}{2}\,.
\end{equation}
More symmetrically, we may let $\mathrm{a}\equiv \mathrm{a}_1$ and define $\mathrm{a}_2= -\mathrm{a}_1$. This reads
\begin{equation}\label{eq:a2-sigma2}
    -\ii\frac{\mathrm{a_2}}\hbar= \sigma_1-\frac{1}{2}= -\sigma_2 + \frac{1}{2}\,.
\end{equation}
The above relations~(\ref{eq:a1-to-sigma1}) and~(\ref{eq:a2-sigma2}) correspond to the second row of the dictionary of Table~\ref{table:AGT}.

\section{AGT Dictionary for the Confluent Heun Equation}\label{AppC:AGT}
Generalising the results of~\cite{Alday:2009aq}, in~\cite{Gaiotto:2009ma} an identification was established between the Nekrasov partition function $\mathcal{Z}(\mathrm{a},q \,|\, \mu_j, \epsilon_{1,2})$ of the $\mathcal{N}=2$, $d=4$, $N_f=3$, $\operatorname{SU}(2)$ gauge theory in the Omega background and a three-point Virasoro conformal block
\begin{equation}\label{eqC:F-1}
\mathcal{F}(\alpha, \Lambda \,|\, \alpha_j,m, b)=
\begin{tikzpicture}[baseline={(0,-.5ex)}]

\draw (-2,0) -- (2,0);

\draw (0.5,0) -- (0.5,1);


\fill (0.5,0) circle (1.5pt);
\fill (0.5,1) circle (1.5pt);
\fill (-2,0) circle (1.5pt);
\fill (2,0) circle (1.5pt);

\node[above]  at (-2,0) {$\bra{\Lambda, m}$};
\node[above] at (2,0) {$\alpha_0$};
\node[above] at (0.5,1) {$\alpha_1$};

\node[below]  at (-2,0) {$\infty$};
\node[below] at (2,0) {$0$};

\node[below] at (0.5,0) {$1$};

\node[above] at (-1,0) {$\alpha$};

\end{tikzpicture}\,,
\end{equation}
where $\bra{\Delta, \Lambda, m}$ is an irregular state of rank $1$ $\bra{\Lambda, m}$, projected onto the Verma module of conformal weight $\Delta$, defined in~\cite{Marshakov:2009gn} (see also~\cite{Bonelli:2021uvf}) and satisfies 
\begin{align}
    \begin{cases}
    \bra{\Delta, \Lambda, m}L\makebox[0pt][l]{$\displaystyle {}_0$}\hphantom{{}_{-1}} = (\Delta+ \Lambda \partial_\Lambda)\bra{\Delta, \Lambda, m}\,, \\
      \bra{\Delta, \Lambda, m}L_{-1} = m\Lambda   \bra{\Delta, \Lambda, m}\,, \\
        \bra{\Delta, \Lambda, m}L_{-2}= \Lambda^2  \bra{\Delta, \Lambda, m}\,, \\
         \bra{\Delta, \Lambda, m}L_{-n}= 0\,, \qquad n > 2\,.
    \end{cases}
\end{align}
Below we clarify the relation between the parameters of $\mathcal{Z}(\mathrm{a}, q \,|\, \mu_j, \epsilon_1, \epsilon_2)$
\begin{itemize}
    \item the Omega-deformation parameters $\epsilon_1,\epsilon_2$;
    \item     the masses $\mu_j$, $j=1,\dots,3$ of the hypermultiplets;
    \item     the Coulomb branch parameter $\mathrm{a}$;
    \item the  dynamically generated scale $q$; 
\end{itemize}
and the parameters of a conformal block $\mathcal{F}(\alpha, \Lambda \,|\, \alpha_j,m, b)$ 
with external representations at $0,1,\infty$ (see Eq.~\eqref{eqC:F-1})
\begin{itemize}
    \item the central charge $c=1+6( b+b^{-1})^2$;
    \item the conformal weights $\Delta_j= \alpha_j(b+b^{-1}-\alpha_j)$,  of the primary field insertions ($j=0,1$);
    \item the conformal weight $\Delta=\alpha( b+b^{-1}-\alpha)$ of the Verma module onto which the irregular state $\bra{\Lambda, m}$ is projected;
    \item the parameters $\Lambda, m$ of the irregular state of rank $1$. 
\end{itemize}
We also explain how the above dictionary, upon taking the semiclassical limit, allows us to identify the parameters of the Confluent Heun equation~(\ref{eqC:CHeun}) with those of the gauge theory, as in Table~\ref{tableC:AGT}.

\subsection{Basic Dictionary}

Letting the central charge of the Virasoro algebra be $c=1+6( b+b^{-1})^2$, the Omega-deformation parameters $\epsilon_1,\epsilon_2$ are related to $b$ again via (\ref{eq:epsilon-dictionary}). The conformal weights of the external representation are functions of the masses of the hypermultiplets as follows\footnote{Here we adopt the convention of~\cite{Gaiotto:2009ma}, in which exchanging $\mu_i\rightarrow -\mu_i$ amounts to exchanging fundamental with antifundamental matter.
}

\begin{equation}\label{eqC:ext-weight}
       \begin{dcases}
        \Delta_1= \left(\frac{b}{2}+ \frac{1}{2b}-R\frac{\mu_1+\mu_2}{2}\right) \left(\frac{b}{2}+ \frac{1}{2b}+R\frac{\mu_1+\mu_2}{2}\right), \\
            \Delta_{0}=\left(\frac{b}{2}+ \frac{1}{2b}-R\frac{\mu_1-\mu_2}{2}\right) \left(\frac{b}{2}+ \frac{1}{2b}+R\frac{\mu_1-\mu_2}{2}\right).
    \end{dcases}
\end{equation}
Moreover, the parameters  of the irregular state $\bra{\Delta, \Lambda, m}$ are related to the gauge theory parameters via
\begin{equation}
    \begin{cases}
    \makebox[0pt][l]{$\Lambda$}\hphantom{m} =
    \tfrac{\ii R q}{2} \,, \\
    m= 2 \ii R\mu_3 \,, \\
    \Delta = \left( \tfrac{b}{2}+\tfrac{1}{2b}+R\mathrm{a} \right) \left( \tfrac{b}{2}+\tfrac{1}{2b}-R\mathrm{a} \right).
    \end{cases}
\end{equation}
The Coulomb branch parameter $\mathrm{a}$ is related to the Liouville momentum $\alpha$ and the conformal weight $\Delta$  by
\begin{equation}\label{eqC:int-weight}
    R\mathrm{a} = \alpha-\tfrac{b}{2}-\tfrac{1}{2b} \quad\implies\quad \Delta = \left( \tfrac{b}{2}+\tfrac{1}{2b}+R\mathrm{a} \right) \left( \tfrac{b}{2}+\tfrac{1}{2b}-R\mathrm{a} \right),
\end{equation}
where on the l.h.s we introduce the length scale $R$  as $\mathrm{a}$ has units of mass, being the expectation value of a scalar field in four dimensions.

\subsection{Semiclassical/NS limit: External Representations}

We consider the conformal block
\begin{equation} \label{eqC:F-2}
\mathcal{F}(z;\alpha, \Lambda \,|\, \alpha_j,m, b)=
\begin{tikzpicture}[baseline={(0,-.5ex)}]

\draw[decorate, decoration={snake, amplitude=1.5pt, segment length=7pt}]
  (-0.5,0) -- (-0.5,1);
\draw (-2,0) -- (2,0);

\draw (0.5,0) -- (0.5,1);


\fill (0.5,0) circle (1.5pt);
\fill (0.5,1) circle (1.5pt);
\fill (-0.5,0) circle (1.5pt);
\fill (-2,0) circle (1.5pt);
\fill (2,0) circle (1.5pt);

\node[above]  at (-2,0) {$\bra{\Lambda, m}$};
\node[above] at (2,0) {$\alpha_0$};
\node[above] at (0.5,1) {$\alpha_1$};

\node[below]  at (-2,0) {$\infty$};
\node[below] at (2,0) {$0$};

\node[below] at (0.5,0) {$1$};

\node[above] at (-1,0) {$\alpha_{\pm}$};
\node[above] at (0,0) {$\alpha$};

\node[above] at (-0.5,1) {$-\tfrac{1}{2b}$};
\node[below] at (-0.5,0) {$z$};


\end{tikzpicture}\,,
\end{equation}
where $\alpha_z\equiv\alpha_{2,1}=-1/2b$ represents a degenerate state. Then the conformal block above  satisfies the BPZ equation $\mathcal{D}_{\text{BPZ}}\mathcal{F}(z)=0 $, where the BPZ operator reads \cite{CarneirodaCunha:2019tia} (see also~\cite{Bonelli:2021uvf})
\begin{equation}\label{eqC:BPZ}
  \mathcal{D}_\text{BPZ}=  b^{2}\partial^2_z - \frac{2z-1}{z(z-1)}\partial_z 
    -\frac{ q\mu_3 R^2 }{z} -\frac{R^2q^2}{4} 
    + \frac{\Delta_1}{(z-1)^2} + \frac{\Delta_0}{z^2} 
    + \frac{q \partial_{q}+\Delta_\pm - \Delta_1 - \Delta_0 - \Delta_z}{z(z-1)}\,,
\end{equation}
having denoted $\Delta_z= \alpha_z(b+b^{-1}-\alpha_z)$. 

We then consider the semiclassical limit $b\rightarrow \infty, R\rightarrow\infty$, while $b/R=\ii \hbar$ remains fixed. 
By Zamolodchikov's exponentiation conjecture, in this limit the conformal block $\mathcal{F}(z)$ has asymptotic behaviour like in (\ref{eq:Zam-formula}), where $\mathcal{W}$ is the semiclassical limit of the irregular conformal block $\mathcal{F}(\alpha, \Lambda \,|\, \alpha_j,m, b)$.
Hence in the semiclassical limit the BPZ equation reduces to the Confluent Heun equation~(\ref{eqC:CHeun}) after rescaling $z \rightarrow z/t$ where $q\coloneq \ii \hbar t$
\begin{subequations}
\begin{gather}
    \lim_{b\rightarrow\infty} b^{-2}\mathcal{D}_\text{BPZ} \mathcal{F}(z)= 
        \exp\!\left({-b^{2}\mathcal{W}}\right) t^2\mathcal{D}_{\text{CHeun}}F(z)\,,
   \\ 
    \mathcal{D}_\text{CHeun}  =\partial^2_z
    + \frac{\ii \mu_3/\hbar}{z} - \frac{1}{4} 
    + \frac{\delta_t}{(z-t)^2} + \frac{\delta_0}{z^2} 
    + \frac{-t \partial_{t} \mathcal{W} +\delta - \delta_t - \delta_0}{z(z-t)}\,,
\end{gather}
\end{subequations}
where we have defined
\begin{equation}
    \delta_i=\lim_{\stack{b \rightarrow\infty}{R\rightarrow \infty}} b^{-2}\Delta
    _i( \mu_j)\,, \qquad b/R = \ii \hbar\,.
\end{equation}
By comparison with the Confluent Heun equation~(\ref{eqC:CHeun}) we find the dictionary
\begin{equation}\label{eqC:AGT-dictionary-masses}
\begin{cases}
    \makebox[0pt][l]{$\theta_0$}\hphantom{\mathscr{E}} = \ii\frac{\mu_1-\mu_2}{2\hbar}\,,\\
    \makebox[0pt][l]{$\theta_t$}\hphantom{\mathscr{E}} = \ii\frac{\mu_1+\mu_2}{2\hbar}\,,\\
    \makebox[0pt][l]{$\theta_*$}\hphantom{\mathscr{E}}  = -\ii\frac{\mu_3}{\hbar}\,,\\
    \mathscr{E} = -t \partial_{t}\mathcal{W} + \delta-\delta_t-\delta_0\,,
\end{cases}
\end{equation}
as in Table~\ref{tableC:AGT}.

\subsection{Semiclassical/NS limit: Internal Representation}

As found in Appendix~\ref{App-AGT}, we find that in the semiclassical limit we must have
\begin{subequations}
\begin{align}
    \sigma_1 &= 1-\lim_{b\rightarrow\infty}\frac{\alpha (b)}{b}\,, \\
     \sigma_2 &= \lim_{b\rightarrow\infty}\frac{\alpha (b)}{b}\,.
\end{align}
\end{subequations} 
Following the same reasoning as in Appendix~\ref{App-AGT}, we find the relation between the Coulomb branch parameter $\mathrm{a}$ and $\sigma$ as in Table~\ref{tableC:AGT}. 
Moreover, we are now enabled to compute $\delta$ in~(\ref{eqC:AGT-dictionary-masses}). Indeed we have 
\begin{equation}
    \delta = \lim_{b\rightarrow\infty} b^{-2}\Delta (\alpha(b)) = \frac{\alpha (b)}{b}\left(1+b^{-2} -\frac{\alpha (b)}{b}\right) = \sigma_1\sigma_2\,,
\end{equation}
so that the accessory parameter $\mathscr{E}= \mathscr{E}(\sigma, t)$ in~(\ref{eqC:AGT-dictionary-masses}) reads, as a function of $t$ and the monodromy data $\sigma=\sigma_1=1-\sigma_2$
\begin{equation}\label{eqC:access-param-W}
    \mathscr{E}(\sigma, t) = -t\partial_t \mathcal{W}+ \sigma_1\sigma_2-\tfrac{1}{2}-\left(\frac{\mu_1-\mu_2}{2\hbar}\right)^2-\left(\frac{\mu_1+\mu_2}{2\hbar}\right)^2.
\end{equation}

\bibliographystyle{ytamsalpha}
\bibliography{biblio}

\end{document}